%% file: ex_article.tex
\documentclass[hidelinks,onefignum,onetabnum]{siamart250211}

\input{ex_shared}

\ifpdf
\hypersetup{
  pdftitle={New classes of $\lowercase{n}$-to-$\lowercase{1}$ mappings over finite fields and their applications in linear codes},
  pdfauthor={Ziling Heng, Qin Du}
}
\fi

\begin{document}

\maketitle

\begin{abstract}
Constructing \(n\)-to-\(1\) mappings over finite fields, as a generalization of permutation polynomials, has recently attracted considerable research interest. Given their important applications in coding theory, cryptography, finite geometry, and combinatorial design, the construction of new \(n\)-to-\(1\) mappings is of both theoretical and practical value. Motivated by this, we construct several classes of \(n\)-to-\(1\) mappings of the form \(f(x)=\operatorname{Tr}_{q^l/q}(H(x))+cx\). By analyzing the solution structures of the associated equations, we prove that these functions are \(n\)-to-\(1\) under suitable parameter conditions and that some of them are permutation polynomials. Our constructions are very generic in the sense that they contain many known constructions as special cases. Furthermore, using the Walsh transform and trace properties of these \(n\)-to-\(1\) mappings, we construct several classes of linear codes and determine their parameters and weight distributions. The results demonstrate that some of these codes are simultaneously minimal and self-orthogonal, which makes them applicable to secret sharing schemes and quantum codes. In particular, we derive several new families of projective three-weight binary linear codes that can be used to construct association schemes.
\end{abstract}



\section{Introduction}

Let \(A\) and \(B\) be finite sets and \(f\) a mapping from \(A\) to \(B\). Let \(\#A\) denote the cardinality of \(A\). If \(n\) divides \(\#A\), then every element \(b \in B\) has either \(n\) or \(0\) preimages in \(A\); if \(n\) does not divide \(\#A\), then every element of \(B\), except for one unique element, has either \(n\) or \(0\) preimages in \(A\). This exceptional element of \(B\) has exactly \(\#A \bmod n\) preimages in \(A\). Then \(f\) is called an \(n\)-to-1 mapping \cite{N}. In particular, when \(n=1\), \(f\) is a bijection (permutation); when \(n=2\), it is a \(2\)-to-\(1\) mapping.

When \(n=1\), permutation polynomials (i.e., \(1\)-to-\(1\) mappings) over finite fields have been extensively studied for decades due to their wide applications in cryptography, coding theory, and combinatorial design \cite{lidl, bent}. A well-known and powerful tool to construct permutations is the AGW criterion proposed by Akbary, Ghioca, and Wang \cite{AGW}, which relates the permutation property of a polynomial on a finite set to its associated mapping on a smaller set. Following this criterion, a large number of generic constructions and explicit classes of permutation polynomials have been proposed, especially those of the form \(x^r h(x^{(q-1)/\ell})\) and trace-based variants (see, e.g., \cite{qu, GARG, jiangsha} and the references therein). These functions play a crucial role in the design of symmetric ciphers, such as the substitution boxes (S-boxes), and in the construction of optimal codes and orthogonal sequence sets.

When \(n=2\), \(2\)-to-\(1\) mappings over finite fields have attracted wide attention because of their close connections with cryptographic functions and coding theory. In 2019, Mesnager and Qu  provided a systematic study of \(2\)-to-\(1\) mappings over finite fields and presented several constructions by using an AGW-like criterion, permutation polynomials, linear translators, and APN functions \cite{Qu1}. They also determined all \(2\)-to-\(1\) polynomials of degree \(\le 4\) over any finite field. Subsequently, Li et al.  proved that there is no \(2\)-to-\(1\) polynomials of degree \(5\) over \(\mathbb{F}_{2^n}\) when \(n > 9\), and constructed several classes of \(2\)-to-\(1\) trinomials and quadrinomials \cite{KS}. In the same year, Yuan et al. presented another new AGW-like criterion for \(2\)-to-\(1\) mappings and obtained new constructions of the form \((x^{2^k}+x+\delta)^s+cx\)  \cite{Yuan2to1}. Notably, Carlet (see \cite{Carlet}) and Bartoli et al. (see \cite{bartoli}) established deep connections between \(2\)-to-\(1\) mappings and oval polynomials (or hyperovals), providing a geometric perspective for their construction and classification. As applications, \(2\)-to-\(1\) mappings are not only used to construct APN functions and bent functions \cite{charpin, bent, dobbertin}, but also to derive linear codes with few weights \cite{2y, WV, KC}.

When \(n>2\), the research on \(n\)-to-\(1\) mappings is relatively limited compared to the cases of \(n=1\) and \(n=2\). In 2021, Gao et al. generalized the concept to \(n\)-to-\(1\) mappings and proposed the first basic criteria \cite{Gao}. Later, an extended definition allowing a unique exceptional fiber whose size is congruent to \(\#A\bmod n\) modulo \(n\) was introduced by Bartoli et al. on finite fields \cite{bartoli}, and independently by Niu et al. on finite sets \cite{N}. Niu et al. developed an AGW-like criterion for characterizing \(n\)-to-1 mappings and classified all \(3\)-to-\(1\) polynomials of degree at most \(4\), constructing polynomials of the form \(x^r h(x^{q-1})\) \cite{N}. Recently, Qin and Yan further provided several classes of \(n\)-to-\(1\) trinomials of the form \(x^r h(x^{q-1})\) over \(\mathbb{F}_{q^2}\) \cite{qin}. Very recently, the concept was further generalized to many-to-one mappings in \cite{YY}, which allows the exceptional set to map to multiple images. In terms of applications, \(n\)-to-\(1\) mappings have been shown to be highly effective in combinatorial designs and coding theory. For instance, Xie and Heng utilized \(n\)-to-\(1\) mappings to construct difference families and optimal constant weight codes \cite{xiechenkun}. Besides, Du and Heng constructed self-orthogonal minimal linear codes with few
weights from some $n$-to-1 mappings \cite{duqin}.

Motivated by the above, this paper proposes several classes of $n$-to-$1$ functions of the form $f(x)=\Tr_{q^l/q}\left(H(x)\right)+cx$. By flexibly selecting the index sets and coefficients, this unified form encompasses four specific classes of concrete function constructions. Through a thorough analysis of the solution structure of the corresponding equation $f(x)=e$, we rigorously prove that these functions are $n$-to-$1$ mappings under appropriate parameter conditions. Furthermore, utilizing the Walsh transform and the orthogonality of additive characters, we construct several classes of few-weight linear codes and determine their weight distributions for several parameter subfamilies; for the remaining cases we give bounds on their minimum distances. Our results show that the resulting linear codes include multiple classes of minimal codes and self-orthogonal codes, which possess potential applications in secret sharing schemes, secure multi-party computation, and access structures.
 
The structure of this paper is organized as follows. Section 2 introduces the relevant preliminaries. Section 3 constructs several new \(n\)-to-\(1\) functions and permutation polynomials. Section 4 constructs several linear codes and analyzes their parameters based on the functions from Section 3. Section 5 recalls the notion of QM-equivalence and a criterion for checking it. Section 6 concludes the paper.

\section{Preliminaries}

In this section, we present some preliminaries which will be used to give our main results.

We use the following notation throughout this paper:
\begin{enumerate}
 \item[$\bullet$] $q$: $q=p^m$ for a prime $p$ and a positive integer $m$;
 \item[$\bullet$] $\mathbb{F}_{q}$: the finite field with $q$ elements;
 \item[$\bullet$] $\omega$: a primitive element of $\mathbb{F}_{q}$;
 \item[$\bullet$] $\Tr_{q^m/q}(x)$: the trace function from $\mathbb{F}_{q^m}$ onto $\mathbb{F}_{q}$;
 \item[$\bullet$] $/_{r}$: the right-hand division in the skew polynomial ring $\mathbb{F}_{q^m}[x;\sigma]$. That is, $A(x)/_{r}B(x)=R(x)\Leftrightarrow A(x)=R(x)B(x)$, where $A(x),B(x),R(x)\in\mathbb{F}_{q^m}[x;\sigma]$ and $\sigma:\mathbb{F}_{q^m}\rightarrow \mathbb{F}_{q^m}$ is the Frobenius automorphism. 
 \end{enumerate}

\subsection{Trace function}
The trace function from \(\mathbb{F}_{q^m}\) onto \(\mathbb{F}_{q}\) is defined by
\[
\Tr_{q^m/q}(x) = x + x^q + x^{q^2} + \cdots + x^{q^{m-1}}
\]
for $x\in \mathbb{F}_{q^m}$. 
It is a surjective \(\mathbb{F}_{q}\)-linear mapping and a fundamental tool in coding theory, cryptography, and sequence design. Specifically, it has been widely utilized to construct cyclic codes, special classes of linear codes, cryptographic functions, and various sequences with low correlation.

\begin{lemma}\label{Tr}
The trace function from $\mathbb{F}_{q^m}$ to $\mathbb{F}_{q}$ satisfies the following properties:
\begin{enumerate}
  \item $\Tr_{q^m/q}(\alpha+\beta)=\Tr_{q^m/q}(\alpha)+\Tr_{q^m/q}(\beta)$ for all $\alpha,\beta\in\mathbb{F}_{q^m}$;
  \item $\Tr_{q^m/q}(c\alpha)=c\Tr_{q^m/q}(\alpha)$ for any $c\in\mathbb{F}_{q}$ and $\alpha\in \mathbb{F}_{q^m}$;
  \item $\Tr_{q^m/q}(\alpha^{q})=\Tr_{q^m/q}(\alpha)$ for all $\alpha\in \mathbb{F}_{q^m}$;
  \item $\Tr_{q^m/q}(\alpha)=m \alpha$ for every element $\alpha$ belonging to $\mathbb{F}_{q}$.
\end{enumerate}
\end{lemma}

\subsection{The Skew Polynomial Ring With Automorphism $\sigma$}
\begin{definition}\cite{Wubaof}\label{skew}
Let $\sigma$ be the Frobenius automorphism of $\mathbb{F}_{q^m}$ over $\mathbb{F}_{q}$, and denote by $\mathbb{F}_{q^m}[x;\sigma]$ the set of all skew polynomials over $\mathbb{F}_{q^m}$. Addition of such polynomials is defined in the usual way, while multiplication is defined via the distributive law together with the rule
\begin{eqnarray}\label{eq2}
(ax^{i})(bx^{j})=a\sigma^{i}(b)x^{i+j}=ab^{q^{i}}x^{i+j},\ \ a,b\in \mathbb{F}_{q^m}.
\end{eqnarray}
With these operations, $\mathbb{F}_{q^m}[x;\sigma]$ forms a ring, called the skew polynomial ring over $\mathbb{F}_{q^m}$ with automorphism $\sigma$. 
\end{definition}

\begin{definition}\cite{Ore1}\label{gcrd}
When $F(x)=D_{1}(x)D_{2}(x)$, we call $D_{2}(x)$ a right-hand divisor and $D_{1}(x)$ a left-hand divisor of $F(x)$. 
\end{definition}

Let $F(x)=a_{0}x^{m_{1}}+a_{1}x^{m_{1}-1}+\cdots+a_{m_{1}}$ and $G(x)=b_{0}x^{m_{2}}+b_{1}x^{m_{2}-1}+\cdots+b_{m_{2}}\in\mathbb{F}_{q^k}[x;\sigma]$ and $m_{1}\geq m_{2}$. The difference 
\begin{eqnarray}\label{eq3skew}
F_{1}(x)=F(x)-a_{0}\sigma^{m_{1}-m_{2}}(b_{0}^{-1})x^{m_{1}-m_{2}}G(x)
\end{eqnarray}
is of degree lower than $m_{1}$. It follows that one can always perform a right-hand division
\begin{eqnarray*}
F(x)=Q(x)G(x)+R(x),
\end{eqnarray*}
where $Q(x)$ is of degree $m_{1}-m_{2}$ and the degree of $R(x)$ does not exceed $m_{2}-1$. Applying the right Euclidean algorithm based on the above right division with remainder yields the right greatest common divisor of \(F(x)\) and \(G(x)\), denoted by $\mathrm{gcrd}(F(x),G(x))$. 
Specifically, if
\begin{eqnarray*}
F(x)&=&Q_{0}(x)G(x)+F_{1}(x),\\
G(x)&=&Q_{1}(x)F_{1}(x)+F_{2}(x),\\
&\vdots&\\
F_{t-2}(x)&=&Q_{t-1}(x)F_{t-1}(x)+F_{t}(x),\\
F_{t-1}(x)&=&Q_{t}(x)F_{t}(x),
\end{eqnarray*}
then $\mathrm{gcrd}(F(x),G(x))=F_{t}(x)$.

\begin{lemma}\cite{Ore1}\label{Bezout}
If \(C(x)\in \mathbb{F}_{q^k}[x;\sigma]\) is right divisible by the right greatest common divisor \(D(x)\in  \mathbb{F}_{q^k}[x;\sigma]\) of \(F(x)\) and \(G(x)\), then there exist polynomials \(A_1(x)\in \mathbb{F}_{q^k}[x;\sigma]\) and \(A_2(x)\in \mathbb{F}_{q^k}[x;\sigma]\) such that
\begin{equation*}
C(x) = A_1(x)F(x) + A_2(x)G(x).
\end{equation*}
In particular, when \(D(x)=1\), we say that \(F(x)\) is relatively prime to \(G(x)\).
\end{lemma}

\begin{lemma}\label{pr}
Let $f(x)=\sum_{i=0}^{r}a_{i}x^{i}\in \mathbb{F}_{q}[x;\sigma]$ for a positive integer $r$, where $q=2^k$ and $\sigma$ is the Frobenius automorphism of $\mathbb{F}_{q}$ over $\mathbb{F}_{2}$. If $\operatorname{gcrd}\left(f(x),x^k+1\right)=1$, then we have $\operatorname{gcrd}\left(f(x),\left(x^k+1\right)^l\right)=1$ for all positive integers $l$.
\end{lemma}

\begin{proof}
Firstly, we prove that \(f(x)\) and \(x^k+1\) commute with each other.
We have
\begin{eqnarray*}
f(x) \left(x^k+1\right)=\left(\sum_{i=0}^r a_{i}x^{i}\right)x^k+\sum_{i=0}^r a_{i}x^{i}=\sum_{i=0}^r a_{i}x^{k+i}+\sum_{i=0}^r a_{i}x^{i},
\end{eqnarray*}
and
\begin{eqnarray*}
\left(x^k+1\right) f(x) =x^k\left(\sum_{i=0}^r a_{i}x^{i}\right)+\sum_{i=0}^r a_{i}x^{i}=\sum_{i=0}^r\left(a_{i}\right)^{2^k}x^{k+i}+\sum_{i=0}^r a_{i}x^{i}.
\end{eqnarray*}
Since $a_{i}\in \mathbb{F}_{q}$ with $q=2^k$, we derive $\left(a_{i}\right)^{2^k}=a_{i}$. 
It follows that $f(x)\left(x^k+1\right)=\left(x^k+1\right)f(x)$. 

According to Lemma \ref{Bezout}, since \(\mathrm{gcrd}(f(x), x^k+1) = 1\), there exist \(A(x), B(x) \in \mathbb{F}_{q}[x;\sigma]\) such that
\begin{equation*}
1 = A(x)f(x) + B(x)(x^k+1).
\end{equation*}
Right-multiplying both sides by \(x^k+1\) yields
\begin{equation*}
x^k+1 = A(x)f(x)(x^k+1) + B(x)(x^k+1)^2.
\end{equation*}
Then, left-multiplying this equation by \(B(x)\) gives
\begin{equation*}
B(x)(x^k+1) = B(x)A(x)f(x)(x^k+1) + B(x)^2(x^k+1)^2.
\end{equation*}
From these two equations, we deduce that
\begin{align*}
1 + A(x)f(x) &= B(x)(x^k+1) \\
&= B(x)A(x)f(x)(x^k+1) + B(x)^2(x^k+1)^2 \\
&= B(x)A(x)(x^k+1)f(x) + B(x)^2(x^k+1)^2.
\end{align*}
Rearranging the terms, we obtain
\begin{equation*}
1 = \left[A(x) + B(x)A(x)(x^k+1)\right]f(x) + B(x)^2(x^k+1)^2.
\end{equation*}
By Lemma \ref{Bezout}, we conclude that \(\mathrm{gcrd}(f(x), (x^k+1)^2) = 1\).
Repeating the same argument with \(x^k+1\) replaced by its successive squares shows that \(\mathrm{gcrd}(f(x), (x^k+1)^{2^r}) = 1\) for every integer \(r\geq0\). For any positive integer \(l\), choose \(r\) with \(2^r\geq l\). Since \(x^k+1\) is central in \(\mathbb{F}_q[x;\sigma]\), any common right divisor of \(f(x)\) and \((x^k+1)^l\) would also right-divide \((x^k+1)^{2^r}\). Hence \(\mathrm{gcrd}(f(x), (x^k+1)^l) = 1\) for all positive integers \(l\).
\end{proof}

\subsection{Linearized polynomial}

Both in theory and in applications, the linearized polynomials introduced below are of great importance. A useful feature of these polynomials is the structure of their root set, which facilitates the determination of the roots. As usual, let \(q\) denote a prime power.

\begin{definition}\cite{lidl}\label{linear1}
A polynomial of the form 
\begin{equation*}
L(x)=\sum_{i=0}^{r}\alpha_{i}x^{q^{i}},
\end{equation*}
with coefficients in an extension field \(\mathbb{F}_{q^m}\) of \(\mathbb{F}_{q}\), is called a $q$-linearized polynomial, or a \(q\)-polynomial, over \(\mathbb{F}_{q^m}\).
\end{definition}

\begin{definition}\cite{lidl}\label{linear2}
The polynomials
\begin{equation}\label{eq4assoc}
L(x)=\sum_{i=0}^{r}\alpha_{i}x^{q^{i}} \quad \text{and} \quad l(x)=\sum_{i=0}^{r}\alpha_{i}x^{i} 
\end{equation}
over \(\mathbb{F}_{q^m}\) are called \(q\)-associates of each other. More specifically, \(l(x)\) is the conventional \(q\)-associate of \(L(x)\), and \(L(x)\) is the linearized \(q\)-associate of \(l(x)\).
\end{definition}

\begin{lemma}\cite[pp. 112--114]{lidl}\label{root}
Let \(L(x)\) be a linearized polynomial over \(\mathbb{F}_{q^m}\). Denote its kernel by 
\begin{equation*}
K=\ker L=\left\{x\in \mathbb{F}_{q^m} \mid L(x)=0\right\}.
\end{equation*}
The kernel \(K\) forms an \(\mathbb{F}_{q}\)-linear subspace. Suppose \(\dim_{\mathbb{F}_{q}}K=t\). Then the cardinality of \(K\) satisfies \(|K|=q^t\). Furthermore, the following properties hold.
\begin{enumerate}
  \item If \(\alpha\) belongs to the image set \(\operatorname{Im}(L)\) of \(L\), then the equation \(L(x)=\alpha\) has exactly \(q^t\) solutions.
  \item If \(\alpha\) is not contained in \(\operatorname{Im}(L)\), then the equation has no solution.
\end{enumerate}
\end{lemma}

The following lemma provides a useful tool for determining the number of roots of a linearized polynomial.

\begin{lemma}\cite{Wubaof}\label{wubaof}
For any linearized polynomial \(L(x)\in\mathbb{F}_{q^m}[x]\), denote its associated polynomial by \(l(x)\). Then the number of roots of \(L(x)\) in \(\mathbb{F}_{q^m}\) equals \(q^{\ell}\) if and only if \(\deg(\mathrm{gcrd}(l(x),x^m-1))=\ell\).
\end{lemma}

\subsection{Roots of low-degree polynomials}
A cubic polynomial $f$ over $\mathbb{F}_{2^m}$ is written as $f=(1,1,1)$ when it splits into three affine factors, as $f=(1,2)$ when it factors into an affine polynomial and an irreducible quadratic, and as $f=(3)$ when it is irreducible. A quartic polynomial can be classified similarly according to its factorization into affine factors, i.e. as $(1,1,1,1)$, $(1,1,2)$, $(2,2)$, $(1,3)$, or $(4)$.

\begin{lemma}\cite{lidl}\label{2degree}
Let $u,v\in \mathbb{F}_{2^m}$, $u\neq0$. The quadratic equation $x^2+ux+v=0$ has solutions in $\mathbb{F}_{2^m}$ if and only if $\Tr_{2^m/2}\left(\frac{v}{u^2}\right)=0$.
\end{lemma}

\begin{lemma}\cite{berlekamp1967,williams1975}\label{3degree1}
Let $a,b\in \mathbb{F}_{2^m}^{*}$ and $f(x)=x^3+ax+b$, and let $y_{1},y_{2}$ be the two roots of $h(y)=y^2+by+a^3$. Then
\begin{enumerate}
  \item $f=(1,1,1)$ if and only if $\Tr_{2^m/2}\left(\frac{a^3}{b^2}\right)=\Tr_{2^m/2}(1)$ and $y_{1},y_{2}$ are cubes in $\mathbb{F}_{2^m}$ (respectively, $\mathbb{F}_{2^{2m}}$) for even (respectively, odd) $m$;
  \item $f=(1,2)$ if and only if $\Tr_{2^m/2}\left(\frac{a^3}{b^2}\right)\neq\Tr_{2^m/2}(1)$;
  \item $f=(3)$ if and only if $\Tr_{2^m/2}\left(\frac{a^3}{b^2}\right)=\Tr_{2^m/2}(1)$ and $y_{1},y_{2}$ are not cubes in $\mathbb{F}_{2^m}$ (respectively, $\mathbb{F}_{2^{2m}}$) for even (respectively, odd) $m$.
\end{enumerate}
\end{lemma}

\begin{lemma}\cite{williams1975}\label{3degree2}
Let $f(x)=x^3+ax+b\in \mathbb{F}_{2^m}[x]$ with $a,b\neq0$. If $y_{1}$ is a solution to the equation $y^2+by+a^3=0$ and $\epsilon$ is a solution to the equation $x^3=y_{1}$, then $r=\epsilon+\frac{a}{\epsilon}$ is a solution to the equation $f(x)=0$.
\end{lemma}

\begin{lemma}\cite{leonard1972}\label{4degree}
Let $f(x)=x^4+a_{2}x^2+a_{1}x+a_{0}$, where $a_{i}\in\mathbb{F}_{2^m}$ and $a_{0}a_{1}\neq0$, and let $f_{1}(y)=y^3+a_{2}y+a_{1}$. The solutions of $f_{1}(y)=0$ in $\mathbb{F}_{2^m}$ are denoted by $r_{1},r_{2},r_{3}$ (if they exist), and we set $w_{i}=a_{0}\frac{r_{i}^2}{a_{1}^2}$. Then
\begin{enumerate}
  \item $f=(1,1,1,1)$ if and only if $f_{1}=(1,1,1)$ and $\Tr_{2^m/2}\left(w_{1}\right)=\Tr_{2^m/2}\left(w_{2}\right)=\Tr_{2^m/2}\left(w_{3}\right)=0$;
  \item $f=(2,2)$ if and only if $f_{1}=(1,1,1)$, $\Tr_{2^m/2}\left(w_{1}\right)=0$ and $\Tr_{2^m/2}\left(w_{2}\right)=\Tr_{2^m/2}\left(w_{3}\right)=1$;
  \item $f=(1,3)$ if and only if $f_{1}=(3)$;
  \item $f=(1,1,2)$ if and only if $f_{1}=(1,2)$ and $\Tr_{2^m/2}\left(w_{1}\right)=0$;
  \item $f=(4)$ if and only if $f_{1}=(2)$ and $\Tr_{2^m/2}\left(w_{1}\right)=1$.
\end{enumerate}
\end{lemma}

\begin{definition}\cite{lidl1993}\label{dickson}
Let $r$ be a positive integer, $q$ be a prime or a power of prime, and $a\in \mathbb{F}_{q}$. The $r$-th degree Dickson polynomial of the first kind over $\mathbb{F}_{q}$ is defined as 
\begin{eqnarray*}
D_{r}(x,a)=\sum_{i=0}^{\lfloor\frac{r}{2}\rfloor}\frac{r}{r-i}\binom{r-i}{i}(-a)^ix^{r-2i}.
\end{eqnarray*}
\end{definition}

\begin{lemma}\cite{lidl1993}\label{permdickson}
For $a\neq0$, $D_{r}(x,a)$ is a permutation polynomial over $\mathbb{F}_{q}$ if and only if $\text{gcd}\left(r,q^2-1\right)=1$.
\end{lemma}

\subsection{Self-Orthogonal Codes and Minimal Linear Codes}
For a prime power \(q\) and a positive integer \(v\), the (Hamming) distance between two vectors \(\boldsymbol{c} = (c_1, \dots, c_v)\) and \(\boldsymbol{c}' = (c_1', \dots, c_v') \in \mathbb{F}_q^v\) is the number of coordinates in which they differ. A \(q\)-ary \([v, \kappa, d]\) code \(\mathcal{C}\) is a \(\kappa\)-dimensional subspace of \(\mathbb{F}_{q}^v\) with minimum distance \(d\). Vectors in \(\mathcal{C}\) are called codewords. The dual code of \(\mathcal{C}\), denoted by \(\mathcal{C}^{\perp}\), is defined as
\[
\mathcal{C}^{\perp} := \left\{ x \in \mathbb{F}_{q}^v \mid x \cdot y = 0 \text{ for all } y \in \mathcal{C} \right\},
\]
which is an \([v, v-\kappa]\) code, where \(\cdot\) denotes the standard dot product.
If $\mathcal{C}\subseteq\mathcal{C}^{\bot}$, then $\mathcal{C}$ is called a self-orthogonal code, that is, $\mathbf{a}\cdot\mathbf{b}=0$ for any codewords $\mathbf{a},\ \mathbf{b}\in \mathcal{C}$. In particular, if $\mathcal{C}=\mathcal{C}^{\bot}$, then $\mathcal{C}$ is said to be self-dual. 
The following gives a sufficient condition for a binary linear code to be self-orthogonal.

\begin{lemma}\cite{WV}\label{self}
Let $\mathcal{C}$ be a binary linear code. If every codeword in $\mathcal{C}$ has Hamming weight divisible by $4$, then $\mathcal{C}$ is self-orthogonal, i.e., $\mathcal{C}\subseteq\mathcal{C}^{\perp}$.
\end{lemma}

The \emph{support} of a vector \(\mathbf{u}=(u_1,u_2,\ldots,u_v) \in \mathbb{F}_{q}^v\), denoted by \(\mathrm{Supp}(\mathbf{u})\), is defined as the set of indices of its nonzero coordinates, i.e., \(\mathrm{Supp}(\mathbf{u}) = \{1\leq i \leq v\mid u_i \neq 0\}\). A vector \(\mathbf{u}\) is said to \emph{cover} another vector \(\mathbf{v}\) if \(\mathrm{Supp}(\mathbf{v}) \subseteq \mathrm{Supp}(\mathbf{u})\), denoted by \(\mathbf{v} \preceq \mathbf{u}\). 
A codeword \(\mathbf{c}\) in a linear code \(\mathcal{C}\) is called minimal if the only codewords it covers are its scalar multiples \(a\mathbf{c}\) with \(a \in \mathbb{F}_{q}\). A linear code \(\mathcal{C}\) is called \emph{minimal} if every codeword in \(\mathcal{C}\) is minimal. The following  provides a sufficient condition for a linear code to be minimal.
\begin{lemma}\label{min}\cite{Heng1}
 Let \(\mathcal{C}\) be a linear code over \(\mathbb{F}_{q}\). Let \(w_{\mathrm{min}}\) and \(w_{\mathrm{max}}\) denote the minimum and maximum Hamming weights of nonzero codewords in \(\mathcal{C}\), respectively. If
\begin{eqnarray}\label{eq5min}
\frac{w_{\mathrm{min}}}{w_{\mathrm{max}}}>\frac{q-1}{q},
\end{eqnarray}
then \(\mathcal{C}\) is minimal.
\end{lemma}

\subsection{The Pless power moments}
For an $[v,\kappa,d]$ linear code $\mathcal{C}$ over $\mathbb{F}_{q}$, the weight of $\mathbf{c}_{i}=\left(c_{1},c_{2},\cdots,c_{v}\right)$ is defined to be the number of nonzero $c_{i}$. Denote by $A_{i}$ the number of codewords with weight $i$ in $\mathcal{C}$, and by $B_{i}$ the number of codewords with weight $i$ in $\mathcal{C}^{\bot}$. The first four Pless power moments are presented for $q=2$ as follows \cite{WV}:
\begin{eqnarray*}
\sum_{j=0}^{v}A_{j}&=&2^{\kappa},\\
\sum_{j=0}^{v}jA_{j}&=&2^{\kappa-1}\left(v-B_{1}\right),\\
\sum_{j=0}^{v}j^{2}A_{j}&=&2^{\kappa-2}\left(v(v+1)-2(v+1)B_{1}+2B_{2}\right),\\
\sum_{j=0}^{v}j^{3}A_{j}&=&2^{\kappa-3}\left(v^{2}(v+3)-\left(3v^{2}+3v-2\right)B_{1}+6vB_{2}-6B_{3}\right).
\end{eqnarray*}
The Pless power moments provide a powerful tool for determining the minimum weight of the dual of a linear code.

\section{New classes of $n$-to-1 mappings}\label{section3}

In this section, we construct four new classes of $n$-to-$1$ mappings.

\subsection{The first class of $n$-to-1 mappings}
In this subsection, we study the mapping $f(x)=\Tr_{q^l/q}\left(c_{1}x+c_{2}x^2+c_{3}x^4+c_{4}x^{q+1}+c_{5}x^{\frac{q^2+q}{2}}\right)+c_{6}x$. 

\begin{theorem}\label{q2q1}
Let $f(x)=\Tr_{q^l/q}\left(c_{1}x+c_{2}x^2+c_{3}x^4+c_{4}x^{q+1}+c_{5}x^{\frac{q^2+q}{2}}\right)+c_{6}x$, where $q=2^k$, $c_{1},c_{2},c_{3}\in\mathbb{F}_{q^l}$, $c_{4},c_{5}\in\mathbb{F}_{q}$, $c_{6}\in \mathbb{F}_{q}^{*}$ and $\mathbb{F}_{q}^{*}=\langle\omega_{2}\rangle$, $\mathbb{F}_{q^2}^{*}=\langle\omega_{1}\rangle$. Denote by 
\begin{eqnarray*}
T_{1}&=&\frac{\left(\Tr_{q^l/q}\left(c_{1}\right)+c_{6}+lc_{5}\right)}{\Tr_{q^l/q}\left(c_{3}\right)},\\
T_{2}&=&\Tr_{2^k/2}\left(\frac{\left(\Tr_{q^l/q}\left(c_{2}\right)+lc_{4}\right)^3}{\Tr_{q^l/q}\left(c_{3}\right)\left(\Tr_{q^l/q}\left(c_{1}\right)^2+\left(c_{6}\right)^2+\left(lc_{5}\right)^2\right)}\right),
\end{eqnarray*}
$P=\Tr_{q^l/q}\left(c_{2}\right)+lc_{4}$, and $Q=lc_{5}+c_{6}+\Tr_{q^l/q}\left(c_{1}\right)$. Let $y$ be a solution of the equation
\begin{eqnarray*}
y^2+\frac{\left(c_{6}\right)^3Q}{\Tr_{q^l/q}\left(c_{3}\right)}y+\frac{\left(c_{6}\right)^6P^3}{\left(\Tr_{q^l/q}\left(c_{3}\right)\right)^3}=0.
\end{eqnarray*}
Then the following hold. 
\begin{enumerate}
\item When $\Tr_{q^l/q}\left(c_{3}\right)=0$, $f(x)$ is a
\begin{eqnarray*}
  \begin{cases}
  \text{$q$-to-$1$ function} & \mbox{if }P=0,\quad Q=0,\\
  \text{permutation function} & \mbox{if }P=0,\quad Q\neq0\ or\ P\neq0,\quad Q=0,\\
  \text{$2$-to-$1$ function} & \mbox{if }P\neq0,\quad Q\neq0.
  \end{cases}
\end{eqnarray*}
\item When $\Tr_{q^l/q}\left(c_{3}\right)\neq0$, the function type of $f(x)$ is shown in Table \ref{table1}.
\end{enumerate}
\end{theorem}

\begin{table}[h]
  \centering{\caption{The type of the function $f(x)$ in Theorem \ref{q2q1}}\label{table1}}%
  \begin{tabular}{ccccccc}
  \hline
  $P$ & $Q$ & $y$ & $k$ & $T_{1}$ & $T_{2}$ & function type\\
  \hline
  $P=0$ & $Q=0$ & - & - & - & - & permutation \\
  $P=0$ & $Q\neq0$ & - & odd & - & - & $2$-to-$1$\\
  $P=0$ & $Q\neq0$ & - & even & $T_{1}\in \langle\omega_{2}^3\rangle$ & - & $4$-to-$1$\\
  $P=0$ & $Q\neq0$ & - & even & $T_{1}\notin \langle\omega_{2}^3\rangle$ & - & permutation\\
  $P\neq0$ & $Q=0$ & - & - & - & - & $2$-to-$1$\\
  $P\neq0$ & $Q\neq0$ & - & - & - & $T_{2}\neq\Tr_{2^k/2}(1)$ & $2$-to-$1$\\
  $P\neq0$ & $Q\neq0$ & $y\in \langle\omega_{1}^3\rangle$ & odd & - & $T_{2}=\Tr_{2^k/2}(1)$ & $4$-to-$1$\\
  $P\neq0$ & $Q\neq0$ & $y\notin \langle\omega_{1}^3\rangle$ & odd & - & $T_{2}=\Tr_{2^k/2}(1)$ & permutation\\
  $P\neq0$ & $Q\neq0$ & $y\in \langle\omega_{2}^3\rangle$ & even & - & $T_{2}=\Tr_{2^k/2}(1)$ & $4$-to-$1$\\
  $P\neq0$ & $Q\neq0$ & $y\notin \langle\omega_{2}^3\rangle$ & even & - & $T_{2}=\Tr_{2^k/2}(1)$ & permutation\\
  \hline
  \end{tabular} 
\end{table}

\begin{proof}
Since the mapping $x\rightarrow x^2$ is bijective over $\mathbb{F}_{q^l}$, replacing $x$ with $x^2$ keeps the number of solutions unchanged. Then 
\begin{eqnarray}\label{eq3}
  f(x)=\Tr_{q^l/q}\left(c_{1}x^2+c_{2}x^4+c_{3}x^8+c_{4}x^{2q+2}+c_{5}x^{q^2+q}\right)+c_{6}x^2.
\end{eqnarray}
We consider the number of solutions to $f(x)=e$ for arbitrary $e\in \mathbb{F}_{q^l}$. 
Let $u:=c_{6}x^2+e=\Tr_{q^l/q}\left(c_{1}x^2+c_{2}x^4+c_{3}x^8+c_{4}x^{2q+2}+c_{5}x^{q^2+q}\right)\in \mathbb{F}_{q}$. Then $x=\left(\frac{u+e}{c_{6}}\right)^{\frac{1}{2}}$ because $c_{6}\neq0$. Since $u,c_{4},c_{5}\in \mathbb{F}_{q}$ and $c_{6}\in\mathbb{F}_{q}^{*}$, we have
\begin{eqnarray*}
x^2=\left(\left(\frac{u+e}{c_{6}}\right)^{\frac{1}{2}}\right)^2&=&\frac{u+e}{c_{6}},\\
x^4=\frac{u^2+e^2}{\left(c_{6}\right)^2},&&x^8=\frac{u^4+e^4}{\left(c_{6}\right)^4},\\
x^{2q+2}=\left(\frac{u+e}{c_{6}}\right)^{q+1}&=&\frac{u^2+u^qe+ue^q+e^{q+1}}{\left(c_{6}\right)^2},\\
x^{q^2+q}=\left(\frac{u+e}{c_{6}}\right)^{\frac{q^2+q}{2}}&=&\frac{\left(u^2+\left(e^{q^2}+e^{q}\right)u+e^{q^2+q}\right)^\frac{1}{2}}{c_{6}}.
\end{eqnarray*}
Substituting the above expressions into Equation (\ref{eq3}), we obtain
\begin{eqnarray}\label{eq4}
\nonumber u&=&\Tr_{q^l/q}\left(c_{1}\frac{u+e}{c_{6}}+c_{2}\frac{u^2+e^2}{\left(c_{6}\right)^2}+c_{3}\frac{u^4+e^4}{\left(c_{6}\right)^4}+c_{4}\frac{u^2+\left(e^q+e\right)u+e^{q+1}}{\left(c_{6}\right)^2}+\right.\\
\nonumber&&\left.c_{5}\frac{\left(u^2+\left(e^{q^2}+e^{q}\right)u+e^{q^2+q}\right)^\frac{1}{2}}{c_{6}}\right)\\
\nonumber&=&\frac{\Tr_{q^l/q}\left(c_{1}\right)}{c_{6}}u+\frac{\Tr_{q^l/q}\left(c_{1}e\right)}{c_{6}}+\frac{\Tr_{q^l/q}\left(c_{2}\right)}{\left(c_{6}\right)^2}u^2+\frac{\Tr_{q^l/q}\left(c_{2}e^2\right)}{\left(c_{6}\right)^2}+\frac{\Tr_{q^l/q}\left(c_{3}\right)}{\left(c_{6}\right)^4}u^4\\
&&+\frac{\Tr_{q^l/q}\left(c_{3}e^4\right)}{\left(c_{6}\right)^4}+\frac{lc_{4}}{\left(c_{6}\right)^2}u^2+\frac{c_{4}}{\left(c_{6}\right)^2}\Tr_{q^l/q}\left(e^{q+1}\right)+\frac{lc_{5}}{c_{6}}u+\frac{c_{5}}{c_{6}}\Tr_{q^l/q}\left(e^{\frac{q^2+q}{2}}\right).
\end{eqnarray}

\textbf{Case 1.}\quad $l$ even.

When $l$ is even, Equation (\ref{eq4}) can be rearranged as
\begin{eqnarray}\label{eq5}
\nonumber&&\Tr_{q^l/q}\left(c_{3}\right)u^4+\left(c_{6}\right)^2\Tr_{q^l/q}\left(c_{2}\right)u^2+\left(c_{6}\right)^3\left(\Tr_{q^l/q}\left(c_{1}\right)+c_{6}\right)u\\
\nonumber&+&\left(c_{6}\right)^3\Tr_{q^l/q}\left(c_{1}e\right)+\left(c_{6}\right)^2\Tr_{q^l/q}\left(c_{2}e^2\right)+\Tr_{q^l/q}\left(c_{3}e^4\right)\\
&+&c_{4}\left(c_{6}\right)^2\Tr_{q^l/q}\left(e^{q+1}\right)+c_{5}\left(c_{6}\right)^3\Tr_{q^l/q}\left(e^{\frac{q^2+q}{2}}\right)=0.
\end{eqnarray}
According to Lemma \ref{root}, Equation (\ref{eq5}) is an affine linearized polynomial over $\mathbb{F}_{2^k}$. Hence we consider the roots of the homogeneous equation 
\begin{eqnarray*}
\Tr_{q^l/q}\left(c_{3}\right)u^4+\left(c_{6}\right)^2\Tr_{q^l/q}\left(c_{2}\right)u^2+\left(c_{6}\right)^3\left(\Tr_{q^l/q}\left(c_{1}\right)+c_{6}\right)u=0.
\end{eqnarray*}
Thus $u=0$ or 
\begin{eqnarray}\label{eq6}
\Tr_{q^l/q}\left(c_{3}\right)u^3+\left(c_{6}\right)^2\Tr_{q^l/q}\left(c_{2}\right)u+\left(c_{6}\right)^3\left(\Tr_{q^l/q}\left(c_{1}\right)+c_{6}\right)=0.
\end{eqnarray}
Let $N_{1}$ denote the number of distinct nonzero solutions of Equation (\ref{eq6}). We classify the value of $N_{1}$ according to the conditions on coefficients $c_{i}$ and the parity of integer $k$.

\quad\textbf{Case 1.1}\quad $\Tr_{q^l/q}\left(c_{3}\right)=0$.

If $\Tr_{q^l/q}\left(c_{2}\right)=0$ and $\Tr_{q^l/q}\left(c_{1}\right)=c_{6}$, all coefficients on the left-hand side vanish, so Equation (\ref{eq6}) holds for any $u\in \mathbb{F}_{2^k}$, which yields $N_{1}=2^k-1$.

If the two conditions are not satisfied simultaneously, there are two remaining cases. When $\Tr_{q^l/q}\left(c_{2}\right)=0$ and $\Tr_{q^l/q}\left(c_{1}\right)\neq c_{6}$, Equation (\ref{eq6}) reduces to
\begin{eqnarray*}
\left(c_{6}\right)^3\left(\Tr_{q^l/q}\left(c_{1}\right)+c_{6}\right)=0.
\end{eqnarray*}
Then Equation (\ref{eq6}) never holds, hence $N_{1}=0$.

When $\Tr_{q^l/q}\left(c_{2}\right)\neq0$ and $\Tr_{q^l/q}\left(c_{1}\right)= c_{6}$, Equation (\ref{eq6}) reduces to
\begin{eqnarray*}
\left(c_{6}\right)^2\Tr_{q^l/q}\left(c_{2}\right)u=0.
\end{eqnarray*}
Then Equation (\ref{eq6}) holds only when $u=0$, hence $N_{1}=0$.

If $\Tr_{q^l/q}\left(c_{2}\right)\neq0$ and $\Tr_{q^l/q}\left(c_{1}\right)\neq c_{6}$, Equation (\ref{eq6}) reduces to
\begin{eqnarray*}
u=\frac{c_{6}\left(\Tr_{q^l/q}\left(c_{1}\right)+c_{6}\right)}{\Tr_{q^l/q}\left(c_{2}\right)}.
\end{eqnarray*}
It is obvious that $N_{1}=1$.

\quad\textbf{Case 1.2}\quad $\Tr_{q^l/q}\left(c_{3}\right)\neq0$.

Since $\Tr_{q^l/q}\left(c_{3}\right)\neq0$, multiplying both sides of Equation (\ref{eq6}) by $\frac{1}{\Tr_{q^l/q}\left(c_{3}\right)}$, we obtain 
\begin{eqnarray}\label{eq7}
u^3+\frac{\left(c_{6}\right)^2\Tr_{q^l/q}\left(c_{2}\right)}{\Tr_{q^l/q}\left(c_{3}\right)}u+\frac{\left(c_{6}\right)^3\left(\Tr_{q^l/q}\left(c_{1}\right)+c_{6}\right)}{\Tr_{q^l/q}\left(c_{3}\right)}=0.
\end{eqnarray}

If $\Tr_{q^l/q}\left(c_{2}\right)=0$ and $\Tr_{q^l/q}\left(c_{1}\right)=c_{6}$, Equation (\ref{eq7}) reduces to $u^3=0$. Thus Equation (\ref{eq7}) holds only for $u=0$, which yields $N_{1}=0$.

If the two conditions are not satisfied simultaneously, there are two remaining cases. When $\Tr_{q^l/q}\left(c_{2}\right)=0$ and $\Tr_{q^l/q}\left(c_{1}\right)\neq c_{6}$, Equation (\ref{eq7}) reduces to
\begin{eqnarray}\label{u^3}
u^3+\left(c_{6}\right)^3\frac{\left(\Tr_{q^l/q}\left(c_{1}\right)+c_{6}\right)}{\Tr_{q^l/q}\left(c_{3}\right)}=0.
\end{eqnarray}
When $k$ is odd, Equation (\ref{u^3}) has exactly one nonzero solution, hence $N_{1}=1$. When $k$ is even, if $\frac{\left(\Tr_{q^l/q}\left(c_{1}\right)+c_{6}\right)}{\Tr_{q^l/q}\left(c_{3}\right)}\in\langle\omega_{2}^3\rangle$,
then Equation (\ref{u^3}) has three distinct nonzero solutions, hence $N_{1}=3$; if $\frac{\left(\Tr_{q^l/q}\left(c_{1}\right)+c_{6}\right)}{\Tr_{q^l/q}\left(c_{3}\right)}\notin\langle\omega_{2}^3\rangle$,
then Equation (\ref{u^3}) has no solutions, hence $N_{1}=0$.
When $\Tr_{q^l/q}\left(c_{2}\right)\neq0$ and $\Tr_{q^l/q}\left(c_{1}\right)= c_{6}$, Equation (\ref{eq7}) reduces to
\begin{eqnarray*}
&&u^3+\left(c_{6}\right)^2\frac{\Tr_{q^l/q}\left(c_{2}\right)}{\Tr_{q^l/q}\left(c_{3}\right)}u\\
&=&u\left(u^2+\left(c_{6}\right)^2\frac{\Tr_{q^l/q}\left(c_{2}\right)}{\Tr_{q^l/q}\left(c_{3}\right)}\right)\\
&=&0.
\end{eqnarray*}
Then Equation (\ref{eq7}) has exactly one nonzero solution in characteristic $2$, hence $N_{1}=1$.

If $\Tr_{q^l/q}\left(c_{2}\right)\neq0$ and $\Tr_{q^l/q}\left(c_{1}\right)\neq c_{6}$, according to Lemma \ref{3degree1}, there exists one nonzero solution to Equation (\ref{eq7}) when
\begin{eqnarray*}
\Tr_{2^k/2}\left(\frac{\Tr_{q^l/q}\left(c_{2}\right)^3}{\Tr_{q^l/q}\left(c_{3}\right)\left(\Tr_{q^l/q}\left(c_{1}\right)^2+\left(c_{6}\right)^2\right)}\right)\neq\Tr_{2^k/2}(1).
\end{eqnarray*}
Hence $N_{1}=1$.
Let $\frac{\left(c_{6}\right)^3\left(\Tr_{q^l/q}\left(c_{1}\right)+c_{6}\right)}{\Tr_{q^l/q}\left(c_{3}\right)}=A_{1}$ and $\frac{\left(c_{6}\right)^6\left(\Tr_{q^l/q}\left(c_{2}\right)\right)^3}{\left(\Tr_{q^l/q}\left(c_{3}\right)\right)^3}=B_{1}$. Then we have
\begin{eqnarray*}
h_{1}(y)=y^2+\frac{\left(c_{6}\right)^3\left(\Tr_{q^l/q}\left(c_{1}\right)+c_{6}\right)}{\Tr_{q^l/q}\left(c_{3}\right)}y+\frac{\left(c_{6}\right)^6\left(\Tr_{q^l/q}\left(c_{2}\right)\right)^3}{\left(\Tr_{q^l/q}\left(c_{3}\right)\right)^3}=y^2+A_{1}y+B_{1}.
\end{eqnarray*}
Suppose $y_{1}$ and $y_{2}$ are two distinct solutions of $h_{1}(y)=0$. Since $B_{1}\neq0$, both $y_{1}$ and $y_{2}$ are nonzero. By Vieta's formulas, $y_{1}+y_{2}=A_{1}$ and $y_{1}y_{2}=B_{1}$. Hence $y_{1}$ and $y_{2}$ are either both cubes in $\mathbb{F}_{2^k}$ (or $\mathbb{F}_{2^{2k}}$ when $k$ is odd), or neither is a cube in the corresponding field.
Now we assume
\begin{eqnarray*}
\Tr_{2^k/2}\left(\frac{\Tr_{q^l/q}\left(c_{2}\right)^3}{\Tr_{q^l/q}\left(c_{3}\right)\left(\Tr_{q^l/q}\left(c_{1}\right)^2+\left(c_{6}\right)^2\right)}\right)=\Tr_{2^k/2}(1).
\end{eqnarray*}
When $k$ is odd, $\omega_{1}$ is a generator of $\mathbb{F}_{2^{2k}}^{*}$, and $\langle\omega_{1}^3\rangle$ denotes the multiplicative subgroup generated by $\omega_{1}^3$. If $y_{1}\in\langle\omega_{1}^3\rangle$, then $N_{1}=3$; if $y_{1}\notin\langle\omega_{1}^3\rangle$, then $N_{1}=0$.
When $k$ is even, $\omega_{2}$ is a generator of $\mathbb{F}_{2^{k}}^{*}$, and $\langle\omega_{2}^3\rangle$ denotes the multiplicative subgroup generated by $\omega_{2}^3$. If $y_{1}\in\langle\omega_{2}^3\rangle$, then $N_{1}=3$; if $y_{1}\notin\langle\omega_{2}^3\rangle$, then $N_{1}=0$.

\textbf{ Case 2.}\quad $l$ odd.

When $l$ is odd, Equation (\ref{eq4}) can be rearranged as
\begin{eqnarray}\label{eq8}
\nonumber&\Tr_{q^l/q}\left(c_{3}\right)u^4+\left(c_{6}\right)^2\left(\Tr_{q^l/q}\left(c_{2}\right)+c_{4}\right)u^2+\left(c_{6}\right)^3\left(\Tr_{q^l/q}\left(c_{1}\right)+c_{6}+c_{5}\right)u\\
\nonumber&+\left(c_{6}\right)^3\Tr_{q^l/q}\left(c_{1}e\right)+\left(c_{6}\right)^2\Tr_{q^l/q}\left(c_{2}e^2\right)+\Tr_{q^l/q}\left(c_{3}e^4\right)+c_{4}\left(c_{6}\right)^2\Tr_{q^l/q}\left(e^{q+1}\right)\\
&+c_{5}\left(c_{6}\right)^3\Tr_{q^l/q}\left(e^{\frac{q^2+q}{2}}\right)=0.
\end{eqnarray}
According to Lemma \ref{root}, Equation (\ref{eq8}) is an affine linearized polynomial over $\mathbb{F}_{2^k}$. Hence we first find the roots of the homogeneous equation 
\begin{eqnarray*}
\Tr_{q^l/q}\left(c_{3}\right)u^4+\left(c_{6}\right)^2\left(\Tr_{q^l/q}\left(c_{2}\right)+c_{4}\right)u^2+\left(c_{6}\right)^3\left(\Tr_{q^l/q}\left(c_{1}\right)+c_{6}+c_{5}\right)u=0.
\end{eqnarray*}
Thus $u=0$ or 
\begin{eqnarray}\label{eq9}
\Tr_{q^l/q}\left(c_{3}\right)u^3+\left(c_{6}\right)^2\left(\Tr_{q^l/q}\left(c_{2}\right)+c_{4}\right)u+\left(c_{6}\right)^3\left(\Tr_{q^l/q}\left(c_{1}\right)+c_{6}+c_{5}\right)=0.
\end{eqnarray}
Let $N_{2}$ denote the number of distinct nonzero solutions of Equation (\ref{eq9}). We classify the value of $N_{2}$ according to the conditions on coefficients $c_{i}$ and the parity of integer $k$.

\textbf{Case 2.1}\quad $\Tr_{q^l/q}\left(c_{3}\right)=0$.

If $\Tr_{q^l/q}\left(c_{2}\right)=c_{4}$ and $\Tr_{q^l/q}\left(c_{1}\right)+c_{6}+c_{5}=0$, all coefficients on the left-hand side vanish, so Equation (\ref{eq9}) holds for any $u\in \mathbb{F}_{2^k}$, which yields $N_{2}=2^k-1$.

If the two conditions are not satisfied simultaneously, there are two remaining cases. When $\Tr_{q^l/q}\left(c_{2}\right)=c_{4}$ and $\Tr_{q^l/q}\left(c_{1}\right)+c_{6}+c_{5}\neq0$, Equation (\ref{eq9}) reduces to
\begin{eqnarray*}
 \left(c_{6}\right)^3\left(\Tr_{q^l/q}\left(c_{1}\right)+c_{6}+c_{5}\right)=0.
\end{eqnarray*}
Then Equation (\ref{eq9}) never holds, hence $N_{2}=0$.

When $\Tr_{q^l/q}\left(c_{2}\right)\neq c_{4}$ and $\Tr_{q^l/q}\left(c_{1}\right)+c_{6}+c_{5}=0$, Equation (\ref{eq9}) reduces to
\begin{eqnarray*}
\left(c_{6}\right)^2\left(\Tr_{q^l/q}\left(c_{2}\right)+c_{4}\right)u=0.
\end{eqnarray*}
Then Equation (\ref{eq9}) holds only when $u=0$, hence $N_{2}=0$.

If $\Tr_{q^l/q}\left(c_{2}\right)\neq c_{4}$ and $\Tr_{q^l/q}\left(c_{1}\right)+c_{6}+c_{5}\neq0$, Equation (\ref{eq9}) reduces to
\begin{eqnarray*}
u=\frac{c_{6}\left(\Tr_{q^l/q}\left(c_{1}\right)+c_{6}+c_{5}\right)}{\Tr_{q^l/q}\left(c_{2}\right)+c_{4}}.
\end{eqnarray*}
It is obvious that $N_{2}=1$.

\textbf{Case 2.2}\quad $\Tr_{q^l/q}\left(c_{3}\right)\neq0$.

Since $\Tr_{q^l/q}\left(c_{3}\right)\neq0$, multiplying both sides of Equation (\ref{eq9}) by $\frac{1}{\Tr_{q^l/q}\left(c_{3}\right)}$, we obtain 
\begin{eqnarray}\label{eq10}
u^3+\frac{\left(c_{6}\right)^2\left(\Tr_{q^l/q}\left(c_{2}\right)+c_{4}\right)}{\Tr_{q^l/q}\left(c_{3}\right)}u+\frac{\left(c_{6}\right)^3\left(\Tr_{q^l/q}\left(c_{1}\right)+c_{6}+c_{5}\right)}{\Tr_{q^l/q}\left(c_{3}\right)}=0.
\end{eqnarray}

If $\Tr_{q^l/q}\left(c_{2}\right)=c_{4}$ and $\Tr_{q^l/q}\left(c_{1}\right)+c_{6}+c_{5}=0$, Equation (\ref{eq10}) reduces to $u^3=0$, which yields $N_{2}=0$.

If the two conditions are not satisfied simultaneously, there are two remaining cases. When $\Tr_{q^l/q}\left(c_{2}\right)=c_{4}$ and $\Tr_{q^l/q}\left(c_{1}\right)+c_{6}+c_{5}\neq0$, Equation (\ref{eq10}) reduces to
\begin{eqnarray}\label{bu1}
 u^3+\left(c_{6}\right)^3\frac{\left(\Tr_{q^l/q}\left(c_{1}\right)+c_{6}+c_{5}\right)}{\Tr_{q^l/q}\left(c_{3}\right)}=0.
\end{eqnarray}
When $k$ is odd, Equation (\ref{bu1}) has exactly one nonzero solution, hence $N_{2}=1$. When $k$ is even, if $\frac{\left(\Tr_{q^l/q}\left(c_{1}\right)+c_{6}+c_{5}\right)}{\Tr_{q^l/q}\left(c_{3}\right)}\in\langle\omega_{2}^3\rangle$,
then Equation (\ref{bu1}) has three distinct nonzero solutions, hence $N_{2}=3$; if $\frac{\left(\Tr_{q^l/q}\left(c_{1}\right)+c_{6}+c_{5}\right)}{\Tr_{q^l/q}\left(c_{3}\right)}\notin\langle\omega_{2}^3\rangle$,
then Equation (\ref{bu1}) has no solutions, hence $N_{2}=0$.
When $\Tr_{q^l/q}\left(c_{2}\right)\neq c_{4}$ and $\Tr_{q^l/q}\left(c_{1}\right)+c_{6}+c_{5}=0$, Equation (\ref{eq10}) reduces to
\begin{eqnarray*}
&&u^3+\left(c_{6}\right)^2\frac{\left(\Tr_{q^l/q}\left(c_{2}\right)+c_{4}\right)}{\Tr_{q^l/q}\left(c_{3}\right)}u\\
&=&u\left(u^2+\left(c_{6}\right)^2\frac{\left(\Tr_{q^l/q}\left(c_{2}\right)+c_{4}\right)}{\Tr_{q^l/q}\left(c_{3}\right)}\right)\\
&=&0.
\end{eqnarray*}
Then Equation (\ref{eq10}) has exactly one nonzero solution in characteristic $2$, hence $N_{2}=1$.

If $\Tr_{q^l/q}\left(c_{2}\right)\neq c_{4}$ and $\Tr_{q^l/q}\left(c_{1}\right)+c_{6}+c_{5}\neq0$, according to Lemma \ref{3degree1}, there exists one nonzero solution to Equation (\ref{eq10}) when
\begin{eqnarray*}
\Tr_{2^k/2}\left(\frac{\left(\Tr_{q^l/q}\left(c_{2}\right)+c_{4}\right)^3}{\Tr_{q^l/q}\left(c_{3}\right)\left(\Tr_{q^l/q}\left(c_{1}\right)^2+\left(c_{6}\right)^2+\left(c_{5}\right)^2\right)}\right)\neq\Tr_{2^k/2}(1).
\end{eqnarray*}
Hence $N_{2}=1$.
Let $\frac{\left(c_{6}\right)^3\left(\Tr_{q^l/q}\left(c_{1}\right)+c_{6}+c_{5}\right)}{\Tr_{q^l/q}\left(c_{3}\right)}=A_{2}$ and $\frac{\left(c_{6}\right)^6\left(\Tr_{q^l/q}\left(c_{2}\right)+c_{4}\right)^3}{\left(\Tr_{q^l/q}\left(c_{3}\right)\right)^3}=B_{2}$. Then
\begin{eqnarray*}
h_{2}(y)&=&y^2+\frac{\left(c_{6}\right)^3\left(\Tr_{q^l/q}\left(c_{1}\right)+c_{6}+c_{5}\right)}{\Tr_{q^l/q}\left(c_{3}\right)}y+\frac{\left(c_{6}\right)^6\left(\Tr_{q^l/q}\left(c_{2}\right)+c_{4}\right)^3}{\left(\Tr_{q^l/q}\left(c_{3}\right)\right)^3}\\
&=&y^2+A_{2}y+B_{2}.
\end{eqnarray*}
Suppose $y_{1}'$ and $y_{2}'$ are two distinct solutions of $h_{2}(y)=0$. Since $B_{2}\neq0$, both $y_{1}'$ and $y_{2}'$ are nonzero. By Vieta's formulas, $y_{1}'+y_{2}'=A_{2}$ and $y_{1}'y_{2}'=B_{2}$. Hence $y_{1}'$ and $y_{2}'$ are either both cubes in $\mathbb{F}_{2^k}$ (or $\mathbb{F}_{2^{2k}}$ when $k$ is odd), or neither is a cube in the corresponding field.
Now we assume
\begin{eqnarray*}
\Tr_{2^k/2}\left(\frac{\left(\Tr_{q^l/q}\left(c_{2}\right)+c_{4}\right)^3}{\Tr_{q^l/q}\left(c_{3}\right)\left(\Tr_{q^l/q}\left(c_{1}\right)^2+\left(c_{6}\right)^2+\left(c_{5}\right)^2\right)}\right)=\Tr_{2^k/2}(1).
\end{eqnarray*}
When $k$ is odd, if $y_{1}'\in\langle\omega_{1}^3\rangle$, then $N_{2}=3$; if $y_{1}'\notin\langle\omega_{1}^3\rangle$, then $N_{2}=0$.
When $k$ is even, if $y_{1}'\in\langle\omega_{2}^3\rangle$, then $N_{2}=3$; if $y_{1}'\notin\langle\omega_{2}^3\rangle$, then $N_{2}=0$.

Thus, for $i=1,2$, the homogeneous equation corresponding to the affine linearized polynomial has $N_{i}+1$ solutions. According to Lemma \ref{root}, Equation (\ref{eq4}) has either $N_{i}+1$ solutions or no solution. This coincides with the definition of an $\left(N_{i}+1\right)$-to-$1$ mapping.
In particular, a linearized polynomial $L(x)$ is an $\mathbb{F}_{2}$-linear mapping on $\mathbb{F}_{2^k}$. If the homogeneous equation has only the trivial zero solution, the mapping is injective. An injective mapping on a finite set is bijective, so $L(x)$ is a permutation polynomial. The affine form $L(x)+\alpha$ is a permutation with a constant shift. A constant translation preserves one-to-one correspondence. Consequently, the affine linearized polynomial $L(x)+\alpha$ is also a permutation polynomial.
Then $f(x)$ is an $\left(N_{i}+1\right)$-to-$1$ mapping whenever $N_{i}>0$. When $N_{i}=0$, $f(x)$ is a permutation polynomial according to the above discussion.
\end{proof}

\begin{remark}
Theorem \ref{q2q1} generalizes the following known results, which arise as its special cases:
\begin{enumerate}
  \item Theorem 3.5 in \cite{qu}, obtained by setting $c_{1}=c_{2}=c_{3}=c_{4}=0$ and taking $l$ odd.
  \item Theorem 3.1 in \cite{HH}, obtained by setting $c_{2}=c_{4}=1$, $c_{1}=c_{3}=c_{5}=0$ and $l=3$.
\end{enumerate}
\end{remark}

\subsection{The second class of $n$-to-1 mappings}
In this subsection, we study the mapping 
\begin{eqnarray*}
f(x)=\Tr_{q^l/q}\left(c_{1}x+c_{2}x^2+c_{3}x^3+c_{3}'x^{2q+1}+c_{3}''x^{q+2}+c_{4}x^5+c_{4}'x^{4q+1}+c_{4}''x^{q+4}\right)\\+c_{5}x.
\end{eqnarray*}
\begin{theorem}\label{q3q51}
Let $q=2^k$, where $k$ and $l$ are positive integers, and let $c_{1},c_{2}\in\mathbb{F}_{q^l}$, $c_{5}\in\mathbb{F}_{q}^{*}$, and $c_{3},c_{3}',c_{3}'',c_{4},c_{4}',c_{4}''\in \mathbb{F}_{q}$. If $c_{3}+c_{3}'+c_{3}''=0$ and $c_{4}+c_{4}'+c_{4}''=0$, then 
\begin{eqnarray*}
f(x)=\Tr_{q^l/q}\left(c_{1}x+c_{2}x^2+c_{3}x^3+c_{3}'x^{2q+1}+c_{3}''x^{q+2}+c_{4}x^5+c_{4}'x^{4q+1}+c_{4}''x^{q+4}\right)\\
+c_{5}x
\end{eqnarray*}
is a
  \[
  \begin{cases}
  \text{$q$-to-$1$ function} \quad \text{for $\Tr_{q^l/q}\left(c_{2}\right)=0$ and $\Tr_{q^l/q}\left(c_{1}\right)+c_{5}=0$},\\
  \text{$2$-to-$1$ function} \quad \text{for $\Tr_{q^l/q}\left(c_{2}\right)\neq0$ and $\Tr_{q^l/q}\left(c_{1}\right)+c_{5}\neq0$},\\
  \text{permutation function} \quad \text{else}.
  \end{cases}
  \]
\end{theorem}

\begin{proof}
We analyze the solutions of the equation $f(x)=e$ for all $e\in \mathbb{F}_{q^l}$.
Let $u:=c_{5}x+e=\Tr_{q^l/q}\left(c_{1}x+c_{2}x^2+c_{3}x^3+c_{3}'x^{2q+1}+c_{3}''x^{q+2}\right)\in \mathbb{F}_{q}$. Since $c_{5}\neq0$, we have $x=\frac{u+e}{c_{5}}$, and hence
\begin{eqnarray*}
x^3=\frac{u^3+u^2e+ue^2+e^3}{\left(c_{5}\right)^3},&\quad& x^5=\frac{u^5+u^4e+ue^4+e^5}{\left(c_{5}\right)^5},\\
x^{2q+1}=\frac{u^3+u^2e+ue^{2q}+e^{2q+1}}{\left(c_{5}\right)^3},&\quad& x^{q+2}=\frac{u^3+u^2e^{q}+ue^2+e^{q+2}}{\left(c_{5}\right)^3},\\
x^{4q+1}=\frac{u^5+u^4e+ue^{4q}+e^{4q+1}}{\left(c_{5}\right)^5},&\quad& x^{q+4}=\frac{u^5+u^4e^{q}+ue^4+e^{q+4}}{\left(c_{5}\right)^5}.
\end{eqnarray*}
Substituting the above expressions into $f(x)=e$, we obtain
\begin{eqnarray*}
u&=&\Tr_{q^l/q}\left(c_{1}\frac{u+e}{c_{5}}+c_{2}\frac{u^2+e^2}{\left(c_{5}\right)^2}+c_{3}\frac{u^3+u^2e+ue^2+e^3}{\left(c_{5}\right)^3}\right.\\
&&\left.+c_{3}'\frac{u^3+u^2e+ue^{2q}+e^{2q+1}}{\left(c_{5}\right)^3}+c_{3}''\frac{u^3+u^2e^{q}+ue^2+e^{q+2}}{\left(c_{5}\right)^3}\right.\\
&&\left.+c_{4}\frac{u^5+u^4e+ue^4+e^5}{\left(c_{5}\right)^5}\right.\\
&&\left.+c_{4}'\frac{u^5+u^4e+ue^{4q}+e^{4q+1}}{\left(c_{5}\right)^5}+c_{4}''\frac{u^5+u^4e^{q}+ue^4+e^{q+4}}{\left(c_{5}\right)^5}\right)\\
\end{eqnarray*}
According to Lemma~\ref{Tr}, we have 
\begin{eqnarray}\label{eq14}
\nonumber u&=&\frac{\Tr_{q^l/q}\left(c_{1}\right)}{c_{5}}u+\frac{\Tr_{q^l/q}\left(c_{1}e\right)}{c_{5}}+\frac{\Tr_{q^l/q}\left(c_{2}\right)}{\left(c_{5}\right)^2}u^2+\frac{\Tr_{q^l/q}\left(c_{2}e^2\right)}{\left(c_{5}\right)^2}+\frac{lc_{3}}{\left(c_{5}\right)^3}u^3\\
\nonumber&&+\frac{c_{3}\Tr_{q^l/q}\left(e\right)}{\left(c_{5}\right)^3}u^2+\frac{c_{3}\Tr_{q^l/q}\left(e^2\right)}{\left(c_{5}\right)^3}u+\frac{c_{3}\Tr_{q^l/q}\left(e^3\right)}{\left(c_{5}\right)^3}+\frac{lc_{3}'}{\left(c_{5}\right)^3}u^3+\frac{c_{3}'\Tr_{q^l/q}\left(e\right)}{\left(c_{5}\right)^3}u^2\\
\nonumber&&+\frac{c_{3}'\Tr_{q^l/q}\left(e^2\right)}{\left(c_{5}\right)^3}u+\frac{c_{3}'\Tr_{q^l/q}\left(e^{2q+1}\right)}{\left(c_{5}\right)^3}+\frac{lc_{3}''}{\left(c_{5}\right)^3}u^3+\frac{c_{3}''\Tr_{q^l/q}\left(e\right)}{\left(c_{5}\right)^3}u^2+\frac{c_{3}''\Tr_{q^l/q}\left(e^2\right)}{\left(c_{5}\right)^3}u\\ 
\nonumber&&+\frac{c_{3}''\Tr_{q^l/q}\left(e^{q+2}\right)}{\left(c_{5}\right)^3}+\frac{lc_{4}}{\left(c_{5}\right)^5}u^5+\frac{c_{4}\Tr_{q^l/q}\left(e\right)}{\left(c_{5}\right)^5}u^4+\frac{c_{4}\Tr_{q^l/q}\left(e^4\right)}{\left(c_{5}\right)^5}u+\frac{c_{4}\Tr_{q^l/q}\left(e^5\right)}{\left(c_{5}\right)^5}\\
\nonumber&&+\frac{lc_{4}'}{\left(c_{5}\right)^5}u^5+\frac{c_{4}'\Tr_{q^l/q}\left(e\right)}{\left(c_{5}\right)^5}u^4+\frac{c_{4}'\Tr_{q^l/q}\left(e^4\right)}{\left(c_{5}\right)^5}u+\frac{c_{4}'\Tr_{q^l/q}\left(e^{4q+1}\right)}{\left(c_{5}\right)^5}\\ 
\nonumber&&+\frac{lc_{4}''}{\left(c_{5}\right)^5}u^+\frac{c_{4}''\Tr_{q^l/q}\left(e\right)}{\left(c_{5}\right)^5}u^4+\frac{c_{4}''\Tr_{q^l/q}\left(e^4\right)}{\left(c_{5}\right)^5}u+\frac{c_{4}''\Tr_{q^l/q}\left(e^{q+4}\right)}{\left(c_{5}\right)^5}.\\
\end{eqnarray}
Since $c_{3}+c_{3}'+c_{3}''=0$ and $c_{4}+c_{4}'+c_{4}''=0$. We can array Equation~(\ref{eq14}):
\begin{eqnarray}\label{eq12}
\Tr_{q^l/q}\left(c_{2}\right)u^2+\left(\Tr_{q^l/q}\left(c_{1}\right)+c_5\right)c_5u+\Tr_{q^l/q}\left(c_{1}e\right)c_{5}+\Tr_{q^l/q}\left(c_{2}e^2\right)=0
\end{eqnarray}
If $\Tr_{q^l/q}\left(c_{2}\right)=0$ and $c_{5}+\Tr_{q^l/q}\left(c_{1}\right)=0$, the left-hand side of Equation (\ref{eq12}) vanishes. Hence it has either $q$ solutions or no solution, which implies that $f(x)$ is a $q$-to-$1$ function.
If $\Tr_{q^l/q}\left(c_{2}\right)\neq0$ and $c_{5}+\Tr_{q^l/q}\left(c_{1}\right)=0$, Equation (\ref{eq12}) becomes
\begin{eqnarray*}
\Tr_{q^l/q}\left(c_{2}\right)c_{5}u^2=\Tr_{q^l/q}\left(c_{1}e\right)c_{5}+\Tr_{q^l/q}\left(c_{2}e^2\right).
\end{eqnarray*}
Since squaring is bijective on $\mathbb{F}_{q}$, this equation has exactly one solution $u\in\mathbb{F}_{q}$ for every $e$. Hence $f(x)$ is a permutation polynomial.
If $\Tr_{q^l/q}\left(c_{2}\right)=0$ and $c_{5}+\Tr_{q^l/q}\left(c_{1}\right)\neq0$, Equation (\ref{eq12}) becomes
\begin{eqnarray*}
\left(c_{5}\right)^2\left(c_{5}+\Tr_{q^l/q}\left(c_{1}\right)\right)u=\Tr_{q^l/q}\left(c_{1}e\right)c_{5}+\Tr_{q^l/q}\left(c_{2}e^2\right),
\end{eqnarray*}
which also has exactly one solution $u\in\mathbb{F}_{q}$ for every $e$. Hence $f(x)$ is a permutation polynomial.

If $\Tr_{q^l/q}\left(c_{2}\right)\neq0$ and $c_{5}+\Tr_{q^l/q}\left(c_{1}\right)\neq0$, Equation (\ref{eq12}) can be rearranged as
\begin{eqnarray}\label{eq13}
u^2+\frac{c_{5}\left(c_{5}+\Tr_{q^l/q}\left(c_{1}\right)\right)}{\Tr_{q^l/q}\left(c_{2}\right)}u=\frac{\Tr_{q^l/q}\left(c_{1}e\right)c_{5}+\Tr_{q^l/q}\left(c_{2}e^2\right)}{c_{5}\Tr_{q^l/q}\left(c_{2}\right)}.
\end{eqnarray}
The homogeneous equation associated with Equation (\ref{eq13}) is
\[
u^2+\frac{c_{5}\left(c_{5}+\Tr_{q^l/q}\left(c_{1}\right)\right)}{\Tr_{q^l/q}\left(c_{2}\right)}u=0.
\]
Its roots are $u=0$ and $u=\frac{c_{5}\left(c_{5}+\Tr_{q^l/q}\left(c_{1}\right)\right)}{\Tr_{q^l/q}\left(c_{2}\right)}$, which are distinct. According to Lemma \ref{root}, Equation (\ref{eq13}) has either two solutions or no solution. Hence $f(x)$ is a $2$-to-$1$ mapping.
\end{proof}

\begin{remark}
While $c_4=c_4'=c_4''=0$,
Theorem \ref{q3q51} includes the following known results as special cases:
\begin{enumerate}
  \item Theorem 3.3 (2) and (3) in Reference \cite{GARG}, corresponding to $c_{3}^{'}=0$, $c_{3}^{''}=1$ and $l=2$.
  \item Theorem 3.3 in Reference \cite{jiangsha}, corresponding to $c_{1}=c_{2}=c_{3}=c_{3}^{''}=1$, $c_{3}^{'}=0$ and $l=2$.
  \item Theorem 3.1 in Reference \cite{jiangsha}, corresponding to $c_{1}=c_{2}=c_{3}^{'}=0$, $c_{3}=c_{3}^{''}=1$ and $l=2$.
  \item Theorem 3.5 in Reference \cite{jiangsha}, corresponding to $c_{1}=c_{3}=c_{3}^{''}=1$, $c_{2}=c_{3}^{'}=0$ and $l=2$.
  \item Theorem 3.6 in Reference \cite{jiangsha}, corresponding to $c_{2}=c_{3}=c_{3}^{''}=1$, $c_{1}=c_{3}^{'}=0$ and $l=2$.
  \item Theorem 4.2 in Reference \cite{HH}, corresponding to $c_{3}=c_{3}^{''}=1$, $c_{1}=c_{2}=c_{3}^{'}=0$.   
\end{enumerate}
\end{remark}

\begin{remark}
Theorem \ref{q3q51} also includes the following known results as special cases:
\begin{enumerate}
  \item Theorem 9 in Reference \cite{liguanghui}, corresponding to $c_{1}=c_{3}^{'}=c_{4}^{'}=0$ and $c_{2}=c_{3}=c_{3}^{''}=c_{4}=c_{4}^{''}=1$.
  \item Theorem 10 in Reference \cite{liguanghui}, corresponding to $c_{3}^{'}=c_{4}^{'}=0$, $c_{1}=c_{2}=c_{3}=c_{3}^{''}=c_{4}=c_{4}^{''}=1$. 
  \item Corollary 2(1) in Reference \cite{liguanghui}, corresponding to $c_{1}=c_{2}=c_{3}=c_{3}^{'}c_{3}^{''}=c_{4}^{'}=0$, $c_{4}=c_{4}^{''}=1$.
  \item Corollary 2(2) in Reference \cite{liguanghui}, corresponding to $c_{2}=c_{3}^{'}=c_{4}=c_{4}^{'}c_{4}^{''}=0$, $c_{1}=c_{3}=c_{3}^{''}=1$ or $c_{2}=c_{3}=c_{3}^{'}c_{3}^{''}=c_{4}^{'}=0$, $c_{1}=c_{4}=c_{4}^{''}=1$.  
  \item Corollary 2(3) in Reference \cite{liguanghui}, corresponding to $c_{1}=c_{3}^{'}=c_{4}=c_{4}^{'}c_{4}^{''}=0$, $c_2=c_{3}=c_{3}^{''}=1$.    
  \item Corollary 2(4) in Reference \cite{liguanghui}, corresponding to $c_{3}^{'}=c_{4}=c_{4}^{'}c_{4}^{''}=0$, $c_1=c_2=c_{3}=c_{3}^{''}=1$.      
\end{enumerate}
\end{remark}

\begin{theorem}\label{q3q52}
Let $q=2^k$, where $k$ is a positive integer, and let $l$ be an odd positive integer. Let $c_{1},c_{2}\in \mathbb{F}_{q^l}$, $c_{5}\in \mathbb{F}_{q}^{*}$, and $c_{3},c_{3}',c_{3}'',c_{4},c_{4}',c_{4}''\in \mathbb{F}_{q}$. Set
\begin{eqnarray*}
f(x)&=&\Tr_{q^l/q}\left(c_{1}x+c_{2}x^2+c_{3}x^3+c_{3}'x^{2q+1}+c_{3}''x^{q+2}\right.\\
&&\left.+c_{4}x^5+c_{4}'x^{4q+1}+c_{4}''x^{q+4}\right)+c_{5}x.
\end{eqnarray*}
Then $f(x)$ is a permutation polynomial if one of the following conditions holds:
\begin{enumerate}
  \item $c_{4}+c_{4}'+c_{4}''=0$, $c_{3}+c_{3}'+c_{3}''\neq0$ and $\Tr_{q^l/q}\left(c_{2}\right)=0$, $\Tr_{q^l/q}\left(c_{1}\right)=c_{5}$, $k$ is odd;
  \item $c_{3}+c_{3}'+c_{3}''=0$, $c_{4}+c_{4}'+c_{4}''\neq0$ and $\Tr_{q^l/q}\left(c_{2}\right)=0$, $\Tr_{q^l/q}\left(c_{1}\right)=c_{5}$, $k\not\equiv0\pmod4$;
  \item $c_{4}+c_{4}'+c_{4}''\neq0$, $\Tr_{q^l/q}\left(c_{2}\right)=0$ and $\left(\Tr_{q^l/q}\left(c_{1}\right)+c_{5}\right)\left(c_{4}+c_{4}'+c_{4}''\right)=\left(c_{3}+c_{3}'+c_{3}''\right)^2$, $k$ is odd;
\end{enumerate}
\end{theorem}

\begin{proof}
Let $y:=u+\Tr_{q^l/q}(e)\in\mathbb{F}_q$, which is merely a simple translation and does not change the number of solutions of Equation (\ref{eq14}). Then we have
\begin{eqnarray*}
&&u^3+\Tr_{q^l/q}(e)u^2+\Tr_{q^l/q}(e^2)u\\
&=&\left(y+\Tr_{q^l/q}(e)\right)^3+\Tr_{q^l/q}(e)\left(y+\Tr_{q^l/q}(e)\right)^2+\Tr_{q^l/q}(e^2)\left(y+\Tr_{q^l/q}(e)\right)\\
&=&y^3+\left(\Tr_{q^l/q}(e)\right)^2y+\left(\Tr_{q^l/q}(e)\right)y^2+\left(\Tr_{q^l/q}(e)\right)^3+\Tr_{q^l/q}(e)y^2+\left(\Tr_{q^l/q}(e)\right)^3\\
&&+\left(\Tr_{q^l/q}(e)\right)^2y+\left(\Tr_{q^l/q}(e)\right)^3\\
&=&y^3+\left(\Tr_{q^l/q}(e)\right)^3.
\end{eqnarray*}
Similarly, we get 
\begin{eqnarray*}
\left(c_3+c_3'+c_3''\right)\left(u^3+\Tr_{q^l/q}(e)u^2+\Tr_{q^l/q}(e^2)u\right)=\left(c_3+c_3'+c_3''\right)\left(y^3+\left(\Tr_{q^l/q}(e)\right)^3\right),\\
\left(c_4+c_4'+c_4''\right)\left(u^5+\Tr_{q^l/q}(e)u^5+\Tr_{q^l/q}(e^4)u\right)=\left(c_4+c_4'+c_4''\right)\left(y^5+\left(\Tr_{q^l/q}(e)\right)^5\right).
\end{eqnarray*}
Then Equation (\ref{eq14}) becomes
\begin{eqnarray*}
&&y+\Tr_{q^l/q}(e)\\
&=&\frac{c_{4}+c_{4}'+c_{4}''}{\left(c_{5}\right)^5}\left[y^5+\left(\Tr_{q^l/q}(e)\right)^5\right]+\frac{c_{4}\Tr_{q^l/q}\left(e^5\right)}{\left(c_{5}\right)^5}+\frac{c_{4}'\Tr_{q^l/q}\left(e^{4q+1}\right)}{\left(c_{5}\right)^5}\\
&&+\frac{c_{4}''\Tr_{q^l/q}\left(e^{q+4}\right)}{\left(c_{5}\right)^5}+\frac{c_{3}+c_{3}'+c_{3}''}{\left(c_{5}\right)^3}\left[y^3+\left(\Tr_{q^l/q}(e)\right)^3\right]+\frac{c_{3}\Tr_{q^l/q}\left(e^3\right)}{\left(c_{5}\right)^3}\\
&&+\frac{c_{3}'\Tr_{q^l/q}\left(e^{2q+1}\right)}{\left(c_{5}\right)^3}+\frac{c_{3}''\Tr_{q^l/q}\left(e^{q+2}\right)}{\left(c_{5}\right)^3}+\frac{\Tr_{q^l/q}\left(c_{2}\right)}{\left(c_{5}\right)^2}\left[y^2+\left(\Tr_{q^l/q}(e)\right)^2\right]\\
&&+\frac{\Tr_{q^l/q}\left(c_{1}\right)}{c_{5}}\left[y+\Tr_{q^l/q}(e)\right]+\frac{\Tr_{q^l/q}\left(c_{1}e\right)}{c_{5}}+\frac{\Tr_{q^l/q}\left(c_{2}e^2\right)}{\left(c_{5}\right)^2}.
\end{eqnarray*}
Since $c_{5}\in \mathbb{F}_{q}^{*}$, multiplying both sides of the equation by $\left(c_{5}\right)^5$ and rearranging terms yields
\begin{eqnarray*}
&&\left(c_{4}+c_{4}'+c_{4}''\right)y^5+\left(c_{3}+c_{3}'+c_{3}''\right)\left(c_{5}\right)^2y^3+\Tr_{q^l/q}\left(c_{2}\right)\left(c_{5}\right)^3y^2+c_{4}''\Tr_{q^l/q}\left(e^{q+4}\right)\\
&&+\left(c_{5}\right)^4\left(\Tr_{q^l/q}\left(c_{1}\right)+c_{5}\right)y+\left(c_{4}+c_{4}'+c_{4}''\right)\left(\Tr_{q^l/q}(e)\right)^5+\Tr_{q^l/q}\left(c_{2}\right)\left(c_{5}\right)^3\left(\Tr_{q^l/q}(e)\right)^2\\
&&+\left(c_{3}+c_{3}'+c_{3}''\right)\left(c_{5}\right)^2\left(\Tr_{q^l/q}(e)\right)^3+\left(c_{5}\right)^4\left(\Tr_{q^l/q}\left(c_{1}\right)+c_{5}\right)\Tr_{q^l/q}(e)+c_{4}\Tr_{q^l/q}\left(e^5\right)\\
&&+c_{4}'\Tr_{q^l/q}\left(e^{4q+1}\right)+c_{3}\left(c_{5}\right)^2\Tr_{q^l/q}\left(e^3\right)+c_{3}'\left(c_{5}\right)^2\Tr_{q^l/q}\left(e^{2q+1}\right)\\
&&+c_{3}''\left(c_{5}\right)^2\Tr_{q^l/q}\left(e^{q+2}\right)+\left(c_{5}\right)^3\Tr_{q^l/q}\left(c_{2}e^2\right)+\left(c_{5}\right)^4\Tr_{q^l/q}\left(c_{1}e\right)=0.
\end{eqnarray*}
Let $A$ denote the sum of all terms independent of the variable $y$. Then Equation (\ref{eq14}) can be written compactly as
\begin{eqnarray}\label{eq15}
\nonumber\left(c_{4}+c_{4}'+c_{4}''\right)y^5+\left(c_{3}+c_{3}'+c_{3}''\right)\left(c_{5}\right)^2y^3+\Tr_{q^l/q}\left(c_{2}\right)\left(c_{5}\right)^3y^2\\
+\left(c_{5}\right)^4\left(\Tr_{q^l/q}\left(c_{1}\right)+c_{5}\right)y=A.
\end{eqnarray}

If $c_{4}+c_{4}'+c_{4}''=0$, $c_{3}+c_{3}'+c_{3}''\neq0$, $\Tr_{q^l/q}\left(c_{2}\right)=0$, $\Tr_{q^l/q}\left(c_{1}\right)=c_{5}$, and $k$ is odd, Equation (\ref{eq15}) simplifies to
\begin{eqnarray*}
\left(c_{3}+c_{3}'+c_{3}''\right)y^3=A.
\end{eqnarray*}
Since $\gcd(3,2^k-1)=1$ when $k$ is odd, $f(x)$ is a permutation polynomial.

If $c_{3}+c_{3}'+c_{3}''=0$, $c_{4}+c_{4}'+c_{4}''\neq0$, $\Tr_{q^l/q}\left(c_{2}\right)=0$, $\Tr_{q^l/q}\left(c_{1}\right)=c_{5}$, and $k\not\equiv0\pmod4$, Equation (\ref{eq15}) simplifies to
\begin{eqnarray*}
\left(c_{4}+c_{4}'+c_{4}''\right)y^5=A.
\end{eqnarray*}
Since $\gcd(5,2^k-1)=1$ when $k\not\equiv0\pmod4$, $f(x)$ is a permutation polynomial.

If $c_{4}+c_{4}'+c_{4}''\neq0$ and $\Tr_{q^l/q}\left(c_{2}\right)=0$, Equation (\ref{eq15}) simplifies to
\begin{eqnarray*}
y^5+\left(c_{5}\right)^2\frac{c_{3}+c_{3}'+c_{3}''}{c_{4}+c_{4}'+c_{4}''}y^3+\left(c_{5}\right)^4\frac{\Tr_{q^l/q}\left(c_{1}\right)+c_{5}}{c_{4}+c_{4}'+c_{4}''}y=\frac{A}{c_{4}+c_{4}'+c_{4}''}.
\end{eqnarray*}
When $\left(c_{3}+c_{3}'+c_{3}''\right)^2=\left(\Tr_{q^l/q}\left(c_{1}\right)+c_{5}\right)\left(c_{4}+c_{4}'+c_{4}''\right)$, the left-hand side of the equation above equals
\begin{eqnarray*}
y^5+\left(c_{5}\right)^2\frac{c_{3}+c_{3}'+c_{3}''}{c_{4}+c_{4}'+c_{4}''}y^3+\left(c_{5}\right)^4\frac{\Tr_{q^l/q}\left(c_{1}\right)+c_{5}}{c_{4}+c_{4}'+c_{4}''}y=D_{5}\left(y,\frac{c_{3}+c_{3}'+c_{3}''}{c_{4}+c_{4}'+c_{4}''}\left(c_{5}\right)^2\right).
\end{eqnarray*}
The right-hand side is the Dickson polynomial $D_{5}\left(y,a\right)$ with $a=\frac{c_{3}+c_{3}'+c_{3}''}{c_{4}+c_{4}'+c_{4}''}\left(c_{5}\right)^2$. If $a=0$, the polynomial reduces to $y^{5}$, which permutes $\mathbb{F}_{q}$ because $k$ is odd and $\gcd(5,2^{k}-1)=1$. If $a\neq0$, then $\gcd\left(5,q^2-1\right)=1$ for odd $k$, and Lemma \ref{permdickson} shows that $D_{5}\left(y,a\right)$ permutes $\mathbb{F}_{q}$. In both cases, $f(x)$ is a permutation polynomial.
\end{proof}

\subsection{The third class of n-to-1 mappings}
In this subsection, we study the mapping 
$f(x)=\Tr_{q^l/q}\left(c_{1}x+c_{2}x^2+c_{3}x^4+c_{4}x^6+c_{4}'x^{4q+2}+c_{4}''x^{2q+4}\right)+c_{5}x$.

\begin{theorem}\label{q6}
Let $$f(x)=\Tr_{q^l/q}\left(c_{1}x+c_{2}x^2+c_{3}x^4+c_{4}x^6+c_{4}'x^{4q+2}\right.\\\left.+c_{4}''x^{2q+4}\right)+c_{5}x,$$ where $q=2^k$, $c_{1},c_{2},c_{3}\in\mathbb{F}_{q^l}$ and $c_{4},c_{4}',c_{4}''\in\mathbb{F}_{q}$, $c_{5}\in \mathbb{F}_{q}^{*}$, and $\mathbb{F}_{q}^{*}=\langle\omega_{2}\rangle$, $\mathbb{F}_{q^2}^{*}=\langle\omega_{1}\rangle$. Denote by 
\begin{eqnarray*}
T_{1}&=&\left(c_{5}\right)^3\frac{c_{5}+\Tr_{q^l/q}\left(c_{1}\right)}{\Tr_{q^l/q}\left(c_{3}\right)},\\
T_{2}&=&\Tr_{2^k/2}\left(\frac{\Tr_{q^l/q}\left(c_{2}\right)^3}{\Tr_{q^l/q}\left(c_{3}\right)\left(\Tr_{q^l/q}\left(c_{1}\right)^2+\left(c_{5}\right)^2\right)}\right),
\end{eqnarray*}
$P=\Tr_{q^l/q}\left(c_{2}\right)$, $Q=c_{5}+\Tr_{q^l/q}\left(c_{1}\right)$. Let $y$ be a solution of the equation
\begin{eqnarray*}
y^2+\left(c_{5}\right)^3\frac{c_{5}+\Tr_{q^l/q}\left(c_{1}\right)}{\Tr_{q^l/q}\left(c_{3}\right)}y+\left(c_{5}\right)^6\frac{\Tr_{q^l/q}\left(c_{2}\right)^3}{\Tr_{q^l/q}\left(c_{3}\right)^3}=0.
\end{eqnarray*}
Then the following hold.
\begin{enumerate}
  \item When $c_{4}+c_{4}'+c_{4}''=0$ and $\Tr_{q^l/q}\left(c_{3}\right)=0$, then $f(x)$ is a
\begin{eqnarray*}
  \begin{cases}
  \text{$q$-to-$1$ function} & \text{for } P=0,\quad Q=0,\\
  \text{permutation function} & \text{for }P=0,\quad Q\neq0\ or\ P\neq0,\quad Q=0,\\
  \text{$2$-to-$1$ function} & \text{for }P\neq0,\quad Q\neq0.
  \end{cases}
\end{eqnarray*}
  \item When $c_{4}+c_{4}'+c_{4}''=0$ and $\Tr_{q^l/q}\left(c_{3}\right)\neq0$, then the function type of $f(x)$ is shown in Table \ref{table2}.
  \item When $c_{4}+c_{4}'+c_{4}''\neq0$, $l$ is odd, $\Tr_{q^l/q}\left(c_{3}\right)=\Tr_{q^l/q}\left(c_{2}\right)=c_{5}+\Tr_{q^l/q}\left(c_{1}\right)=0$, and $k$ is odd, then $f(x)$ is a permutation polynomial.
\end{enumerate}
\end{theorem}

\begin{table}[h]
  \centering{\caption{The type of the function $f(x)$ in Theorem \ref{q6}}\label{table2}}%
  \begin{tabular}{ccccccc}
  \hline
  $P$ & $Q$ & $y$ & $k$ & $T_{1}$ & $T_{2}$ & function type\\
  \hline
  $P=0$ & $Q=0$ & - & - & - & - & permutation \\
  $P=0$ & $Q\neq0$ & - & odd & - & - & $2$-to-$1$ \\
  $P=0$ & $Q\neq0$ & - & even & $T_{1}\in \langle\omega_{2}^3\rangle$ & - & $4$-to-$1$\\
  $P=0$ & $Q\neq0$ & - & even & $T_{1}\notin \langle\omega_{2}^3\rangle$ & - & permutation\\
  $P\neq0$ & $Q=0$ & - & - & - & - & $2$-to-$1$\\
  $P\neq0$ & $Q\neq0$ & - & - & - & $T_{2}\neq\Tr_{2^k/2}(1)$ & $2$-to-$1$\\
  $P\neq0$ & $Q\neq0$ & $y\in \langle\omega_{1}^3\rangle$ & odd & - & $T_{2}=\Tr_{2^k/2}(1)$ & $4$-to-$1$\\
  $P\neq0$ & $Q\neq0$ & $y\notin \langle\omega_{1}^3\rangle$ & odd & - & $T_{2}=\Tr_{2^k/2}(1)$ & permutation\\
  $P\neq0$ & $Q\neq0$ & $y\in \langle\omega_{2}^3\rangle$ & even & - & $T_{2}=\Tr_{2^k/2}(1)$ & $4$-to-$1$\\
  $P\neq0$ & $Q\neq0$ & $y\notin \langle\omega_{2}^3\rangle$ & even & - & $T_{2}=\Tr_{2^k/2}(1)$ & permutation\\
  \hline
  \end{tabular} 
\end{table}

\begin{proof}
Let $P=\Tr_{q^l/q}(c_{2})$ and $Q=c_{5}+\Tr_{q^l/q}(c_{1})$. For $f(x)=e$, let $u:=c_{5}x+e$. Then
\[
u=\Tr_{q^l/q}\left(c_{1}x+c_{2}x^{2}+c_{3}x^{4}+c_{4}x^{6}+c_{4}'x^{4q+2}+c_{4}''x^{2q+4}\right)\in\mathbb{F}_{q}.
\]
Since \(c_{5}\neq 0\), analogous to the proof of Theorem~\ref{q2q1}, we obtain
\begin{eqnarray*}
\left(c_4+c_4'+c_4''\right)\left(lu^{6}+\Tr_{q^l/q}\left(e^2\right)u^{4}+\Tr_{q^l/q}\left(e^4\right)u^{2}\right)+\Tr_{q^l/q}\left(c_3\right)c_{5}^{2}u^{4}\\
+Pc_{5}^{4}u^{2}+Qc_{5}^{5}u=A,
\end{eqnarray*}
where $A$ depends only on $e$.

If $c_4+c_4'+c_4''=0$, all the conclusions and the case analysis are very similar to those in the proof of Theorem~\ref{q2q1}, so we omit the proof here.
If $c_4+c_4'+c_4''\neq0$ and $l$ is odd, and $\Tr_{q^l/q}\left(c_3\right)=P=Q=0$, then, since the characteristic is $2$, we have $l=1$ in $\mathbb{F}_{q}$, and the reduction gives $\left(c_4+c_4'+c_4''\right)\left(u^{6}+\Tr_{q^l/q}\left(e^2\right)u^{4}+\Tr_{q^l/q}\left(e^4\right)u^{2}\right)=A$. Since
\begin{eqnarray*}
&&u^{6}+\Tr_{q^l/q}\left(e^2\right)u^{4}+\Tr_{q^l/q}\left(e^4\right)u^{2}\\
&=&\left(u(u^{2}+\Tr_{q^l/q}\left(e\right)u+\Tr_{q^l/q}\left(e\right)^{2})\right)^{2}\\
&=&\left((u+\Tr_{q^l/q}\left(e\right))^{3}+\Tr_{q^l/q}\left(e\right)^{3}\right)^{2},
\end{eqnarray*}
taking the unique square root in $\mathbb{F}_{q}$ yields $(u+\Tr_{q^l/q}\left(e\right))^{3}=A$ for $A$ depending on $e$. Since \(k\) is odd, \(\gcd(3,2^{k}-1)=1\); hence the map \(z\mapsto z^{3}\) is a permutation of \(\mathbb{F}_{q}\). Therefore, for every $e$, the value of $u$ is unique, and hence $f(x)$ is a permutation polynomial.
\end{proof}

\section{Linear codes from $n$-to-1 mappings}
In this section, we mainly investigate the application of the above $n$-to-1 mappings in linear codes.

\subsection{A generic construction of linear codes}
In this section, our discussion is based on the following generic construction. This approach defines a linear code over \(\mathbb{F}_{2}\) using a function \(f:\mathbb{F}_{2^m}\rightarrow \mathbb{F}_{2^m}\) as follows:
\begin{eqnarray}\label{Cf}
 \mathcal{C}_{f}=  \left\{ \mathbf{c}_{a,b} =\left (\mathrm{Tr}_{2^m/2}(ax + bf(x))\right)_{x \in \mathbb{F}_{2^m}^{*}} \mid a, b \in \mathbb{F}_{2^m} \right\}, 
\end{eqnarray}
where \(f(0)=0\) and \(m\) is a positive integer. To investigate the parameters of this code, it suffices to determine the Walsh transform \(W_{f}(a,b)\), defined as
\[
W_{f}(a,b)=\sum_{x\in \mathbb{F}_{2^m}}(-1)^{\mathrm{Tr}_{2^m/2}\left(ax+bf(x)\right)}.
\]
In particular, we are interested in the value distribution of $W_{f}(a,b)$ when $f$ is a quadratic function, i.e., $f$ has algebraic degree 2.

\begin{lemma}\label{walsh1}\cite{2y}
Let $\varphi(x):=\Tr_{2^m/2}\left(Q(x)\right)$, where $Q(x)$ denotes a quadratic function from $\mathbb{F}_{2^m}$ to $\mathbb{F}_{2^m}$ such that $Q(0)=0$. The associated symmetric bilinear mapping is defined by $B_{\varphi}(x,y)=\varphi(x+y)+\varphi(x)+\varphi(y)$. The kernel of $B_{\varphi}$, denoted by $V_{\varphi}$, constitutes a $\mathbb{F}_{2}$-subspace of $\mathbb{F}_{2^m}$ defined as:
\begin{eqnarray*}
V_{\varphi}=\left\{y\in \mathbb{F}_{2^m}: B_{\varphi}(x,y)=0\ \text{for}\ \text{all}\ x\in \mathbb{F}_{2^m}\right\}.
\end{eqnarray*}
The rank of $\varphi$ is defined as $Rank(\varphi)=m-\dim_{\mathbb{F}_{2}}\left(V_{\varphi}\right)$. Then $\varphi(y)=\Tr_{2^m/2}\left(Q(y)\right)$ is linear over $V_{\varphi}$ and
\begin{eqnarray*}
\Sigma_{x\in \mathbb{F}_{2^m}}(-1)^{\varphi(x)}=
\begin{cases}
\pm2^{\frac{m+d^{'}}{2}} \ if\ \varphi\ \text{vanishes}\ \text{on}\ V_{\varphi},\\
0\ \ \ \ \ \ \ \             \  \text{otherwise},
\end{cases}
\end{eqnarray*}
where $d^{'}=\dim\left(V_{\varphi}\right)$.
\end{lemma}

Let $f$ be a quadratic function from $\mathbb{F}_{2^m}$ to $\mathbb{F}_{2^m}$ such that $f(0)=0$.
Denote by $\varphi_{a,b}(x)=\Tr_{2^m/2}\left(ax+bf(x)\right)$ and $\varphi_{b}(x)=\Tr_{2^m/2}\left(bf(x)\right)$ for $a,b\in\mathbb{F}_{2^m}$. 
Note that $\varphi_{a,b}(x)$ and $\varphi_{b}(x)$ have the same associated symmetric bilinear mapping for any nonzero $b\in \mathbb{F}_{2^m}$.
Then Lemma \ref{walsh1} yields the following result.

\begin{lemma}\label{walsh2}\cite{2y} Let $f$ be a quadratic function from $\mathbb{F}_{2^m}$ to $\mathbb{F}_{2^m}$ such that $f(0)=0$.
Then we have
\begin{eqnarray*}
W_{f}(a,b)&=&\Sigma_{x\in \mathbb{F}_{2^m}}(-1)^{\varphi_{a,b}(x)}\\
&=&
\begin{cases}
\pm2^{\frac{m+d_{b}}{2}} \ \text{if}\ \varphi_{a,b}\ \text{vanishes}\ \text{on}\ V_{\varphi_{b}},\\
0\ \ \ \ \ \ \ \ \ \ \           \ \text{otherwise},
\end{cases}
\end{eqnarray*}
where $d_{b}$ denotes the dimension of the kernel $V_{\varphi_{b}}$ of the associated symmetric bilinear mapping.
\end{lemma}

Let \(\mathcal{C}_{f}\) be the linear code defined in Equation (\ref{Cf}). 
Clearly, \(\mathcal{C}_{f}\) has dimension at most \(2m\). To determine the dimension of \(\mathcal{C}_{f}\), it suffices to compute the size of the set of pairs \((a,b)\) for which \(\mathrm{Tr}_{2^m/2}(ax+bf(x))\) vanishes for all \(x\in\mathbb{F}_{2^m}\). Equivalently, since \(f(0)=0\), we have \(\dim(\mathcal{C}_{f})=2m-\dim_{\mathbb{F}_{2}}(K_{1})\), where
\begin{eqnarray}\label{K1}
K_{1}=\left\{(a,b)\in \mathbb{F}_{2^m}^{2}:W_f(a,b)=2^{m}\right\}.
\end{eqnarray}
The Hamming weight of a codeword $\mathbf{c}_{a,b}\in \mathcal{C}_{f}$ is given by  
\begin{eqnarray}\label{eqn-Walsh}
\nonumber \operatorname{wt}(\mathbf{c}_{a,b})&=&\#\left\{x\in \mathbb{F}_{2^m}^{*}:\mathrm{Tr}_{2^m/2}(ax+bf(x))=1\right\}\\
\nonumber&=&2^m-\#\left\{x\in \mathbb{F}_{2^m}:\mathrm{Tr}_{2^m/2}(ax+bf(x))=0\right\}\\
\nonumber&=&2^m-\frac{1}{2}\sum_{x\in \mathbb{F}_{2^m}}\sum_{y\in  \mathbb{F}_{2}}(-1)^{y\mathrm{Tr}_{2^m/2}(ax+bf(x))}\\
\nonumber&=&2^{m-1}-\frac{1}{2}\sum_{x\in \mathbb{F}_{2^m}}(-1)^{\mathrm{Tr}_{2^m/2}(ax+bf(x))}\\
&=&2^{m-1}-\frac{1}{2}W_{f}(a,b),
\end{eqnarray}
where the third equality holds due to the well-known orthogonality relation of additive characters \cite{lidl}. 
Then it is sufficient to determine $W_{f}(a,b)$ by Lemma \ref{walsh1}.

\begin{lemma}\cite{duqin}\label{duqin}
Let $f(x)$ be a function from $\mathbb{F}_{2^m}$ to itself with $f(0)=0$ for $m>1$. Defines a linear code:
\begin{eqnarray}
 \mathcal{C}_{f}=  \left\{ \mathbf{c}_{a,b} =\left (\mathrm{Tr}_{2^m/2}(ax + bf(x))\right)_{x \in \mathbb{F}_{2^m}^{*}} \mid a, b \in \mathbb{F}_{2^m} \right\}, 
\end{eqnarray}
Then the minimum distance of $\mathcal{C}_{f}^\perp$ satisfies $d\left(\mathcal{C}_{f}^{\perp}\right)\geq3$.
\end{lemma}

\subsection{New classes of linear codes}

Now we study the parameters, weight enumerator, self-orthogonality, and minimality of $\mathcal{C}_{f}$ constructed from the $n$-to-$1$ mapping $f(x)$ in Section \ref{section3}.

Firstly, we use the first class of $n$-to-1 mappings to construct linear codes in the following. 
\begin{theorem}\label{q2q1code}
Let $q=2^k$ with $k\geq2$, let $l\geq3$ be an integer, and let $c_{1},c_{2},c_{3}\in\mathbb{F}_{q^l}$, $c_{4},c_{5},c_{6}\in \mathbb{F}_{q}^{*}$, $f(x)=\Tr_{q^l/q}\left(c_{1}x+c_{2}x^2+c_{3}x^4+c_{4}x^{q+1}+c_{5}x^{\frac{q^2+q}{2}}\right)+c_{6}x\in \mathbb{F}_{q^{l}}[x]$.  When $l$ is odd, $\mathcal{C}_{f}$ is a binary linear code with parameters
\begin{eqnarray*}
\left[2^{lk}-1,lk+k-1,2^{lk-1}-2^{\frac{lk+k}{2}-1}\right]
\end{eqnarray*}
and weight distribution in Table \ref{table3}. If $k(l-1)\geq4$, then $\mathcal{C}_{f}$ is minimal. If $k(l+1)\geq 6$, then $\mathcal{C}_{f}$ is self-orthogonal.
When $l$ is even, $\mathcal{C}_{f}$ is a binary linear code with parameters
\begin{eqnarray*}
\left[2^{lk}-1,lk+k-1,2^{lk-1}-2^{\frac{lk+2k}{2}-1}\right]
\end{eqnarray*}
and weight distribution in Table \ref{table4}. If $k(l-2)\geq4$, then $\mathcal{C}_{f}$ is minimal. If $k(l+2)\geq 6$, then $\mathcal{C}_{f}$ is self-orthogonal.
\end{theorem}

\begin{table}[h]
\centering{\caption{Weight distribution of $\mathcal{C}_{f}$ for odd $l$ in Theorem \ref{q2q1code}}\label{table3}}%
\begin{tabular}{@{}cc@{}}
\hline
Weight & Frequency  \\
\hline
$0$ & $1$ \\
  $2^{lk-1}-2^{\frac{lk+k}{2}-1}$ & $2^{lk-2}+2^{\frac{lk+k}{2}-2}-2^{lk-k-1}-2^{\frac{lk-k}{2}-1}$ \\
  $2^{lk-1}$ & $2^{lk+k-1}-2^{lk-1}+2^{lk-k}-1$ \\
  $2^{lk-1}+2^{\frac{lk+k}{2}-1}$ & $2^{lk-2}-2^{\frac{lk+k}{2}-2}-2^{lk-k-1}+2^{\frac{lk-k}{2}-1}$ \\
\hline
\end{tabular}
\end{table}

\begin{table}[h]
\centering{\caption{Weight distribution of $\mathcal{C}_{f}$ for even $l$ in Theorem \ref{q2q1code}}\label{table4}}%
\begin{tabular}{@{}cc@{}}
\hline
Weight & Frequency  \\
\hline
$0$ & $1$ \\
  $2^{lk-1}-2^{\frac{lk+2k}{2}-1}$ & $2^{lk-k-2}-2^{lk-2k-1}+2^{\frac{lk}{2}-2}-2^{\frac{lk-2k}{2}-1}$ \\
  $2^{lk-1}$ & $2^{lk+k-1}-2^{lk-k-1}+2^{lk-2k}-1$ \\
  $2^{lk-1}+2^{\frac{lk+2k}{2}-1}$ & $2^{lk-k-2}-2^{lk-2k-1}-2^{\frac{lk}{2}-2}+2^{\frac{lk-2k}{2}-1}$ \\
\hline
\end{tabular}
\end{table}

\begin{proof}Let $m=kl$.
We first compute the Walsh transforms $W_{f}(a,b)$ for any $a,b\in \mathbb{F}_{2^{m}}$. We have
\begin{eqnarray*}
W_{f}(a,b)&=&\sum_{x\in \mathbb{F}_{2^m}}(-1)^{\Tr_{2^m/2}\left(ax+b\left(\Tr_{q^l/q}\left(c_{1}x+c_{2}x^2+c_{3}x^4+c_{4}x^{q+1}+c_{5}x^{\frac{q^2+q}{2}}\right)+c_{6}x\right)\right)}\\
&=&\sum_{x\in \mathbb{F}_{2^m}}(-1)^{\Tr_{2^m/2}(Q(x))}.
\end{eqnarray*}
For any $c_{i}\in \mathbb{F}_{q^l}$ and any positive integer $i$, we have
\begin{eqnarray}\label{btr(c)}
\nonumber&&\Tr_{2^m/2}\left(b\Tr_{2^m/2^k}\left(c_{i}x^i\right)\right)\\
\nonumber&=&\Tr_{2^m/2}\left(b\left(c_{i}x^i+\left(c_{i}x^i\right)^q+\left(c_{i}x^i\right)^{q^2}+\cdots+\left(c_{i}x^i\right)^{q^{l-1}}\right)\right)\\
\nonumber&=&\Tr_{2^m/2}\left(b\left(c_{i}x^i\right)+b^{\frac{1}{q}}\left(c_{i}x^i\right)+b^{\frac{1}{q^2}}\left(c_{i}x^i\right)+\cdots+b^{\frac{1}{q^{l-1}}}\left(c_{i}x^i\right)\right)\\
\nonumber&=&\Tr_{2^m/2}\left(\left(b+b^{\frac{1}{q}}+\cdots+b^{\frac{1}{q^{l-1}}}\right)c_{i}x^i\right)\\
\nonumber&=&\Tr_{2^m/2}\left(\Tr_{2^m/2^k}\left(b^{\frac{1}{q^{l-1}}}\right)c_{i}x^i\right)\\
&=&\Tr_{2^m/2}\left(\Tr_{2^m/2^k}\left(b\right)c_{i}x^i\right).
\end{eqnarray}
Substituting Equation (\ref{btr(c)}) into $\mathrm{Tr}_{2^m/2}(Q(x))$ gives
\begin{eqnarray*}
&&\Tr_{2^m/2}(Q(x))\\
&=&\Tr_{2^m/2}\left(ax+b\Tr_{q^l/q}\left(c_{1}x+c_{2}x^2+c_{3}x^4+c_{4}x^{q+1}+c_{5}x^{\frac{q^2+q}{2}}\right)+c_{6}x\right)\\
&=&\Tr_{2^m/2}\left(ax+bc_{6}x+\Tr_{2^m/2^k}(b)c_{1}x+\left(\Tr_{2^m/2^k}(b)c_{2}\right)^{\frac{1}{2}}x+\left(\Tr_{2^m/2^k}(b)c_{3}\right)^{\frac{1}{4}}x\right.\\
&&\left.+\left(\Tr_{2^m/2^k}(b)c_{4}\right)^{q}x^{q^2+q}+\left(\Tr_{2^m/2^k}(b)c_{5}\right)^2x^{q^2+q}\right)\\
&=&\Tr_{2^m/2}\left(\left(a+bc_{6}+\Tr_{2^m/2^k}(b)c_{1}+\left(\Tr_{2^m/2^k}(b)c_{2}\right)^{\frac{1}{2}}+\left(\Tr_{2^m/2^k}(b)c_{3}\right)^{\frac{1}{4}}\right)x\right.\\
&&\left.+\left(\left(\Tr_{2^m/2^k}(b)c_{4}\right)^{q}+\left(\Tr_{2^m/2^k}(b)c_{5}\right)^2\right)x^{q^2+q}\right).
\end{eqnarray*}
Due to $c_{4},\Tr_{2^m/2^k}(b)\in \mathbb{F}_{q}$, we have 
\begin{eqnarray*}
\Tr_{2^m/2}(Q(x))&=&\Tr_{2^m/2}\left(\left(a+bc_{6}+\Tr_{2^m/2^k}(b)c_{1}+\left(\Tr_{2^m/2^k}(b)c_{2}\right)^{\frac{1}{2}}\right.\right.\\
&&\left.\left.+\left(\Tr_{2^m/2^k}(b)c_{3}\right)^{\frac{1}{4}}\right)x+\left(\Tr_{2^m/2^k}(b)c_{4}+\left(\Tr_{2^m/2^k}(b)c_{5}\right)^2\right)x^{q^2+q}\right).
\end{eqnarray*}

If $\Tr_{2^m/2^k}(b)c_{4}+\left(\Tr_{2^m/2^k}(b)c_{5}\right)^2=0$, we have
\begin{align*}
& W_{f}(a,b)=\\
& \sum_{x\in \mathbb{F}_{2^m}}(-1)^{\mathrm{Tr}_{2^m/2}\left(\left(a+bc_{6}+\Tr_{2^m/2^k}(b)c_{1}+\left(\Tr_{2^m/2^k}(b)c_{2}\right)^{\frac{1}{2}}+\left(\Tr_{2^m/2^k}(b)c_{3}\right)^{\frac{1}{4}}\right)x\right)}\\
&=
\begin{cases}
2^m & \text{if }a+bc_{6}+\Tr_{2^m/2^k}(b)c_{1}+\left(\Tr_{2^m/2^k}(b)c_{2}\right)^{\frac{1}{2}}+\left(\Tr_{2^m/2^k}(b)c_{3}\right)^{\frac{1}{4}}=0,\\
0 & \text{if } a+bc_{6}+\Tr_{2^m/2^k}(b)c_{1}+\left(\Tr_{2^m/2^k}(b)c_{2}\right)^{\frac{1}{2}}+\left(\Tr_{2^m/2^k}(b)c_{3}\right)^{\frac{1}{4}}\neq0.
\end{cases}
\end{align*}
Recall that $\dim\bigl(\mathcal{C}_{f}\bigr)=2m-\dim_{\mathbb{F}_{2}}\bigl(K_{1}\bigr)$, where $K_{1}$ is defined in Equation (\ref{K1}). Note that $W_{f}(a,b)=2^m$ if and only if
\begin{eqnarray}\label{eq24}
&\Tr_{2^m/2^k}(b)c_{4}+\left(\Tr_{2^m/2^k}(b)c_{5}\right)^2=0,
\end{eqnarray}
and
\begin{eqnarray}\label{eq25}
&a+bc_{6}+\Tr_{2^m/2^k}(b)c_{1}+\left(\Tr_{2^m/2^k}(b)c_{2}\right)^{\frac{1}{2}}+\left(\Tr_{2^m/2^k}(b)c_{3}\right)^{\frac{1}{4}}=0.
\end{eqnarray}
Since $c_{4},c_{5}\in\mathbb{F}_{q}^{*}$, Equation (\ref{eq24}) gives $\Tr_{2^m/2^k}(b)=0$ or $\Tr_{2^m/2^k}(b)=\frac{c_{4}}{c_{5}^{2}}$. For each of these two values of $\Tr_{2^m/2^k}(b)$, there are $2^{m-k}$ choices of $b$, and Equation (\ref{eq25}) determines $a$ uniquely. Hence there are $2^{m-k+1}$ solution pairs $(a,b)$, which gives $\dim_{\mathbb{F}_{2}}(K_{1})=m-k+1$ and $\dim(\mathcal{C}_{f})=m+k-1$.

If $\Tr_{2^m/2^k}(b)c_{4}+\left(\Tr_{2^m/2^k}(b)c_{5}\right)^2\neq0$, the bilinear form of $\varphi_{a,b}(x)=\mathrm{Tr}_{2^m/2}(Q(x))$ is given by
\begin{eqnarray*}
B_{\varphi_{a,b}}(x,y)&=&\varphi_{a,b}(x+y)+\varphi_{a,b}(x)+\varphi_{a,b}(y)\\
&=&\Tr_{2^m/2}\left(\left(\Tr_{2^m/2^k}(b)c_{4}+\left(\Tr_{2^m/2^k}(b)c_{5}\right)^2\right)x^{q^2}y^{q}\right.\\
&&\left.+\left(\Tr_{2^m/2^k}(b)c_{4}+\left(\Tr_{2^m/2^k}(b)c_{5}\right)^2\right)x^{q}y^{q^2}\right)\\
&=&\Tr_{2^m/2}\left(\left(\Tr_{2^m/2^k}(b)c_{4}+\left(\Tr_{2^m/2^k}(b)c_{5}\right)^2\right)\left(y^{q}+y^{q^3}\right)x^{q^2}\right)\\
&=&\Tr_{2^m/2}\left(L_{b}(y)x^{q^2}\right),
\end{eqnarray*}
with $L_{b}(y)=\left(\Tr_{2^m/2^k}(b)c_{4}+\left(\Tr_{2^m/2^k}(b)c_{5}\right)^2\right)\left(y^{q}+y^{q^3}\right)$. 
Let $A=\Tr_{2^m/2^k}(b)c_{4}+\left(\Tr_{2^m/2^k}(b)c_{5}\right)^2$. Then its kernel is given by 
\begin{eqnarray}\label{dimV}
V_{\varphi_{b}}=\left\{y\in\mathbb{F}_{2^m}\ :\ Ay^{q^3}+Ay^{q}=0\right\},
\end{eqnarray}
The number of solutions is $\gcd\left(q^3-q,q^l-1\right)+1=\gcd\left(q^2-1,q^l-1\right)+1$.
In what follows, we treat the even and odd cases of \(l\) separately.
\begin{enumerate}
\item When $l$ is odd, $\gcd\left(q^2-1,q^l-1\right)=q-1$, so the number of solutions is $(q-1)+1=q=2^k$ and the dimension of $V_{\varphi_{b}}$ is $k$. Applying Lemma \ref{walsh2}, we then deduce that $W_{f}(a,b)\in\left\{0,\pm2^{\frac{m+k}{2}}\right\}$ whenever $\Tr_{2^m/2^k}(b)c_{4}+\left(\Tr_{2^m/2^k}(b)c_{5}\right)^2\neq0$. Combining these two cases, we obtain $W_{f}(a,b)\in\left\{0,2^m,\pm2^{\frac{m+k}{2}}\right\}$ for all $a,b\in \mathbb{F}_{2^m}$. By Equation (\ref{eqn-Walsh}), we have 
\begin{eqnarray*}
\operatorname{wt}(\mathbf{c}_{a,b})\in\left\{2^{m-1},\ 0,\ 2^{m-1}-2^{\frac{m+k}{2}-1},\ 2^{m-1}+2^{\frac{m+k}{2}-1}\right\}.
\end{eqnarray*}
According to Lemma~\ref{duqin} and the first three Pless power moments, we can easily obtain the weight distribution of $\mathcal{C}_{f}$ in Table \ref{table3}. By Lemma \ref{min}, substituting the minimal nonzero weight
$w_{\min}=2^{kl-1}-2^{\frac{kl+k}{2}-1}$ and the maximal nonzero weight
$w_{\max}=2^{kl-1}+2^{\frac{kl+k}{2}-1}$ into  (\ref{eq5min}),
we deduce that $\mathcal{C}_{f}$ is minimal if $k(l-1)\geq4$.
According to Lemma \ref{self}, we further deduce that
$\mathcal{C}_{f}$ is self-orthogonal whenever $k(l+1)\geq 6$.

\item When $l$ is even, $\gcd\left(q^2-1,q^l-1\right)=q^2-1$, so the number of solutions is $(q^2-1)+1=q^2=2^{2k}$ and the dimension of $V_{\varphi_{b}}$ is $2k$. Applying Lemma \ref{walsh2}, we then deduce that $W_{f}(a,b)\in\left\{0,\pm2^{\frac{m+2k}{2}}\right\}$ whenever $\Tr_{2^m/2^k}(b)c_{4}+\left(\Tr_{2^m/2^k}(b)c_{5}\right)^2\neq0$. Combining these two cases, we obtain $W_{f}(a,b)\in\left\{0,2^m,\pm2^{\frac{m+2k}{2}}\right\}$ for all $a,b\in \mathbb{F}_{2^m}$. By Equation (\ref{eqn-Walsh}), we have 
\begin{eqnarray*}
\operatorname{wt}(\mathbf{c}_{a,b})\in\left\{2^{m-1},\ 0,\ 2^{m-1}-2^{\frac{m+2k}{2}-1},\ 2^{m-1}+2^{\frac{m+2k}{2}-1}\right\}.
\end{eqnarray*}
According to Lemma~\ref{duqin} and the first three Pless power moments, we can easily obtain the weight distribution of $\mathcal{C}_{f}$ in Table \ref{table4}.
By Lemma \ref{min}, substituting the minimal nonzero weight
$w_{\min}=2^{kl-1}-2^{\frac{kl+2k}{2}-1}$ and the maximal nonzero weight
$w_{\max}=2^{kl-1}+2^{\frac{kl+2k}{2}-1}$ into  (\ref{eq5min}),
we deduce that $\mathcal{C}_{f}$ is minimal if $k(l-2)\geq4$.
According to Lemma \ref{self}, we further deduce that
$\mathcal{C}_{f}$ is self-orthogonal whenever $k(l+2)\geq 6$.
\end{enumerate}
\end{proof}

Secondly, we use the second class of $n$-to-1 mappings to construct linear codes in the following.

\begin{theorem}\label{q3q5code}
Let $q=2^k$ and $l=2^t$, where $k,t$ are positive integers, let $c_{1},c_{2}\in\mathbb{F}_{q^l}$, $c_{5}\in\mathbb{F}_{q}^{*}$, and let $c_{3},c_{3}',c_{3}'',c_{4},c_{4}',c_{4}''\in \mathbb{F}_{q}$, where $c_{3},c_{3}^{'},c_{3}^{''}$ are not all zero and $c_{4},c_{4}^{'},c_{4}^{''}$ are not all zero. Denote by
\begin{enumerate}
  \item $f_{1}(x)=\Tr_{q^l/q}\left(c_{1}x+c_{2}x^2+c_{3}x^3+c_{3}'x^{2q+1}+c_{3}''x^{q+2}\right)+c_{5}x\in \mathbb{F}_{q^l}[x]$; and
  \item $f_{2}(x)=\Tr_{q^l/q}\left(c_{1}x+c_{2}x^2+c_{4}x^5+c_{4}'x^{4q+1}+c_{4}''x^{q+4}\right)+c_{5}x\in \mathbb{F}_{q^l}[x]$.
\end{enumerate}

When $k$ is even, then $\mathcal{C}_{f_{1}}$ is a $\left[2^{lk}-1,lk+k,d\right]$ binary linear code with
\begin{eqnarray*}
\begin{cases}
d\geq2^{lk-1}-2^{\frac{lk+2k+2}{2}-1} & \text{if $c_{3}+c_{3}'+c_{3}''=0$, $c_{3}=0$ and $t>1$;}\\
d\geq2^{lk-1}-2^{\frac{lk+k+2}{2}-1} & \text{if $c_{3}+c_{3}'+c_{3}''=0$, $c_{3}\neq0$ and $t=1$, $k>2$;}\\ 
d\geq2^{lk-1}-2^{\frac{lk+k+2}{2}-1} & \text{if $c_{3}+c_{3}'+c_{3}''=0$, $c_{3}\neq0$, $c_{3}c_{3}''=c_{3}'^2$ and $t>1$;}\\ 
d\geq2^{lk-1}-2^{\frac{lk+2}{2}-1} & \text{if $c_{3}=c_{3}'=c_{3}''\neq0$.}
\end{cases}
\end{eqnarray*}

When $c_{3}+c_{3}'+c_{3}''=0$, $c_{3}=0$, $t>1$, $k$ is odd, then $\mathcal{C}_{f_{1}}$ is a binary three-weight
$\left[2^{lk}-1,lk+k,2^{lk-1}-2^{\frac{lk+2k+2}{2}-1}\right]$ linear code with weight enumerator
\begin{eqnarray}\label{enumerator1}
\nonumber&&1+\left(2^{lk-k-3}-2^{lk-2k-3}-2^{\frac{lk-2k-4}{2}}+2^{\frac{lk-4}{2}}\right)z^{2^{lk-1}-2^{\frac{lk+2k+2}{2}-1}}\\
\nonumber&&+\left(2^{lk+k}-2^{lk-k-2}+2^{lk-2k-2}-1\right)z^{2^{lk-1}}\\
&&+\left(2^{lk-k-3}-2^{lk-2k-3}+2^{\frac{lk-2k-4}{2}}-2^{\frac{lk-4}{2}}\right)z^{2^{lk-1}+2^{\frac{lk+2k+2}{2}-1}}.
\end{eqnarray}
If $k(l-2)\geq6$, then $\mathcal{C}_{f_1}$ is minimal. If $k(l+2)\geq 4$, then $\mathcal{C}_{f_1}$ is self-orthogonal.

When $c_{3}+c_{3}'+c_{3}''=0$, $c_{3}\neq0$, $t=1$, $k$ is odd, then $\mathcal{C}_{f_{1}}$ is a binary three-weight
$\left[2^{lk}-1,lk+k,2^{lk-1}-2^{\frac{lk+k+1}{2}-1}\right]$ linear code with weight enumerator
\begin{eqnarray}\label{enumerator2}
\nonumber&&1+\left(2^{lk-2}-2^{lk-k-2}-2^{\frac{lk-k-1}{2}-1}+2^{\frac{lk+k-1}{2}-1}\right)z^{2^{lk-1}-2^{\frac{lk+k+1}{2}-1}}\\
\nonumber&&+\left(2^{lk+k}+2^{lk-k-1}-2^{lk-1}-1\right)z^{2^{lk-1}}\\
&&+\left(2^{lk-2}-2^{lk-k-2}+2^{\frac{lk-k-1}{2}-1}-2^{\frac{lk+k-1}{2}-1}\right)z^{2^{lk-1}+2^{\frac{lk+k+1}{2}-1}}.
\end{eqnarray}
If $k(l-1)\geq5$, then $\mathcal{C}_{f_1}$ is minimal. If $k(l+1)\geq 5$, then $\mathcal{C}_{f_1}$ is self-orthogonal.

When $c_{3}=c_{3}'=c_{3}''\neq0$, $k$ is odd, then $\mathcal{C}_{f_{1}}$ is a binary  three-weight linear code with parameters
$\left[2^{lk}-1,lk+k,2^{lk-1}-2^{\frac{lk+2}{2}-1}\right]$ and weight enumerator
\begin{eqnarray}\label{enumerator3}
\nonumber&&1+\left(2^{k+lk-3}+2^{\frac{lk+2k}{2}-2}-2^{lk-3}-2^{\frac{lk}{2}-2}\right)z^{2^{lk-1}-2^{\frac{lk+2}{2}-1}}\\
\nonumber&&+\left(2^{lk+k-1}+2^{lk+k-2}+2^{lk-2}-1\right)z^{2^{lk-1}}\\
&&+\left(2^{k+lk-3}-2^{\frac{lk+2k}{2}-2}-2^{lk-3}+2^{\frac{lk}{2}-2}\right)z^{2^{lk-1}+2^{\frac{lk+2}{2}-1}}.
\end{eqnarray}
If $kl\geq6$, then $\mathcal{C}_{f_1}$ is minimal. If $kl\geq 4$, then $\mathcal{C}_{f_1}$ is self-orthogonal.

When $k\equiv0\pmod4$, then $\mathcal{C}_{f_{2}}$ is a $\left[2^{lk}-1,lk+k,d\right]$ binary linear code with  
\begin{eqnarray*}
\begin{cases}
d\geq2^{lk-1}-2^{\frac{lk+2k+4}{2}-1} \text{ if $c_{4}+c_{4}'+c_{4}''=0$, $c_{4}=0$ and $t>1$;}\\
d\geq2^{lk-1}-2^{\frac{lk+k+4}{2}-1} \quad \text{ if $c_{4}+c_{4}'+c_{4}''=0$, $c_{4}\neq0$ and $t=1$, $k>2$;}\\ 
d\geq2^{lk-1}-2^{\frac{lk+k+4}{2}-1} \quad \text{ if $c_{4}+c_{4}'+c_{4}''=0$, $c_{4}\neq0$ and $c_{4}'^4=\left(c_{4}\right)^3c_{4}''$, $t>1$;}\\ 
d\geq2^{lk-1}-2^{\frac{lk+4}{2}-1} \text{ if $c_{4}=c_{4}'=c_{4}''\neq0$.}
\end{cases}
\end{eqnarray*}

When $c_{4}+c_{4}'+c_{4}''=0$, $c_{4}=0$, $t>1$, $k\equiv2\pmod4$, then $\mathcal{C}_{f_{2}}$ is a binary three-weight
$\left[2^{lk}-1,lk+k,2^{lk-1}-2^{\frac{lk+2k+4}{2}-1}\right]$  linear code with weight enumerator
\begin{eqnarray*}
&&1+\left(2^{lk-k-5}-2^{lk-2k-5}+2^{\frac{lk-4}{2}-1}-2^{\frac{lk-2k-4}{2}-1}\right)z^{2^{lk-1}-2^{\frac{lk+2k+4}{2}-1}}\\
&&+\left(2^{lk+k}-2^{lk-k-4}+2^{lk-2k-4}-1\right)z^{2^{lk-1}}\\
&&+\left(2^{lk-k-5}-2^{lk-2k-5}-2^{\frac{lk-4}{2}-1}+2^{\frac{lk-2k-4}{2}-1}\right)z^{2^{lk-1}+2^{\frac{lk+2k+4}{2}-1}}.
\end{eqnarray*}
If $k(l-2)\geq8$, then $\mathcal{C}_{f_2}$ is minimal. If $k(l+2)\geq 2$, then $\mathcal{C}_{f_2}$ is self-orthogonal.

When $c_{4}+c_{4}'+c_{4}''=0$, $c_{4}=0$, $t=2$, $k\equiv1,3\pmod4$, then $\mathcal{C}_{f_{2}}$ is a binary three-weight
$\left[2^{lk}-1,lk+k,2^{lk-1}-2^{\frac{lk+2k+2}{2}-1}\right]$  linear code with weight enumerator
\begin{eqnarray*}
&&1+\left(2^{3k-3}+2^{2k-3}-2^{k-2}\right)z^{2^{4k-1}-2^{3k}}\\
&&+\left(2^{5k}-2^{3k-2}+2^{2k-2}-1\right)z^{2^{4k-1}}\\
&&+\left(2^{3k-3}-2^{2k-2}-2^{2k-3}+2^{k-2}\right)z^{2^{4k-1}+2^{3k}}.
\end{eqnarray*}
If $k(l-2)\geq6$, then $\mathcal{C}_{f_2}$ is minimal. If $k(l+2)\geq 4$, then $\mathcal{C}_{f_2}$ is self-orthogonal.

When $c_{4}+c_{4}'+c_{4}''=0$, $c_{4}=0$, $t>2$, and $k\equiv1,3\pmod4$, then $\mathcal{C}_{f_{2}}$ is a  binary three-weight
$\left[2^{lk}-1,lk+k,2^{lk-1}-2^{\frac{lk+2k+4}{2}-1}\right]$ linear code with weight enumerator
\begin{eqnarray*}
&&1+\left(2^{lk-k-5}-2^{lk-2k-5}+2^{\frac{lk-4}{2}-1}-2^{\frac{lk-2k-4}{2}-1}\right)z^{2^{lk-1}-2^{\frac{lk+2k+4}{2}-1}}\\
&&+\left(2^{lk+k}-2^{lk-k-4}+2^{lk-2k-4}-1\right)z^{2^{lk-1}}\\
&&+\left(2^{lk-k-5}-2^{lk-2k-5}-2^{\frac{lk-4}{2}-1}+2^{\frac{lk-2k-4}{2}-1}\right)z^{2^{lk-1}+2^{\frac{lk+2k+4}{2}-1}}.
\end{eqnarray*}
If $k(l-2)\geq8$, then $\mathcal{C}_{f_2}$ is minimal. If $k(l+2)\geq 2$, then $\mathcal{C}_{f_2}$ is self-orthogonal.

When $c_{4}+c_{4}'+c_{4}''=0$, $c_{4}\neq0$, $t=1$, $k\equiv1,3\pmod4$, then $\mathcal{C}_{f_{2}}$ is a binary three-weight
$\left[2^{lk}-1,lk+k,2^{lk-1}-2^{\frac{lk+k+1}{2}-1}\right]$  linear code with weight enumerator 
\begin{eqnarray*}
&&1+\left(2^{lk-2}-2^{lk-k-2}-2^{\frac{lk-k-1}{2}-1}+2^{\frac{lk+k-1}{2}-1}\right)z^{2^{lk-1}-2^{\frac{lk+k+1}{2}-1}}\\
&&+\left(2^{lk+k}+2^{lk-k-1}-2^{lk-1}-1\right)z^{2^{lk-1}}\\
&&+\left(2^{lk-2}-2^{lk-k-2}+2^{\frac{lk-k-1}{2}-1}-2^{\frac{lk+k-1}{2}-1}\right)z^{2^{lk-1}+2^{\frac{lk+k+1}{2}-1}}.
\end{eqnarray*}
If $k(l-1)\geq5$, then $\mathcal{C}_{f_2}$ is minimal. If $k(l+1)\geq 5$, then $\mathcal{C}_{f_2}$ is self-orthogonal.

When $c_{4}=c_{4}'=c_{4}''\neq0$, $k\equiv2\pmod4$, then $\mathcal{C}_{f_{2}}$ is a binary three-weight $\left[2^{lk}-1,lk+k,2^{lk-1}-2^{\frac{lk+4}{2}-1}\right]$ linear code with weight enumerator
\begin{eqnarray*}
&&1+\left(2^{k+lk-5}+2^{\frac{lk+2k}{2}-3}-2^{lk-5}-2^{\frac{lk}{2}-3}\right)z^{2^{lk-1}-2^{\frac{lk+4}{2}-1}}\\
&&+\left(2^{lk+k}-2^{lk+k-4}+2^{lk-4}-1\right)z^{2^{lk-1}}\\
&&+\left(2^{k+lk-5}-2^{\frac{lk+2k}{2}-3}-2^{lk-5}+2^{\frac{lk}{2}-3}\right)z^{2^{lk-1}+2^{\frac{lk+4}{2}-1}}.
\end{eqnarray*}
If $kl\geq8$, then $\mathcal{C}_{f_2}$ is minimal. If $kl\geq 2$, then $\mathcal{C}_{f_2}$ is self-orthogonal.
\end{theorem}

\begin{proof}
Since the proof for \(\mathcal{C}_{f_2}\) is similar to that for \(\mathcal{C}_{f_1}\), and their case analyses are also analogous, we omit the details of the proof for  \(\mathcal{C}_{f_2}\) here. We now prove the various cases for \(\mathcal{C}_{f_1}\) directly.
Let $m=kl$. We first determine $W_{f_{1}}(a,b)$ for any $a,b\in \mathbb{F}_{2^{m}}$. We have
\begin{eqnarray*}
W_{f_{1}}(a,b)&=&\sum_{x\in \mathbb{F}_{2^m}}(-1)^{\Tr_{2^m/2}\left(ax+b\left(\Tr_{q^l/q}\left(c_{1}x+c_{2}x^2+c_{3}x^3+c_{3}'x^{2q+1}+c_{3}''x^{q+2}\right)+c_{5}x\right)\right)}\\
&=&\sum_{x\in \mathbb{F}_{2^m}}(-1)^{\Tr_{2^m/2}(Q(x))},
\end{eqnarray*}
where $Q(x)=ax+b\left(\Tr_{q^l/q}\left(c_{1}x+c_{2}x^2+c_{3}x^3+c_{3}'x^{2q+1}+c_{3}''x^{q+2}\right)+c_{5}x\right)$.
According to Equation (\ref{btr(c)}), we now simplify $\Tr_{2^m/2}(Q(x))$:
\begin{eqnarray*}
\Tr_{2^m/2}(Q(x))&=&\Tr_{2^m/2}\left(\left(a+bc_{5}+\Tr_{2^m/2^k}(b)c_{1}+\left(\Tr_{2^m/2^k}(b)c_{2}\right)^{\frac{1}{2}}\right)x\right.\\
&&\left.+\Tr_{2^m/2^k}(b)c_{3}x^3+\Tr_{2^m/2^k}(b)c_{3}'x^{2q+1}+\Tr_{2^m/2^k}(b)c_{3}''x^{q+2}\right).
\end{eqnarray*}
If $\Tr_{2^m/2^k}(b)=0$, then
\begin{eqnarray*}
W_{f_{1}}(a,b)&=&\sum_{x\in \mathbb{F}_{2^m}}(-1)^{\mathrm{Tr}_{2^m/2}\left(\left(a+bc_{5}+\Tr_{2^m/2^k}(b)c_{1}+\left(\Tr_{2^m/2^k}(b)c_{2}\right)^{\frac{1}{2}}\right)x\right)}\\
&=&
\begin{cases}
2^m & \mbox{for }a+bc_{5}+\Tr_{2^m/2^k}(b)c_{1}+\left(\Tr_{2^m/2^k}(b)c_{2}\right)^{\frac{1}{2}}=0,\\
0& \mbox{for }a+bc_{5}+\Tr_{2^m/2^k}(b)c_{1}+\left(\Tr_{2^m/2^k}(b)c_{2}\right)^{\frac{1}{2}}\neq0.
\end{cases}
\end{eqnarray*}
Recall that $\dim\bigl(\mathcal{C}_{f_1}\bigr)=2m-\dim_{\mathbb{F}_{2}}\bigl(K_{1}\bigr)$, where $K_{1}$ is defined in Equation (\ref{K1}). Note that $W_{f_1}(a,b)=2^m$ if and only if $\Tr_{2^m/2^k}(b)=0$ and 
\begin{eqnarray}\label{du}
&a+bc_{5}+\Tr_{2^m/2^k}(b)c_{1}+\left(\Tr_{2^m/2^k}(b)c_{2}\right)^{\frac{1}{2}}=0.
\end{eqnarray}
Since $c_{3},c_{3}^{'},c_{3}^{''}$ are not all zero and Equation~(\ref{du}) determines $a$ uniquely for exactly $b$. Hence there are $2^{m-k}$ solution pairs $(a,b)$, which gives $\dim_{\mathbb{F}_{2}}(K_{1})\geq m-k$ and $\dim(\mathcal{C}_{f_1})\leq m+k$.
If $\Tr_{2^m/2^k}(b)\neq0$, let $A:=\Tr_{2^m/2^k}(b)$. The bilinear form of $\varphi_{a,b}(x)=\mathrm{Tr}_{2^m/2}(Q(x))$ is given by
\begin{eqnarray*}
B_{\varphi_{a,b}}(x,y)&=&\varphi_{a,b}(x+y)+\varphi_{a,b}(x)+\varphi_{a,b}(y)\\
&=&\Tr_{2^m/2}\left(Ac_{3}\left(x^2y+xy^2\right)+Ac_{3}'\left(x^{2q}y+xy^{2q}\right)+Ac_{3}''\left(x^qy^2+x^2y^q\right)\right)\\
&=&\Tr_{2^m/2}\left(\left(\left(Ac_{3}\right)^2y^{2q}+\left(Ac_{3}\right)^4y^{8q}+\left(Ac_{3}'\right)^2y^{2}\right.\right.\\
&&\left.\left.+\left(Ac_{3}'\right)^4y^{8q^2}+\left(Ac_{3}''\right)^4y^{8}+\left(Ac_{3}''\right)^2y^{2q^2}\right)x^{4q}\right)\\
&=&\Tr_{2^m/2}\left(L_{b}(y)x^{4q}\right),
\end{eqnarray*}
with 
\begin{eqnarray*}
L_{b}(y)&=&\left(Ac_{3}'\right)^4y^{8q^2}+\left(Ac_{3}''\right)^2y^{2q^2}+\left(Ac_{3}\right)^4y^{8q}+\left(Ac_{3}\right)^2y^{2q}+\left(Ac_{3}''\right)^4y^{8}+\left(Ac_{3}'\right)^2y^{2}.\\
\end{eqnarray*}
Denote by $V_{\varphi_{b}}=\ker(L_{b})=\left\{y\in \mathbb{F}_{2^m} : L_{b}(y)=0\right\}$.
The conventional $2$-associate of $L_{b}(y)$ is given by $l_{b}(y)=$
\begin{eqnarray*}
\left(Ac_{3}'\right)^4y^{2k+3}+\left(Ac_{3}''\right)^2y^{2k+1}+\left(Ac_{3}\right)^4y^{k+3}+\left(Ac_{3}\right)^2y^{k+1}+\left(Ac_{3}''\right)^4y^{3}+\left(Ac_{3}'\right)^2y.
\end{eqnarray*}
According to Lemma \ref{wubaof}, we have
\begin{eqnarray*}
\dim\left(V_{\varphi_{b}}\right)=\deg\left(\mathrm{gcrd}\left(l_{b}(y),y^{kl}-1\right)\right).
\end{eqnarray*}
For a fixed $b$ with $A\neq0$, $W_{f_1}(a,b)=2^m$ implies that the bilinear form vanishes, which is equivalent to
\begin{eqnarray*}
\deg\left(\mathrm{gcrd}\left(l_{b}(y),y^{kl}-1\right)\right)=m.
\end{eqnarray*}
Conversely, if this degree equals $m$, then the bilinear form vanishes and exactly one $a$ satisfies $W_{f_1}(a,b)=2^m$; if this degree is less than $m$, no such $a$ exists. Thus the additional solution pairs with $A\neq0$ occur exactly when the above gcrd has degree $m$. If $\text{gcrd}\left(l_{b}(y),y^{kl}-1\right)\leq m$ for $b$ with $A\neq0$, then
\begin{eqnarray*}
\dim_{\mathbb{F}_{2}}(K_{1})=m-k,\qquad
\dim\bigl(\mathcal{C}_{f_1}\bigr)=m+k.
\end{eqnarray*}
If $\text{gcrd}\left(l_{b}(y),y^{kl}-1\right)=m$ for all $b$ with $A\neq0$, then
\begin{eqnarray*}
\dim_{\mathbb{F}_{2}}(K_{1})=m,\qquad
\dim\bigl(\mathcal{C}_{f_1}\bigr)=m.
\end{eqnarray*}
Otherwise, $\dim\bigl(\mathcal{C}_{f_1}\bigr)$ lies between $m$ and $m+k$.
According to Lemma \ref{wubaof}, we need to determine $\text{gcrd}\left(l_{b}(y),y^{kl}-1\right)$.
Since $l=2^t$ ($t$ is a positive integer), $y^{kl}-1=\left(y^k+1\right)^l$ holds in characteristic $2$.
We decompose $l_{b}(y)$ into two parts and compute the right greatest common divisor of each part with $y^{k}+1$:
\begin{eqnarray}\label{eq26}
\nonumber&\left(Ac_{3}'\right)^4y^{2k+3}+\left(Ac_{3}\right)^4y^{k+3}+\left(Ac_{3}''\right)^4y^{3}\\
=&\left(\left(Ac_{3}'\right)^4y^{k+3}+\left(Ac_{3}'+Ac_{3}\right)^4y^{3}\right)\left(y^k+1\right)+A^4\left(c_{3}+c_{3}'+c_{3}''\right)^4y^3.
\end{eqnarray}
Similar to Equation (\ref{eq26}), we obtain that 
\begin{eqnarray}\label{eq27}
\nonumber l_{b}(y)=&\left(\left(Ac_{3}'\right)^4y^{k+3}+\left(Ac_{3}'+Ac_{3}\right)^4y^{3}+\left(Ac_{3}''\right)^2y^{k+1}+\left(Ac_{3}''+Ac_{3}\right)^2y\right)\left(y^k+1\right)\\
&+A^4\left(c_{3}+c_{3}'+c_{3}''\right)^4y^3+A^2\left(c_{3}+c_{3}'+c_{3}''\right)^2y.
\end{eqnarray}

\textbf{Case 1.}\quad$c_{3}+c_{3}'+c_{3}''=0$.

Under this condition, we have 
\begin{eqnarray*} l_{b}(y)=&\left(\left(Ac_{3}'\right)^4y^{k+3}+\left(Ac_{3}'+Ac_{3}\right)^4y^{3}+\left(Ac_{3}''\right)^2y^{k+1}+\left(Ac_{3}''+Ac_{3}\right)^2y\right)\left(y^k+1\right).
\end{eqnarray*}
Hence, we have 
\begin{eqnarray*}
\text{gcrd}\left(l_{b}(y),y^{kl}-1\right)=\text{gcrd}\left(l_{b}(y)/_{r}\bigr(y^k+1\bigl),\bigl(y^{k}+1\bigr)^{l-1}\right)\bigl(y^k+1\bigr),
\end{eqnarray*}
where $l_{b}(y)/_{r}\bigr(y^k+1\bigl)=\left(Ac_{3}'\right)^4y^{k+3}+\left(Ac_{3}'+Ac_{3}\right)^4y^{3}+\left(Ac_{3}''\right)^2y^{k+1}+\left(Ac_{3}''+Ac_{3}\right)^2y$. As in Equations (\ref{eq26}) and (\ref{eq27}), we obtain
\begin{eqnarray}\label{eq28}
\nonumber&&\left(Ac_{3}'\right)^4y^{k+3}+\left(Ac_{3}'+Ac_{3}\right)^4y^{3}+\left(Ac_{3}''\right)^2y^{k+1}+\left(Ac_{3}''+Ac_{3}\right)^2y\\
&&=\left(\left(Ac_{3}'\right)^4y^3+\left(Ac_{3}''\right)^2y\right)\left(y^k+1\right)+\left(Ac_{3}\right)^4y^3+\left(Ac_{3}\right)^2y.
\end{eqnarray}

\quad\textbf{Case 1.1}\quad$c_{3}=0$ and $t>1$.

Under this condition, we have
\begin{eqnarray}\label{eq29}
l_{b}(y)=\left(\left(Ac_{3}'\right)^4y^3+\left(Ac_{3}''\right)^2y\right)\left(y^{2k}+1\right).
\end{eqnarray}
Hence, we have 
\begin{eqnarray*}
\text{gcrd}\left(l_{b}(y),y^{kl}-1\right)=\text{gcrd}\left(l_b(y)/_r \bigl(y^{2k}+1\bigr),\bigl(y^{k}+1\bigr)^{l-2}\right)\bigl(y^k+1\bigr)^2,
\end{eqnarray*}
where $l_b(y)/_r \bigl(y^{2k}+1\bigr)=\left(Ac_{3}'\right)^4y^3+\left(Ac_{3}''\right)^2y$.
Since $l\geq3$, we further analyze 
\begin{eqnarray}\label{eq30}
\text{gcrd}\left(\left(Ac_{3}'\right)^4y^3+\left(Ac_{3}''\right)^2y,\bigl(y^{k}+1\bigr)^{l-2}\right).
\end{eqnarray}
Since $c_{3}+c_{3}^{'}+c_{3}^{''}=0$ and $c_{3}=0$, we have $c_{3}'=c_{3}''$. Now set $A_{1}=Ac_{3}'=Ac_{3}''$. Then we consider
\begin{eqnarray}\label{eq30'1}
\text{gcrd}\left(A_{1}^4y^3+A_{1}^2y,\bigl(y^{k}+1\bigr)^{l-2}\right).
\end{eqnarray}
In the divisions below we assume \(k\ge3\); the cases \(k=1,2\) are checked directly from Equation (\ref{eq30'1}). We now treat the even and odd cases of \(k\) separately.
\begin{enumerate}
\item When $k$ is even, we continue the right Euclidean algorithm in Equation~(\ref{eq30'1}) until the remainder is zero,
\begin{eqnarray*}
&&y^k+1=\left(\left(A_{1}^{-4}\right)^{2^{k-3}}y^{k-3}+\left(A_{1}^{-2}\right)^{2^{k-3}}\left(A_{1}^{-4}\right)^{2^{k-5}}y^{k-5}+\cdots\right.\\
&&\left.+\left(A_{1}^{-2}\right)^{\sum_{i=1}^{\frac{k}{2}-2}2^{k-2i-1}}\left(A_{1}^{-4}\right)^2y\right)\left(A_{1}^4y^3+A_{1}^2y\right)\\ 
&&+\left(A_{1}^{-2}\right)^{\sum_{i=1}^{\frac{k}{2}-1}2^{k-2i-1}}y^2+1.
\end{eqnarray*}
Let $s_{1}:=\sum_{i=1}^{\frac{k}{2}-1}2^{k-2i-1}$. Then
\begin{eqnarray*}
A_{1}^4y^3+A_{1}^2y&=&\left(A_{1}\right)^4\left(A_{1}\right)^{4s_{1}}y\left(\left(A_{1}\right)^{-2s_{1}}y^2+1\right)+\left(A_{1}\right)^2\left[\left(A_{1}\right)^{2+4s_{1}}+1\right]y.
\end{eqnarray*}
Then we obtain 
\begin{eqnarray}\label{if1}
\nonumber  & \mathrm{gcrd}\left(A_{1}^4y^3+A_{1}^2y,y^k+1\right)\\
& =\begin{cases}
 \left(A_{1}\right)^{-2s_{1}}y^2+1 & \text{if } \left(A_{1}\right)^{2+4s_{1}}=1,\\
 1 & \text{if } \left(A_{1}\right)^{2+4s_{1}}\neq1.
\end{cases}
\end{eqnarray}
When $\left(A_{1}\right)^{2+4s_{1}}=1$, we have
\[
A_{1}^4y^3+A_{1}^2y=\left(A_{1}\right)^4\left(A_{1}\right)^{4s_{1}}y\left(\left(A_{1}\right)^{-2s_{1}}y^2+1\right).
\]
Since $\operatorname{gcrd}\bigl(\left(A_{1}\right)^4\left(A_{1}\right)^{4s_{1}}y,y^k+1\bigr)=1$, applying Lemma \ref{pr} gives
\begin{eqnarray*}
\mathrm{gcrd}\left(A_{1}^4y^3+A_{1}^2y,\bigl(y^k+1\bigr)^{l-2}\right)=\left(A_{1}\right)^{-2s_{1}}y^2+1.
\end{eqnarray*}
When $\left(A_{1}\right)^{2+4s_{1}}\neq1$, we obtain $\mathrm{gcrd}\left(A_{1}^4y^3+A_{1}^2y,\bigl(y^k+1\bigr)^{l-2}\right)=1$ by Lemma \ref{pr}.
Then we obtain 
\begin{eqnarray*}
\mathrm{gcrd}\left(y^{kl}-1,l_{b}(y)\right)=\begin{cases}
\left(\left(A_{1}\right)^{-2s_{1}}y^2+1\right)\left(y^{2k}+1\right) & \text{if } \left(A_{1}\right)^{2+4s_{1}}=1,\\
 y^{2k}+1 & \text{if }\ \left(A_{1}\right)^{2+4s_{1}}\neq1.
\end{cases}
\end{eqnarray*}
Consequently, we arrive at the final conclusion: $\deg\left(\text{gcrd}\left(l_{b}(y),y^{kl}-1\right)\right)=2k\ \text{or}\ 2k+2$ and $\dim\left(V_{\varphi_{b}}\right)=2k\text{ or }2k+2$.
Applying Lemma \ref{walsh2}, we then deduce that $W_{f_{1}}(a,b)\in\left\{0,\pm2^{\frac{m+2k}{2}},\pm2^{\frac{m+2k+2}{2}}\right\}$ whenever $\Tr_{2^m/2^k}(b)\neq0$. Combining these two cases, we have $W_{f_{1}}(a,b)\in\left\{0,2^m,\pm2^{\frac{m+2k}{2}},\pm2^{\frac{m+2k+2}{2}}\right\}$ for all $a,b\in \mathbb{F}_{2^m}$. By Equation (\ref{eqn-Walsh}), we have 
\begin{eqnarray*}
&&\operatorname{wt}(\mathbf{c}_{a,b})\in\left\{2^{m-1},\ 0,\ 2^{m-1}-2^{\frac{m+2k}{2}-1},\ 2^{m-1}+2^{\frac{m+2k}{2}-1},\right.\ \\ &&\left.2^{m-1}-2^{\frac{m+2k+2}{2}-1},\ 2^{m-1}+2^{\frac{m+2k+2}{2}-1}\right\}.
\end{eqnarray*}

\item When $k$ is odd, we continue the right Euclidean algorithm in Equation~(\ref{eq30'1}) until the remainder is zero,
\begin{eqnarray*}
&&y^k+1\\
&=&\left(\left(A_{1}^{-4}\right)^{2^{k-3}}y^{k-3}+\left(A_{1}^{-2}\right)^{2^{k-3}}\left(A_{1}^{-4}\right)^{2^{k-5}}y^{k-5}+\cdots\right.\\
&&\left.+\left(A_{1}^{-2}\right)^{\sum_{i=1}^{\lfloor\frac{k}{2}\rfloor-1}2^{k-2i-1}}\left(A_{1}^{-4}\right)\right)\left(A_{1}^4y^3+A_{1}^2y\right)+\left(A_{1}^{-2}\right)^{\sum_{i=1}^{\lfloor\frac{k}{2}\rfloor}2^{k-2i-1}}y+1.
\end{eqnarray*}
Let $s_{2}:=\sum_{i=1}^{\lfloor\frac{k}{2}\rfloor}2^{k-2i-1}$. Then
\begin{eqnarray*}
&&A_{1}^4y^3+A_{1}^2y\\
&=&\left(A_{1}\right)^4\left(A_{1}^2\right)^{4s_{2}}\left(y^2+\left(A_{1}^{4s_{2}}\right)y\right)\left(\left(A_{1}\right)^{-2s_{2}}y+1\right)\\ 
&&+\left(A_{1}\right)^2\left[\left(A_{1}\right)^{2+12s_{2}}+1\right]y.
\end{eqnarray*}
Because $\left(A_{1}\right)^{2+12s_{2}}+1=0$, we have
\begin{eqnarray}\label{if2}
\mathrm{gcrd}\left(y^{k}+1,A_{1}^4y^3+A_{1}^2y\right)=\left(A_{1}\right)^{-2s_{2}}y+1.
\end{eqnarray}
Since $t\geq2$, we have $l\geq4$ and  
\begin{eqnarray*}
A_{1}^4y^3+A_{1}^2y=\bigl(A_{1}^{4+8s_{2}}y^2+A_{1}^{4+12s_{2}}y\bigr)\bigl(A_{1}^{-2s_{2}}y+1\bigr).
\end{eqnarray*}
We have $A_{1}^{4+8s_{2}}y^2+A_{1}^{4+12s_{2}}y=A_{1}^2\bigl(A_{1}^{-4s_{2}}y^2+y\bigr)$, so we consider $\operatorname{gcrd}\bigl(y+ A_{1}^{-4s_{2}}y^2,y^k+1\bigr)$:
\begin{eqnarray*}
y^k+1&=&\bigl(\bigl(A_{1}^{4s_{2}}\bigr)^{2^{k-2}}y^{k-2}+\bigl(A_{1}^{4s_{2}}\bigr)^{2^{k-2}+2^{k-3}}y^{k-3}+\cdots+\bigl(A_{1}^{4s_{2}}\bigr)^{\sum_{i=0}^{k-2}2^{i}}\bigr)\\
&&\bigl(\left(A_{1}\right)^{-4s_{2}}y^2+y\bigr)+\bigl(\bigl(A_{1}^{4s_{2}}\bigr)^{\sum_{i=0}^{k-2}2^{i}}y+1\bigr).
\end{eqnarray*}
and
\begin{eqnarray*}
\left(A_{1}\right)^{-4s_{2}}y^2+y=A_{1}^{-4s_{2}}\left[\left(A_{1}^{-4s_{2}}\right)^{2\sum_{i=0}^{k-2}2^{i}}\right]y\bigl(\bigl(A_{1}^{4s_{2}}\bigr)^{\sum_{i=0}^{k-2}2^{i}}y+1\bigr).
\end{eqnarray*}
Thus $\operatorname{gcrd}\bigl(\left(A_{1}\right)^{-4s_{2}}y^2+y,y^k+1\bigr)=\bigl(A_{1}^{4s_{2}}\bigr)^{\sum_{i=0}^{k-2}2^{i}}y+1$ since $\operatorname{gcrd}\bigl(y,y^k+1\bigr)=1$. Then we continue to analyze
\begin{eqnarray*}
\left(A_{1}\right)^{-4s_{2}}y^2+y=y\bigl(\bigl(A_{1}^{4s_{2}}\bigr)^{2^{k-1}-1}y+1\bigr).
\end{eqnarray*}
Since $\operatorname{gcrd}\bigl(y,y^k+1\bigr)=1$, we have $\operatorname{gcrd}\left(y,\bigl(y^k+1\bigr)^{l-3}\right)=1$ according to Lemma \ref{pr}. 
We then have
\begin{eqnarray*}
\operatorname{gcrd}\left(A_{1}^4y^3+A_{1}^2y,\bigl(y^{k}+1\bigr)^{l-2}\right)=\bigl(\bigl(A_{1}^{4s_{2}}\bigr)^{\sum_{i=0}^{k-2}2^{i}}y+1\bigr)\bigl(\left(A_{1}\right)^{-2s_{2}}y+1\bigr).
\end{eqnarray*}
We finally obtain
\begin{eqnarray*}
\operatorname{gcrd}\left(l_b(y),y^{kl}-1\right)=\bigl(\bigl(A_{1}^{4s_{2}}\bigr)^{\sum_{i=0}^{k-2}2^{i}}y+1\bigr)\bigl(\left(A_{1}\right)^{-2s_{2}}y+1\bigr)\bigl(y^{2k}+1\bigr).
\end{eqnarray*}
Consequently, we conclude that $\deg\left(\text{gcrd}\left(l_{b}(y),y^{kl}-1\right)\right)=2k+2$ and $$\dim\left(V_{\varphi_{b}}\right)=2k+2.$$
Applying Lemma \ref{walsh2}, we then deduce that $W_{f_{1}}(a,b)\in\left\{0,\pm2^{\frac{m+2k+2}{2}}\right\}$ whenever $\Tr_{2^m/2^k}(b)\neq0$. Combining these two cases, we obtain $W_{f_{1}}(a,b)\in\left\{0,2^m,\pm2^{\frac{m+2k+2}{2}}\right\}$ for all $a,b\in \mathbb{F}_{2^m}$. By Equation (\ref{eqn-Walsh}), we have  
\begin{eqnarray*}
\operatorname{wt}(\mathbf{c}_{a,b})\in\left\{2^{m-1},\ 0,\ 2^{m-1}-2^{\frac{m+2k+2}{2}-1},\ 2^{m-1}+2^{\frac{m+2k+2}{2}-1}\right\}.
\end{eqnarray*}
By Lemma~\ref{duqin} and the first three Pless power moments, we can easily obtain Equation (\ref{enumerator1}).
\end{enumerate}

\quad\textbf{Case 1.2}\quad$c_{3}\neq0$.

Under this condition, the remainder term $\left(Ac_{3}\right)^4y^3+\left(Ac_{3}\right)^2y$ in Equation (\ref{eq28}) is not equal to zero. We need to continue applying the right Euclidean algorithm to $\left(Ac_{3}\right)^4y^3+\left(Ac_{3}\right)^2y$ and $y^k+1$ until the final remainder term is zero. We further analyze 
\begin{eqnarray}\label{eq31}
\text{gcrd}\left(\left(Ac_{3}\right)^4y^3+\left(Ac_{3}\right)^2y, y^k+1\right).
\end{eqnarray}

\quad\quad\textbf{Case 1.2.1}\quad$t=1$.

Under this condition, we know $l=2$. In what follows, we treat the odd and even cases of \(k\) separately.
\begin{enumerate}
\item Assume that $k$ is even.
The result of (\ref{eq31}) is similar to Equation (\ref{if1}), so we present it directly by letting $B_{1}:=Ac_{3}$. Then we have
\begin{eqnarray*}
\mathrm{gcrd}\left(B_{1}^4y^3+B_{1}^2y,y^k+1\right)=\begin{cases}
\left(B_{1}\right)^{-2s_{1}}y^2+1 & \text{if } \left(B_{1}\right)^{2+4s_{1}}=1,\\
1 & \text{if } \left(B_{1}\right)^{2+4s_{1}}\neq1.
\end{cases}
\end{eqnarray*}
Since $l=2$, we obtain
\begin{eqnarray}\label{if3}
& \nonumber \mathrm{gcrd}\left(y^{kl}-1,l_{b}(y)\right)\\
& =\begin{cases}
\left(\left(B_{1}\right)^{-2s_{1}}y^2+1\right)\left(y^{k}+1\right) & \text{if } \left(B_{1}\right)^{2+4s_{1}}=1, \\
y^{k}+1 & \text{if } \left(B_{1}\right)^{2+4s_{1}}\neq1.
\end{cases}
\end{eqnarray}
Consequently, we derive $\deg\left(\text{gcrd}\left(l_{b}(y),y^{kl}-1\right)\right)=k\ \text{or}\ k+2$ and $$\dim\left(V_{\varphi_{b}}\right)=k\text{ or }k+2.$$
Applying Lemma \ref{walsh2}, we then deduce that $W_{f_{1}}(a,b)\in\left\{0,\pm2^{\frac{m+k}{2}},\pm2^{\frac{m+k+2}{2}}\right\}$ whenever $\Tr_{2^m/2^k}(b)\neq0$. Combining these two cases, we obtain $W_{f_{1}}(a,b)\in\left\{0,2^m,\pm2^{\frac{m+k}{2}},\pm2^{\frac{m+k+2}{2}}\right\}$ for all $a,b\in \mathbb{F}_{2^m}$. By Equation (\ref{eqn-Walsh}), we have 
\begin{eqnarray*}
&&\operatorname{wt}(\mathbf{c}_{a,b})\in\left\{2^{m-1},\ 0,\ 2^{m-1}-2^{\frac{m+k}{2}-1},\ 2^{m-1}+2^{\frac{m+k}{2}-1},\right.\\
&&\left.\ 2^{m-1}-2^{\frac{m+k+2}{2}-1},\ 2^{m-1}+2^{\frac{m+k+2}{2}-1}\right\}.
\end{eqnarray*}

\item Assume that $k$ is odd.
The result of (\ref{eq31}) is similar to Equation (\ref{if2}), and we keep the notation $B_{1}=Ac_{3}$. Then we have $$\text{gcrd}\left(\left(Ac_{3}\right)^4y^3+\left(Ac_{3}\right)^2y, y^k+1\right)=B_{1}^{-2s_{2}}y+1.$$ Hence $\dim\left(V_{\varphi_{b}}\right)=k+1.$
Applying Lemma \ref{walsh2}, we then deduce that $$W_{f_{1}}(a,b)\in\left\{0,\pm2^{\frac{m+k+1}{2}}\right\}$$ whenever $\Tr_{2^m/2^k}(b)\neq0$. Combining these two cases, we obtain $W_{f_{1}}(a,b)\in\left\{0,2^m,\pm2^{\frac{m+k+1}{2}}\right\}$ for all $a,b\in \mathbb{F}_{2^m}$. By Equation (\ref{eqn-Walsh}), we have 
\begin{eqnarray*}
\operatorname{wt}(\mathbf{c}_{a,b})\in\left\{2^{m-1},\ 0,\ 2^{m-1}-2^{\frac{m+k+1}{2}-1},\ 2^{m-1}+2^{\frac{m+k+1}{2}-1}\right\}.
\end{eqnarray*}
By Lemma~\ref{duqin} and the first three Pless power moments, we can easily obtain Equation (\ref{enumerator2}).
\end{enumerate}

\quad\quad\textbf{Case 1.2.2}\label{case1.2.2}\quad$t>1$, $k$ is even and $c_{3}c_{3}''=\left(c_{3}'\right)^2$.

The computation in Equation (\ref{if3}) similarly gives $\operatorname{gcrd}\bigl(l_{b}(y),y^{2k}+1\bigr)$. Building on this result, we further compute $\operatorname{gcrd}\Bigl(l_{b}(y)/_{r}\Bigl[\bigl(B_1^{-2s_1}y^2+1\bigr)\bigl(y^k+1\bigr)\Bigr],\bigl(y^{k}+1\bigr)^{l-2}\Bigr)$.
If $B_{1}^{2+4s_{1}}\neq1$, the right greatest common divisor in Equation (\ref{eq31}) equals $1$. According to Lemma \ref{pr}, $l_{b}(y)$ contains no right divisors of $y^k+1$ other than $y^k+1$ itself, which implies $\text{gcrd}\left(l_{b}(y),y^{kl}-1\right)=y^k+1$.
If $B_{1}^{2+4s_{1}}=1$, we need to calculate 
\begin{eqnarray*}
\bigl(\left(Ac_{3}'\right)^4y^{k+3}+\left(Ac_{3}'+Ac_{3}\right)^4y^{3}+\left(Ac_{3}''\right)^2y^{k+1}+\left(Ac_{3}''+Ac_{3}\right)^2y\bigr)/_{r}\bigl(\left(B_{1}\right)^{-2s_{1}}y^2+1\bigr), 
\end{eqnarray*}
where $l_b(y)/_r \bigl(y^k+1\bigr)=\left(Ac_{3}'\right)^4y^{k+3}+\left(Ac_{3}'+Ac_{3}\right)^4y^{3}+\left(Ac_{3}''\right)^2y^{k+1}+\left(Ac_{3}''+Ac_{3}\right)^2y$.
We can decompose the calculation into two parts:
\begin{eqnarray*}
\left(Ac_{3}^{'}\right)^4y^{k+3}+\left(Ac_{3}^{''}\right)^2y^{k+1}&=&\left(Ac_{3}^{'}\right)^4\left(\left(Ac_{3}\right)^{2s_{1}}\right)^{2^{k+1}}y^{k+1}\left(\left(B_{1}\right)^{-2s_{1}}y^2+1\right)\\
&&+\left[\left(Ac_{3}^{''}\right)^2+\left(Ac_{3}^{'}\right)^4\left(\left(Ac_{3}\right)^{2s_{1}}\right)^{2^{k+1}}\right]y^{k+1}
\end{eqnarray*}
and 
\begin{eqnarray}\label{eq32}
\nonumber\left(Ac_{3}^{'}+Ac_{3}\right)^4y^3+\left(Ac_{3}^{''}+Ac_{3}\right)^2y&=&\left(Ac_{3}^{'}+Ac_{3}\right)^4\left(Ac_{3}\right)^{4s_{1}}y^{k+1}\left(\left(B_{1}\right)^{-2s_{1}}y^2+1\right)\notag\\
&&+\left[\left(Ac_{3}^{''}+Ac_{3}\right)^2+\left(Ac_{3}^{'}+Ac_{3}\right)^4\left(Ac_{3}\right)^{4s_{1}}\right]y.
\end{eqnarray}
Because $B_{1}=Ac_{3}$ and $c_{3}c_{3}''=\left(c_{3}'\right)^2$, we have 
\begin{eqnarray*}
\left(Ac_{3}^{''}\right)^2+\left(Ac_{3}^{'}\right)^4\left(\left(Ac_{3}\right)^{2s_{1}}\right)^{2^{k+1}}&=&\left(Ac_{3}^{''}\right)^2+\left(Ac_{3}^{'}\right)^4\left(Ac_{3}\right)^{4s_{1}}\\
&=&\left(Ac_{3}^{''}\right)^2+\left(Ac_{3}^{'}\right)^4\left(Ac_{3}\right)^{-2}\\
&=&\left(Ac_{3}\right)^{-2}\left[\left(Ac_{3}\right)^{2}\left(Ac_{3}^{''}\right)^2+\left(Ac_{3}^{'}\right)^4\right]\\
&=&0.
\end{eqnarray*}
As above, the remainder in Equation (\ref{eq32}) equals zero. Then we have
\begin{eqnarray}\label{right1}
\nonumber&&\left(Ac_{3}'\right)^4y^{k+3}+\left(Ac_{3}'+Ac_{3}\right)^4y^{3}+\left(Ac_{3}''\right)^2y^{k+1}+\left(Ac_{3}''+Ac_{3}\right)^2y\\
\nonumber &=&\left(\left(Ac_{3}'\right)^4\left(Ac_{3}\right)^{4s_{1}}y^{k+1}+\left(Ac_{3}'+Ac_{3}\right)^4\left(Ac_{3}\right)^{4s_{1}}y\right)\left(\left(B_{1}\right)^{-2s_{1}}y^2+1\right).\\
\end{eqnarray}
Because $t>1$, we consider $\operatorname{gcrd}\bigl(\left(Ac_{3}'\right)^4\left(Ac_{3}\right)^{4s_{1}}y^{k+1}+\left(Ac_{3}'+Ac_{3}\right)^4\left(Ac_{3}\right)^{4s_{1}}y,y^k+1\bigr)$:
\begin{eqnarray*}
&&\left(Ac_{3}'\right)^4\left(Ac_{3}\right)^{4s_{1}}y^{k+1}+\left(Ac_{3}'+Ac_{3}\right)^4\left(Ac_{3}\right)^{4s_{1}}y\\
&=&\left(Ac_{3}'\right)^4\left(Ac_{3}\right)^{4s_{1}}y\left(y^k+1\right)+\left(Ac_{3}\right)^4\left(Ac_{3}\right)^{4s_{1}}y.
\end{eqnarray*}
Since $\text{gcrd}\left(\left(Ac_{3}\right)^4\left(Ac_{3}\right)^{4s_{1}}y,y^k+1\right)=1$, Lemma \ref{pr} gives
\begin{eqnarray}\label{eq33}
\text{gcrd}\left(l_{b}(y),y^{kl}-1\right)=\left(B_{1}^{-2s_{1}}y^2+1\right)\left(y^{k}+1\right).
\end{eqnarray}
Consequently, we arrive at the final conclusion: $\deg\left(\text{gcrd}\left(l_{b}(y),y^{kl}-1\right)\right)=k\ \text{or}\ k+2$ and $\dim\left(V_{\varphi_{b}}\right)=k\text{ or }k+2$. 
Applying Lemma \ref{walsh2}, we then deduce that $W_{f_{1}}(a,b)\in\left\{0,\pm2^{\frac{m+k}{2}},\pm2^{\frac{m+k+2}{2}}\right\}$ whenever $\Tr_{2^m/2^k}(b)\neq0$. Combining these two cases, we obtain $W_{f_{1}}(a,b)\in\left\{0,2^m,\pm2^{\frac{m+k}{2}},\pm2^{\frac{m+k+2}{2}}\right\}$ for all $a,b\in \mathbb{F}_{2^m}$. By Equation (\ref{eqn-Walsh}), we have 
\begin{eqnarray*}
&&\operatorname{wt}(\mathbf{c}_{a,b})\in\left\{2^{m-1},\ 0,\ 2^{m-1}-2^{\frac{m+k}{2}-1},\ 2^{m-1}+2^{\frac{m+k}{2}-1},\right.\\
&&\left.\ 2^{m-1}-2^{\frac{m+k+2}{2}-1},\ 2^{m-1}+2^{\frac{m+k+2}{2}-1}\right\}.
\end{eqnarray*}

\textbf{Case 2.} $c_{3}=c_{3}'=c_{3}''\neq0$.

Under this condition, we have $c_{3}+c_{3}^{'}+c_{3}^{''}=c_{3}=c_{3}^{'}=c_{3}^{''}\neq0$. According to Equation (\ref{eq27}), we have 
\begin{eqnarray}\label{case2eq1}
\nonumber \text{gcrd}\left(l_{b}(y),y^k+1\right)=\text{gcrd}\left(\left[A\left(c_{3}+c_{3}^{'}+c_{3}^{''}\right)\right]^4y^3+\left[A\left(c_{3}+c_{3}^{'}+c_{3}^{''}\right)\right]^2y,y^k+1\right).\\
\end{eqnarray}

\quad\textbf{Case 2.1}\quad $k$ is even.

Let $B_{2}:=A\left(c_{3}+c_{3}'+c_{3}''\right)=Ac_{3}=Ac_{3}^{'}=Ac_{3}^{''}$. Similar to Equation (\ref{if1}), we have 
\begin{eqnarray*}
\mathrm{gcrd}\left(y^{k}+1,l_{b}(y)\right)=\begin{cases}
\left(B_{2}\right)^{-2s_{1}}y^2+1 & \text{if } B_{2}^{2+4s_{1}}=1,\\
1 & \text{if } B_{2}^{2+4s_{1}}\neq1,\ .
\end{cases}
\end{eqnarray*}
If $B_{2}^{2+4s_{1}}\neq1$, then $\mathrm{gcrd}\left(y^{kl}-1,l_{b}(y)\right)=1$.
If $B_{2}^{2+4s_{1}}=1$, then, similar to Equation (\ref{right1}), we have
\begin{eqnarray*}
&&B_{2}^4y^{2k+3}+B_{2}^2y^{2k+1}+B_{2}^4y^{k+3}+B_{2}^2y^{k+1}+B_{2}^4y^3+B_{2}^2y\\
&=&\left(B_{2}^2y^{2k+1}+B_{2}^2y^{k+1}+B_{2}^2y\right)\left(B_{2}^{-2s_{1}}y^2+1\right).\\
\end{eqnarray*}
Since $\left(B_{2}^{-2s_{1}}y^2+1\right)$ is the right greatest common divisor of $l_{b}(y)$ and $y^k+1$, the right quotients $l_{b}(y)/_{r}\left(B_{2}^{-2s_{1}}y^2+1\right)$ and $\left(y^k+1\right)/_{r}\left(B_{2}^{-2s_{1}}y^2+1\right)$ are coprime. Moreover, all coefficients of $\left(y^k+1\right)/_{r}\left(B_{2}^{-2s_{1}}y^2+1\right)$ lie in $\mathbb{F}_{q}$, so it commutes with $y^k+1$. Hence it suffices to consider the right greatest common divisor of $l_{b}(y)/_{r}\left(B_{2}^{-2s_{1}}y^2+1\right)$ and $y^k+1$. Since $l_{b}(y)/_{r}\left(B_{2}^{-2s_{1}}y^2+1\right)=B_{2}^2y^{2k+1}+B_{2}^2y^{k+1}+B_{2}^2y$, we have
\begin{eqnarray*}
B_{2}^2y^{2k+1}+B_{2}^2y^{k+1}+B_{2}^2y=B_{2}^{2}y^{k+1}\left(y^k+1\right)+B_{2}^2y\\
y^k+1=\left(\sum_{i=1}^{k}\left(B_{2}^{-2}\right)^{\sum_{j=1}^{i}2^{k-j}}y^{k-i}\right)\left(B_{2}\right)^2y+1.
\end{eqnarray*}
Thus $\text{gcrd}\left(B_{2}^2y^{2k+1}+B_{2}^2y^{k+1}+B_{2}^2y,y^k+1\right)=1$. By Lemma \ref{pr}, we obtain 
\begin{eqnarray*}
\text{gcrd}\left(l_{b}(y),y^{kl}-1\right)=\left(B_{2}^{-2s_{1}}y^2+1\right).
\end{eqnarray*}
Consequently, we arrive at the final conclusion that $\deg\left(\text{gcrd}\left(l_{b}(y),y^{kl}-1\right)\right)=0\ \text{or}\ 2$ and $\dim\left(V_{\varphi_{b}}\right)=0\text{ or }2$. 
Applying Lemma \ref{walsh2}, we then deduce that $W_{f_{1}}(a,b)\in\left\{0,\pm2^{\frac{m}{2}},\pm2^{\frac{m+2}{2}}\right\}$ whenever $\Tr_{2^m/2^k}(b)\neq0$. Combining these two cases, we obtain $W_{f_{1}}(a,b)\in\left\{0,2^m,\pm2^{\frac{m}{2}},\pm2^{\frac{m+2}{2}}\right\}$ for all $a,b\in \mathbb{F}_{2^m}$. By Equation (\ref{eqn-Walsh}), we have $\operatorname{wt}(\mathbf{c}_{a,b})\in$
\begin{eqnarray*}
\left\{2^{m-1},\ 0,\ 2^{m-1}-2^{\frac{m+2}{2}-1},\ 2^{m-1}+2^{\frac{m+2}{2}-1},\ 2^{m-1}-2^{\frac{m}{2}-1},\ 2^{m-1}+2^{\frac{m}{2}-1}\right\}.
\end{eqnarray*}

\quad\textbf{Case 2.2}\quad $k$ is odd.

We keep the notation $B_{2}=A\left(c_{3}+c_{3}^{'}+c_{3}^{''}\right)$ and $s_{2}=\sum_{i=1}^{\lfloor\frac{k}{2}\rfloor}2^{k-2i-1}$. Then we have
\begin{eqnarray*}
&&y^k+1\\
&=&\left(\left(B_{2}^{-4}\right)^{2^{k-3}}y^{k-3}+\left(B_{2}^{-2}\right)^{2^{k-3}}\left(B_{2}^{-4}\right)^{2^{k-5}}y^{k-5}+\cdots\right.\\
&&\left.+\left(B_{2}^{-2}\right)^{\sum_{i=1}^{\lfloor\frac{k}{2}\rfloor-1}2^{k-2i-1}}\left(B_{2}^{-4}\right)\right)\left(B_{2}^4y^3+B_{2}^2y\right)+\left(B_{2}^{-2}\right)^{\sum_{i=1}^{\lfloor\frac{k}{2}\rfloor}2^{k-2i-1}}y+1,
\end{eqnarray*}
and
\begin{eqnarray*}
&&B_{2}^4y^3+B_{2}^2y\\
&=&\left(B_{2}\right)^4\left(B_{2}^2\right)^{4s_{2}}\left(y^2+\left(B_{2}^{4s_{2}}\right)y\right)\left(\left(B_{2}\right)^{-2s_{2}}y+1\right)+\left(B_{2}\right)^2\left[\left(B_{2}\right)^{2+12s_{2}}+1\right]y.
\end{eqnarray*}
Because $B_{2}^{2+12s_{2}}+1=0$, the polynomial $B_{2}^4y^3+B_{2}^2y$ is right divisible by $B_{2}^{-2s_{2}}y+1$. Together with the division above, this gives $\text{gcrd}\left(l_{b}(y),y^k+1\right)=B_{2}^{-2s_{2}}y+1$.
Since $l\geq2$, we rewrite $l_{b}(y)$ as
\begin{eqnarray*}
\left(B_{2}^{4+8s_{2}}y^{2k+2}+B_{2}^{2}y^{2k+1}+B_{2}^{4+8s_{2}}y^{k+2}+B_{2}^{2}y^{k+1}+B_{2}^{4+8s_{2}}y^{2}+B_{2}^{2}y\right)\left(B_{2}^{-2s_{2}}y+1\right).
\end{eqnarray*}
Then we consider $\operatorname{gcrd}\bigl( l_{b}(y)/_{r}\left(B_{2}^{-2s_{2}}y+1\right),y^k+1\bigr)$:
\begin{eqnarray*}
&&B_{2}^{4+8s_{2}}y^{2k+2}+B_{2}^{2}y^{2k+1}+B_{2}^{4+8s_{2}}y^{k+2}+B_{2}^{2}y^{k+1}+B_{2}^{4+8s_{2}}y^{2}+B_{2}^{2}y\\
&=&\left(B_{2}^{4+8s_{2}}y^{k+2}+B_{2}^2y^{k+1}\right)\left(y^k+1\right)+B_{2}^{4+8s_{2}}y^2+B_{2}^2y,
\end{eqnarray*}

\begin{eqnarray*}
y^k+1&=&\left(\sum_{i=2}^{k}\left(B_{2}^{-2-8s_{2}}\right)^{\sum_{j=2}^{i-1}2^{k-j}}\left(B_{2}^{-4-8s_{2}}\right)^{2^{k-i}}y^{k-i}\right)\left(B_{2}^{4+8s_{2}}y^2+B_{2}^2y\right)\\
&&+\left(B_{2}^{-2-8s_{2}}\right)^{2^{k-2}+2^{k-3}+\cdots+1}y+1,
\end{eqnarray*}
and
\begin{eqnarray*}
B_{2}^{4+8s_{2}}y^2+B_{2}^2y&=&B_{2}^{4+8s_{2}}\left[\left(B_{2}^{2+8s_{2}}\right)^{1+2+\cdots+2^{k-2}}\right]^2y\\
&&\times\left[\left(B_{2}^{-2-8s_{2}}\right)^{2^{k-2}+2^{k-3}+\cdots+1}y+1\right]\\
&&+\left[B_{2}^{4+8s_{2}}\left[\left(B_{2}^{2+8s_{2}}\right)^{1+2+\cdots+2^{k-2}}\right]^2+B_{2}^2\right]y.
\end{eqnarray*}
Since
\[
\left[\left(B_{2}^{2+8s_{2}}\right)^{1+2+\cdots+2^{k-2}}\right]^2=\left(B_{2}\right)^{-2-8s_{2}},
\]
we have
\[
B_{2}^{4+8s_{2}}\left[\left(B_{2}^{2+8s_{2}}\right)^{1+2+\cdots+2^{k-2}}\right]^2+B_{2}^2=0.
\]
Thus we obtain 
\begin{eqnarray*}
&&\text{gcrd}\left(B_{2}^{4+8s_{2}}y^{2k+2}+B_{2}^{2}y^{2k+1}+B_{2}^{4+8s_{2}}y^{k+2}+B_{2}^{2}y^{k+1}+B_{2}^{4+8s_{2}}y^{2}+B_{2}^{2}y,y^k+1\right)\\
&=&\left(B_{2}^{-2-8s_{2}}\right)^{2^{k-2}+2^{k-3}+\cdots+1}y+1.
\end{eqnarray*}
Therefore, we also have 
\begin{eqnarray*}
&&B_{2}^{4+8s_{2}}y^{2k+2}+B_{2}^{2}y^{2k+1}+B_{2}^{4+8s_{2}}y^{k+2}+B_{2}^{2}y^{k+1}+B_{2}^{4+8s_{2}}y^{2}+B_{2}^{2}y\\
&=&\left[\left(B_{2}^{4+8s_{2}}\right)\left(B_{2}^{-1-4s_{2}}\right)^{2^{2k+1}}y^{2k+1}+\left(B_{2}^{4+8s_{2}}\right)\left(B_{2}^{-1-4s_{2}}\right)^{2^{k+1}}y^{k+1}+\left(B_{2}^{4+8s_{2}}\right)\right.\\
&&\left.\left(B_{2}^{-1-4s_{2}}\right)^{2}y\right]\left(B_{2}^{1+4s_{2}}y+1\right)+\left(B_{2}^{4+8s_{2}}B_{2}^{-2-8s_{2}}+B_{2}^{2}\right)\left(y^{2k+1}+y^{k+1}+y\right)\\
&=&B_{2}^{2}\left(y^{2k+1}+y^{k+1}+y\right)\left(B_{2}^{1+4s_{2}}y+1\right).
\end{eqnarray*}
Here $\left(B_{2}^{-2-8s_{2}}\right)^{2^{k-2}+2^{k-3}+\cdots+1}=B_{2}^{1+4s_{2}}$ because $2(2^{k-2}+2^{k-3}+\cdots+1)=2^k-2\equiv-1\pmod{q-1}$. Also $2^{2k+1}\equiv2^{k+1}\equiv2\pmod{q-1}$, so each coefficient in the brackets equals $B_2^2$, and the remaining term vanishes because $B_2^{4+8s_{2}}B_2^{-2-8s_{2}}=B_2^2$.
Then we consider $\operatorname{gcrd}\bigl(B_{2}^{2}y^{2k+1}+B_{2}^{2}y^{k+1}+B_{2}^{2}y,y^k+1\bigr)$:
\begin{eqnarray*}
B_{2}^{2}\left(y^{2k+1}+y^{k+1}+y\right)=B_{2}^{2}y^{k+1}\left(y^k+1\right)+B_{2}^{2}y.
\end{eqnarray*}
Since $\text{gcrd}\left(y^k+1,B_{2}^{2}y\right)=1$, Lemma \ref{pr} gives 
\begin{eqnarray*}
\text{gcrd}\left(l_{b}(y),y^{kl}-1\right)=\left[\left(B_{2}^{-2-8s_{2}}\right)^{2^{k-2}+2^{k-3}+\cdots+1}y+1\right]\left(B_{2}^{-2s_{2}}y+1\right).
\end{eqnarray*}
Consequently, we arrive at the final conclusion: $\deg\left(\text{gcrd}\left(l_{b}(y),y^{kl}-1\right)\right)=2$ and $\dim\left(V_{\varphi_{b}}\right)=2$. Applying Lemma \ref{walsh2}, we then deduce that $W_{f_{1}}(a,b)\in\left\{0,\pm2^{\frac{m+2}{2}}\right\}$ whenever $\Tr_{2^m/2^k}(b)\neq0$. Combining these two cases, we then have $W_{f_{1}}(a,b)\in\left\{0,2^m,\pm2^{\frac{m+2}{2}}\right\}$ for all $a,b\in \mathbb{F}_{2^m}$. By Equation (\ref{eqn-Walsh}), we have  
\begin{eqnarray*}
\operatorname{wt}(\mathbf{c}_{a,b})\in\left\{2^{m-1},\ 0,\ 2^{m-1}-2^{\frac{m+2}{2}-1},\ 2^{m-1}+2^{\frac{m+2}{2}-1}\right\}.
\end{eqnarray*}
By  Lemma~\ref{duqin} and the first three Pless power moments, we can easily obtain Equation (\ref{enumerator3}).
By Lemma \ref{min} and Lemma \ref{self}, substituting the minimal nonzero weight $w_{\min}$ and the maximal nonzero weight $w_{\max}$,
we deduce that $\mathcal{C}_{f}$ is minimal under the above conditions and self-orthogonal under the above conditions.
\end{proof}

\begin{theorem}\label{q6code}
Let $q=2^k$ and $l=2^t$, where $k$ and $t$ are positive integers. Let $c_{1},c_{2},c_{3}\in\mathbb{F}_{q^l}$, let $c_{4},c_{4}',c_{4}''\in\mathbb{F}_{q}$ not all be zero, and let $c_{5}\in \mathbb{F}_{q}^{*}$. Set
\[
f(x)=\Tr_{q^l/q}\left(c_{1}x+c_{2}x^2+c_{3}x^4+c_{4}x^6+c_{4}'x^{4q+2}+c_{4}''x^{2q+4}\right)+c_{5}x.
\]

If $k$ is even, then $\mathcal{C}_{f}$ is a $\left[2^{lk}-1,lk+k,d\right]$ binary linear code with
\begin{eqnarray*}
\begin{cases}
d\geq2^{lk-1}-2^{\frac{lk+2k+2}{2}-1} & \text{if $c_{4}+c_{4}'+c_{4}''=0$, $c_{4}=0$ and $t>1$;}\\
d\geq2^{lk-1}-2^{\frac{lk+k+2}{2}-1} & \text{if $c_{4}+c_{4}'+c_{4}''=0$, $c_{4}\neq0$ and $t=1$, $k>2$;}\\ 
d\geq2^{lk-1}-2^{\frac{lk+k+2}{2}-1} & \text{if $c_{4}+c_{4}'+c_{4}''=0$, $c_{4}\neq0$ and $c_{4}c_{4}''=c_{4}'^2$, $t>1$;}\\ 
d\geq2^{lk-1}-2^{\frac{lk+2}{2}-1} & \text{if $c_{4}=c_{4}'=c_{4}''\neq0$.}
\end{cases}
\end{eqnarray*}

When $c_{4}+c_{4}'+c_{4}''=0$, $c_{4}=0$, $t>1$ and $k$ is odd, $\mathcal{C}_{f}$ is a binary three-weight
$\left[2^{lk}-1,lk+k,2^{lk-1}-2^{\frac{lk+2k+2}{2}-1}\right]$ linear code with weight enumerator
\begin{eqnarray*}
&&1+\left(2^{lk-k-3}-2^{lk-2k-3}-2^{\frac{lk-2k-4}{2}}+2^{\frac{lk-4}{2}}\right)z^{2^{lk-1}-2^{\frac{lk+2k+2}{2}-1}}\\
&&+\left(2^{lk+k}-2^{lk-k-2}+2^{lk-2k-2}-1\right)z^{2^{lk-1}}\\
&&+\left(2^{lk-k-3}-2^{lk-2k-3}+2^{\frac{lk-2k-4}{2}}-2^{\frac{lk-4}{2}}\right)z^{2^{lk-1}+2^{\frac{lk+2k+2}{2}-1}}.
\end{eqnarray*}
If $k(l-2)\geq6$, then $\mathcal{C}_{f}$ is minimal. If $k(l+2)\geq 4$, then $\mathcal{C}_{f}$ is self-orthogonal.

When $c_{4}+c_{4}'+c_{4}''=0$, $c_{4}\neq0$, $t=1$ and $k$ is odd, $\mathcal{C}_{f}$ is a binary three-weight
$\left[2^{lk}-1,lk+k,2^{lk-1}-2^{\frac{lk+k+1}{2}-1}\right]$  linear code with weight enumerator
\begin{eqnarray*}
&&1+\left(2^{lk-2}-2^{lk-k-2}-2^{\frac{lk-k-1}{2}-1}+2^{\frac{lk+k-1}{2}-1}\right)z^{2^{lk-1}-2^{\frac{lk+k+1}{2}-1}}\\
&&+\left(2^{lk+k}+2^{lk-k-1}-2^{lk-1}-1\right)z^{2^{lk-1}}\\
&&+\left(2^{lk-2}-2^{lk-k-2}+2^{\frac{lk-k-1}{2}-1}-2^{\frac{lk+k-1}{2}-1}\right)z^{2^{lk-1}+2^{\frac{lk+k+1}{2}-1}}.
\end{eqnarray*}
If $k(l-1)\geq5$, then $\mathcal{C}_{f}$ is minimal. If $k(l+1)\geq 5$, then $\mathcal{C}_{f}$ is self-orthogonal.

When $c_{4}=c_{4}'=c_{4}''\neq0$ and $k$ is odd, $\mathcal{C}_{f}$ is a 
$\left[2^{lk}-1,lk+k,2^{lk-1}-2^{\frac{lk+2}{2}-1}\right]$  binary linear code with three weights and weight enumerator
\begin{eqnarray*}
&&1+\left(2^{k+lk-3}+2^{\frac{lk+2k}{2}-2}-2^{lk-3}-2^{\frac{lk}{2}-2}\right)z^{2^{lk-1}-2^{\frac{lk+2}{2}-1}}\\
&&+\left(2^{lk+k-1}+2^{lk+k-2}+2^{lk-2}-1\right)z^{2^{lk-1}}\\
&&+\left(2^{k+lk-3}-2^{\frac{lk+2k}{2}-2}-2^{lk-3}+2^{\frac{lk}{2}-2}\right)z^{2^{lk-1}+2^{\frac{lk+2}{2}-1}}.
\end{eqnarray*}
If $kl\geq6$, then $\mathcal{C}_{f}$ is minimal. If $kl\geq4$, then $\mathcal{C}_{f}$ is self-orthogonal.
\end{theorem}

\begin{proof}
This proof is similar to that for \(\mathcal{C}_{f_1}\) in Theorem~\ref{q3q5code}, we omit the details here. By Lemma \ref{min} and Lemma \ref{self}, substituting the minimal nonzero weight $w_{\min}$ and the maximal nonzero weight $w_{\max}$,
we deduce that $\mathcal{C}_{f}$ is minimal under the above conditions and self-orthogonal under the above conditions.
\end{proof}

\begin{remark}
In Theorem \ref{q3q5code} and Theorem~\ref{q6code}, we only consider partial choices of the coefficients $c_{i}$. The remaining parameter choices do not admit a uniform enumeration of the Walsh spectrum; the lower bounds of the minimal distance $d$ above are stated only for the parameter cases indicated and the bounds are tight. 
\end{remark}

\begin{example}
Let $k=2$, $l=4$, and $c_1=c_2=c_3=0$, $c_3'=c_3''=c_5=1$, then $f_{1}(x)=\Tr_{q^l/q}\left(x^{2q+1}+x^{q+2}\right)+x$ in Theorem~\ref{q3q5code}. Using Magma, we obtain that \(\mathcal{C}_{f_1}\) is a \([255,10,64]\) linear code, whose weight enumerator is
\begin{eqnarray*}
1+3z^{64}+20z^{96}+987z^{128}+12z^{160}+z^{192}.
\end{eqnarray*}
Thus this lower bound \(d\geq2^{lk-1}-2^{\frac{lk+2k+2}{2}-1}\) is attained exactly.

Let $k=2$, $l=4$, and $c_1=c_2=c_3=0$, $c_4=c_4'=c_4''=c_5=1$, then $f(x)=\Tr_{q^l/q}\left(x^6+x^{2q+4}+x^{4q+2}\right)+x$ in Theorem~\ref{q6code}. Using Magma, we obtain that \(\mathcal{C}_{f}\) is a \([255,10,112]\) linear code, whose weight enumerator is
\begin{eqnarray*}
1+36z^{112}+272z^{120}+447z^{128}+240z^{136}+28z^{144}.
\end{eqnarray*}
Thus this lower bound \(d\geq2^{lk-1}-2^{\frac{lk+2}{2}-1}\) is attained exactly. Computer experiments over many instances show that the resulting codes always meet the lower bound given above.
\end{example}

\section{Quasi-Multiplicative Equivalence}

\begin{definition}
Let $f(x)$ and $g(x)$ be permutation polynomials over the finite field $\mathbb{F}_{q^2}$. We say that $f(x)$ and $g(x)$ are quasi-multiplicative (QM) equivalent if there exists an integer $t$ with $1\leq t<q^2-1$ and $\gcd\left(t, q^2-1\right)=1$, together with nonzero field elements $\alpha, \beta\in \mathbb{F}_{q^2}^{*}$, such that the polynomial identity $f(x)=\alpha g\left(\beta x^t\right)$ holds. 
\end{definition}

Quasi-multiplicative equivalence characterizes the equivalence relation of permutation polynomials under three types of transformations: global constant scaling, monomial power transformation of variables and variable scaling. Permutation polynomials satisfying this equivalence relation share similar algebraic structures. QM transformations preserve the number of nonzero monomial terms of polynomials and the bijective structure of exponent sets, so this property serves as an important criterion for classifying permutation polynomials and distinguishing newly constructed polynomials. 

Any two permutation polynomials $f(x)$ and $g(x)$ over $\mathbb{F}_{q^2}$ can be expressed as finite sums of monomials 
\begin{eqnarray*}
f(x)=\sum_{e\in E}f_{e}x^{e}\quad,\quad g(x)=\sum_{s\in S}g_{s}x^{s},
\end{eqnarray*}
where $E,S\subseteq\left\{1,2,\cdots,q^2-1\right\}$ denote the exponent sets consisting of exponents of nonzero monomials of $f(x)$ and $g(x)$, respectively, and $f_{e},g_{s}\in\mathbb{F}_{q^2}^{*}$. To verify QM inequivalence between $f(x)$ and $g(x)$, we use the following two-step procedure.

\begin{enumerate}
\item[$\bullet$] \textbf{Exponent set test}: Determine whether there exists an integer $t$ satisfying $1\leq t<q^2-1$ and $\gcd\left(t,q^2-1\right)=1$, such that
    \begin{eqnarray*}
    \left\{e \pmod {q^2-1} | e\in E\right\}=\left\{ts \pmod {q^2-1} | s\in S\right\}.
    \end{eqnarray*}
    If no such integer $t$ exists, then $f(x)$ and $g(x)$ are not QM equivalent. Since the map $s\mapsto ts\pmod{q^2-1}$ is bijective on the multiplicative group, $|E|=|S|$ is a necessary condition for QM equivalence. Hence $f$ and $g$ are immediately QM inequivalent whenever $|E|\neq|S|$.
\item[$\bullet$]\textbf{Coefficient matching test}: Suppose that such an integer $t$ exists. We then check whether there exist $\alpha,\beta\in \mathbb{F}_{q^2}^{*}$ such that 
    \begin{eqnarray*}
    \sum_{e\in E}f_{e}x^{e}=\alpha \sum_{s\in S}g_{s}\beta^{s}x^{ts}.
    \end{eqnarray*}
    If such a pair $\left(\alpha,\beta\right)$ exists, then $f(x)$ and $g(x)$ are QM equivalent; otherwise, they are QM inequivalent.
\end{enumerate}

\begin{proposition}\label{db}
Let $q=2^k\ge8$. We compare permutation polynomials of $\mathbb{F}_{q^2}$ of the form
\begin{eqnarray*}
f(x)&=&\Tr_{q^2/q}\left(c_{1}x+c_{2}x^2+c_{3}x^3+c_{3}^{'}x^{2q+1}+c_{3}^{''}x^{q+2}\right.\\
&&\left.+c_{4}x^5+c_{4}^{'}x^{4q+1}+c_{4}^{''}x^{q+4}+c_{5}x^6+c_{5}^{'}x^{4q+2}+c_{5}^{''}x^{2q+4}\right)+c_{6}x
\end{eqnarray*}
and
\begin{eqnarray*}
g(x)&=&x+\gamma\Tr_{q^2/q}\left(d_{1}x+d_{2}x^2+d_{3}x^3+d_{3}^{'}x^{2q+1}+d_{3}^{''}x^{q+2}\right.\\
&&\left.+d_{4}x^5+d_{4}^{'}x^{4q+1}+d_{4}^{''}x^{q+4}+d_{5}x^6+d_{5}^{'}x^{4q+2}+d_{5}^{''}x^{2q+4}\right),
\end{eqnarray*}
where $c_{1},c_{2},d_{1},d_{2}\in\mathbb{F}_{q^2}$, all remaining unprimed and primed coefficients belong to $\mathbb{F}_{q}$, and $\gamma\in\mathbb{F}_{q^2}\setminus\mathbb{F}_{q}$. The second form is the known family of the form $x+\gamma h(x)$ introduced in \cite{GARG}. Then any such $f$ is not QM equivalent to any such $g$.
\end{proposition}

\begin{proof}
For $q\ge8$, all sixteen exponents below are distinct modulo $N=q^2-1$. Expanding the traces gives
\begin{eqnarray*}
f(x)&=&(c_{1}+c_{6})x+c_{1}^{q}x^{q}+c_{2}x^{2}+c_{2}^{q}x^{2q}\\ 
&&+c_{3}\left(x^{3}+x^{3q}\right)+(c_{3}^{'}+c_{3}^{''})\left(x^{q+2}+x^{2q+1}\right)\\
&&+c_{4}\left(x^{5}+x^{5q}\right)+(c_{4}^{'}+c_{4}^{''})\left(x^{4q+1}+x^{q+4}\right)\\
&&+c_{5}\left(x^{6}+x^{6q}\right)+(c_{5}^{'}+c_{5}^{''})\left(x^{4q+2}+x^{2q+4}\right),
\end{eqnarray*}
and
\begin{eqnarray*}
g(x)&=&(1+\gamma d_{1})x+\gamma d_{1}^{q}x^{q}+\gamma d_{2}x^{2}+\gamma d_{2}^{q}x^{2q}\\
&&+\gamma d_{3}\left(x^{3}+x^{3q}\right)+\gamma(d_{3}^{'}+d_{3}^{''})\left(x^{q+2}+x^{2q+1}\right)\\
&&+\gamma d_{4}\left(x^{5}+x^{5q}\right)+\gamma(d_{4}^{'}+d_{4}^{''})\left(x^{4q+1}+x^{q+4}\right)\\
&&+\gamma d_{5}\left(x^{6}+x^{6q}\right)+\gamma(d_{5}^{'}+d_{5}^{''})\left(x^{4q+2}+x^{2q+4}\right).
\end{eqnarray*}
Thus $f$ and $g$ both have exponent support
\[
\begin{aligned}
S=\{&1,q,2,2q,3,3q,q+2,2q+1,\\
&5,5q,4q+1,q+4,6,6q,4q+2,2q+4\}.
\end{aligned}
\]
Suppose $f\sim g$. Then there exist $\alpha,\beta\in\mathbb{F}_{q^2}^{*}$ and an integer $1\le t<q^2-1$ with $\gcd(t,q^2-1)=1$ such that $f(x)=\alpha g(\beta x^{t})$ as functions on $\mathbb{F}_{q^2}$. Since all sixteen coefficients in the reduced forms are nonzero, reduction modulo $N$ gives $tS\equiv S\pmod N$.

Since $1\in S$, we have $t\in S$ modulo $N$. Also $qS\equiv S\pmod N$, so it suffices to test one representative from each pair $\{s,qs\}$, namely $t=1,2,3,5,6,q+2,q+4,2q+4$. For the remaining candidates, multiplying suitable elements of $S$ by $t$ produces the values
\[
\begin{array}{c|ccccccc}
t&2&3&5&6&q+2&q+4&2q+4\\ \hline
t\cdot s&4&9&15&30&3q+6&3q+12&6q+12
\end{array}
\]
which do not belong to $S$. Indeed, all these products lie below $N$. For $q=8,16$, this follows by direct inspection; for $q\ge32$, the numbers $4,9,15,30$ are smaller than $q$ and are not in $S$, the numbers $3q+6$ and $3q+12$ lie strictly between $3q$ and $4q$, and $6q+12>6q=\max S$. Hence only $t=1$ and $t=q$ are possible.

Put $\delta=\alpha\gamma$. Whether $t=1$ or $t=q$, comparing the coefficients of $x^{q+2}$ and $x^{2q+1}$ gives
\[
c_{3}^{'}+c_{3}^{''}=\delta(d_{3}^{'}+d_{3}^{''})\beta^{q+2}
=\delta(d_{3}^{'}+d_{3}^{''})\beta^{2q+1},
\]
up to interchanging the two exponents in the case $t=q$. Since the coefficients are nonzero, $\beta^{q-1}=1$, so $\beta\in\mathbb{F}_{q}^{*}$. Comparing the coefficients of $x^{3}$ and $x^{3q}$ then gives $c_{3}=\delta d_{3}\beta^{3}$; hence $\delta\in\mathbb{F}_{q}^{*}$. We now consider the two values of $t$ separately.

If $t=1$, comparing the coefficients of $x^q$ and $x$ gives
\[
c_{1}^{q}=\delta d_{1}^{q}\beta^{q},\qquad
c_{1}+c_{6}=\alpha(1+\gamma d_{1})\beta.
\]
Since $\beta,\delta\in\mathbb{F}_{q}^{*}$, the first equality is equivalent to $c_{1}=\delta\beta d_{1}$, and substitution into the second gives $c_{6}=\frac{\delta\beta}{\gamma}$. Thus $\delta\beta=c_{6}\gamma$. Because $\delta\beta\neq0$, we have $c_{6}\neq0$ and $\gamma=\frac{\delta\beta}{c_{6}}\in\mathbb{F}_{q}^{*}$, a contradiction.

If $t=q$, then $x$ and $x^q$ are interchanged under $x\mapsto x^q$. Comparing their coefficients gives
\[
c_{1}^{q}=\frac{\delta\beta}{\gamma}+\delta\beta d_{1},\qquad
c_{1}+c_{6}=\delta\beta d_{1}^{q}.
\]
The first equality can be rewritten as $c_{1}^{q}=\delta\beta(d_{1}+\gamma^{-1})$. Raising it to the $q$-th power and using the second equality gives $c_{6}=\frac{\delta\beta}{\gamma^{q}}$, equivalently $\delta\beta=c_{6}\gamma^{q}$. Again $\delta\beta\neq0$, so $\gamma^{q}=\frac{\delta\beta}{c_{6}}\in\mathbb{F}_{q}^{*}$ and hence $\gamma\in\mathbb{F}_{q}^{*}$, a contradiction. Therefore no full-support polynomial of the first form is QM equivalent to a full-support polynomial of the known second form when $\gamma\in\mathbb{F}_{q^2}\setminus\mathbb{F}_{q}$.
\end{proof}

\begin{remark}
Proposition \ref{db} compares the full-support permutations in the trace-form class containing \(f\) with those in the known family of the second form from \cite{GARG}. For \(\gamma\in\mathbb{F}_{q}^{*}\), however, the factor \(\gamma\) may be moved inside the trace, so most of the functions in the second family are already contained in the class constructed in this paper. Hence the QM-inequivalence statement applies only to the regime \(\gamma\notin\mathbb{F}_{q}\), while for \(\gamma\in\mathbb{F}_{q}^{*}\) the result is a containment relation. In particular, Cases (2) and (3) in Theorem 3.3 of \cite{GARG} correspond to the else branch of Theorem \ref{q3q51}(1) in this paper by setting \(c_{3}=0\) and \(c_{3}^{''}=1\).  For \(\gamma\not\in\mathbb{F}_{q}^{*}\), none of the permutation polynomials constructed in this paper is QM equivalent to a polynomial in the known second-form family. If the two reduced forms have different numbers of nonzero terms, this QM inequivalence follows directly from the exponent-set test. 
\end{remark}

\section{Concluding remarks}
This paper constructs three new classes of $n$-to-$1$ mappings. By analyzing the solution structures of the corresponding equations, we prove that these mappings are $n$-to-$1$ under appropriate parameter conditions. Besides, we also use these mappings to construct binary linear codes.
Their weight distributions of most of these codes are completely determined, and they are shown to be both minimal  and self-orthogonal codes. Then they have nice applications in quantum codes and secret sharing schemes with favorable access structures \cite{C, JC}. In addition, we derive several new families of three-weight binary codes which can be used to form association schemes within the framework of \cite{scheme}. Compared with \cite{WV,threecode,KC2}, the three-weight codes obtained here possess new parameters.
In particular, 
\begin{eqnarray*}
f(x)=\Tr_{q^l/q}\left(c_{1}x+c_{2}x^2+c_{3}x^3+c_{3}'x^{2q+1}+c_{3}''x^{q+2}\right)+c_{5}x
\end{eqnarray*}
when $c_{3}=c_{3}'=c_{3}''\neq0$ and $k$ is odd is a vectorial semi-bent $(n,n)$function; 
\begin{eqnarray*}
f(x)=\Tr_{q^l/q}\left(c_{1}x+c_{2}x^2+c_{3}x^4+c_{4}x^6+c_{4}'x^{4q+2}+c_{4}''x^{2q+4}\right)+c_{5}x
\end{eqnarray*}
when $c_{4}=c_{4}'=c_{4}''\neq0$ and $k$ is odd is a vectorial semi-bent $(n,n)$ function. By computing their Walsh spectra by $W_f(a,b)=\sum_{x\in\mathbb{F}_{2^m}}(-1)^{\Tr_{2^m/2}\left(ax+bf(x)\right)}$, which coincide with the results obtained in Theorems~\ref{q3q5code} and \ref{q6code}, we conclude that these two functions are semi-bent functions.

\bibliographystyle{plain}
\bibliography{references}
\end{document}

%% file: ex_shared.tex
\usepackage{lipsum}
\usepackage{amsfonts}
\usepackage{graphicx}
\usepackage{epstopdf}
\usepackage{algorithmic}

\newtheorem{example}[theorem]{Example}

\newcommand{\Tr}{{\mathrm{Tr}}}

\ifpdf
  \DeclareGraphicsExtensions{.eps,.pdf,.png,.jpg}
\else
  \DeclareGraphicsExtensions{.eps}
\fi

\newsiamremark{remark}{Remark}
\newsiamremark{hypothesis}{Hypothesis}
\crefname{hypothesis}{Hypothesis}{Hypotheses}
\newsiamthm{claim}{Claim}
\newsiamremark{fact}{Fact}
\crefname{fact}{Fact}{Facts}

\headers{New classes of $\lowercase{n}$-to-$\lowercase{1}$ mappings over finite fields}{Ziling Heng, Qin Du}

\title{New classes of $\lowercase{n}$-to-$\lowercase{1}$ mappings over finite fields and their applications in linear codes\thanks{Submitted to the editors DATE.
\funding{This work was funded supported in part by the National Natural Science
Foundation of China under Grant 12271059 and in part by the Natural Science
Basic Research Program of Shaanxi (Program No. 2026JC-YXQN-030).}}}

\author{Ziling Heng\thanks{School of Science, Chang'an University, Xi'an 710064, China 
  (\email{zilingheng@chd.edu.cn}).}
\and Qin Du \thanks{School of Science, Chang'an University, Xi'an 710064, China  
  (\email{15535565189@163.com}).}}

\usepackage{amsopn}
